\documentclass[pra,showkeys,showpacs,superscriptaddress,nofootinbib,twocolumn]{revtex4-2}

\usepackage[lmargin=.7in,rmargin=.7in,tmargin=.7in,bmargin=1in]{geometry}

\usepackage[caption=false]{subfig}
\usepackage{graphicx}
\usepackage{epstopdf}
\usepackage{array}
\usepackage{verbatim}
\usepackage{amsmath,amsfonts,amssymb,amscd,mathtools,amsthm}
\usepackage{dsfont}
\usepackage{physics}
\usepackage{tabularx}
\usepackage{stmaryrd}
\usepackage{enumerate}

 \usepackage[colorlinks=true,        
            allcolors = black,  
            citecolor=DarkBlue, 
            linkcolor=DarkBlue,
            urlcolor=DarkBlue
        ]{hyperref}  
        
\usepackage{wasysym}
\usepackage{braket}
\usepackage{mathrsfs}
\usepackage{nicefrac}
\usepackage{microtype}
\usepackage{hyperref}
\usepackage[dvipsnames]{xcolor}

\hypersetup{
    bookmarksnumbered=true, 
    unicode=false, 
    pdfstartview={FitH}, 
    pdftitle={}, 
    pdfauthor={}, 
    pdfsubject={}, 
    pdfcreator={}, 
    pdfproducer={}, 
    pdfkeywords={}, 
    pdfnewwindow=true, 
    colorlinks=true, 
    linkcolor=NavyBlue, 
    citecolor=NavyBlue, 
    filecolor=NavyBlue, 
    urlcolor=NavyBlue 
}
\usepackage{diagbox}

\usepackage{newtxtext,newtxmath}

\usepackage{booktabs}

\theoremstyle{plain}
\newtheorem{theorem}{Theorem}

\newtheorem{prop}[theorem]{Proposition}
\newtheorem{definition}{Definition}
\theoremstyle{remark}
\newtheorem{remark}{Remark}
\newtheorem{lemma}{Lemma}

\newcommand{\mA}{\mathcal{A}}

\newcommand{\mN}{\mathcal{N}}

\newcommand{\mI}{\mathcal{I}}
\newcommand{\mF}{\mathcal{F}}
\newcommand{\mL}{\mathcal{L}}

\newcommand{\mH}{\mathcal{H}}
\newcommand{\mM}{\mathcal{M}}
\newcommand{\mO}{\mathcal{O}}

\newcommand{\mbC}{\mathbb{C}}

\newcommand{\mbR}{\mathbb{R}}

\DeclareMathAlphabet{\matheu}{U}{eus}{m}{n}

\newcommand{\ba}{\begin{eqnarray}}
\newcommand{\ea}{\end{eqnarray}}
\newcommand{\bann}{\begin{eqnarray*}}
\newcommand{\eann}{\end{eqnarray*}}
\newcommand{\bal}{\begin{equation}\begin{aligned}}
\newcommand{\eal}{\end{aligned}\end{equation}}

\newcolumntype{L}[1]{>{\raggedright}p{#1}}
\newcolumntype{C}[1]{>{\centering}p{#1}}
\newcolumntype{R}[1]{>{\raggedleft}p{#1}}
\newcolumntype{D}{>{\centering\arraybackslash}X}

\DeclareMathOperator{\Prob}{Prob}

\def\ANU{ARC Centre of Excellence for Quantum Computer Performance \& Integration (QPI), Department of Quantum
Science and Technology, Australian National University, Canberra, ACT 2601, Australia}
\def\UT{Department of Integrated Sciences, The University of Tokyo, Tokyo 153-8902, Japan}
\def\UTS{Centre for Quantum Software and Information, University of Technology Sydney, Ultimo, NSW 2007, Australia}

\def\MARY{Joint Center for Quantum Information and Computer Science, University of Maryland, College Park, MD}

\def\ASTAR{Quantum Innovation Centre (Q.InC), Agency for Science, Technology and Research (A*STAR)}

\usepackage{soul}

\begin{document}

\title{Precision bounds for the estimation of Gaussian measurements}

\author{Shinnosuke Onishi}
\email{shinonishi@g.ecc.u-tokyo.ac.jp}
\affiliation{\ANU}
\affiliation{\UT}
\author{Aritra Das}
\email{aritra.das@uts.edu.au}
\affiliation{\ANU}
\affiliation{\UTS}
\author{Simon K. Yung}
\affiliation{\ANU}
\author{Jiayi Qin}
\affiliation{\ANU}

\author{Syed M. Assad}
\affiliation{\ASTAR}
\author{Lorcan O. Conlon}
\affiliation{\MARY}

\author{Jie Zhao}
\email{jie.zhao@anu.edu.au}
\affiliation{\ANU}

\begin{abstract}
Gaussian measurements constitute a key primitive for a broad range of continuous-variable quantum information processing tasks across communication, computation, and metrology. The intrinsically unbounded energy of continuous-variable systems poses a fundamental challenge to establishing nontrivial information-theoretic precision bounds for their quantum-enhanced calibration. Here, we introduce a general framework that determines precision bounds for the calibration of Gaussian measurements under an explicit energy constraint. The framework also allows us to identify probe-state properties relevant for approaching these bounds and to establish when quantum resources such as squeezing and non-Gaussianity can be advantageous. We show that while methods from quantum state estimation apply to certain restricted settings in Gaussian measurement estimation, our approach enables estimation in more general and practically relevant scenarios involving detector noise, inefficiency, phase shifts and readout gain. In many of the scenarios considered, Gaussian probe states asymptotically approach the resulting precision bounds, with only limited advantage from non-Gaussian probes. These findings provide practical benchmarks for the characterization of Gaussian measurements across a wide range of continuous-variable quantum information and sensing platforms.
\end{abstract}

\maketitle
\addtocontents{toc}{\protect\setcounter{tocdepth}{-1}}
Continuous-variable (CV) quantum systems offer a promising paradigm for quantum computing, sensing, and communication, owing to their infinite-dimensional Hilbert space and the experimental accessibility of many CV operations. ~\cite{ferraro2005gaussianstatescontinuousvariable, cvqkd, Monras2013nxm}. Gaussian states, channels, and measurements are particularly important in CV quantum information processing, combining theoretical tractability and practical availability~\cite{Weedbrook_2012}. 

Gaussian measurements, including homodyne and heterodyne detection, are essential components of CV quantum systems. Many optical quantum technologies, such as quantum key distribution~\cite{cvqkd, Scarani_2009}, quantum sensing~\cite{Aasi2013EnhancedSensitivity} and CV quantum computing~\cite{ferraro2005gaussianstatescontinuousvariable, PhysRevA.64.012310, PhysRevA.94.042332}, exploit Gaussian measurements to achieve quantum advantages over classical approaches. These measurements yield Gaussian distributed outcomes for any Gaussian input state~\cite{Monras2013nxm}.  From a metrological perspective, Gaussian measurements often maximize Gaussian states' Classical Fisher information (CFI), enabling optimal precision in parameter estimation with Gaussian probes~\cite{Oh2019Optimal, quantumestimationparis, Safranek_2019, Monras2013nxm, Pezz__2017}. In practice, imperfections in Gaussian measurements can compromise these quantum advantages, making their precise calibration essential.

Thus far, the precise estimation of CV measurements lacks a general formulation. The detector quantum Fisher information (DQFI) was recently proposed~\cite{PrecisionBounds}, extending the framework of classical detector metrology~\cite{Lundeen:2008vmf}. This work establishes fundamental precision bounds for the estimation of discrete-variable measurements, and identifies optimal probe states that can saturate these bounds in certain scenarios. However, as the DQFI does not account for explicit energy constraints on the probe states, its direct generalization to CV systems can lead to theoretically meaningless precision bounds. For example, one can theoretically achieve zero uncertainty by probing the detector with an infinite energy state, but this is operationally uninformative. Establishing the analogous information-theoretic precision bounds for CV measurement estimation under physically motivated energy constraints is therefore of both fundamental and practical interest.

In this work, we formulate the general Gaussian measurement estimation task within quantum estimation theory. We derive an analytical expression for the Gaussian detector quantum Fisher Information, which upper bounds the CFI under explicit mean-energy constraints. For several practically relevant
measurement settings, including detector thermal and phase noise, efficiency and readout gain calibration, our DQFI framework provides precision bounds that extend beyond those attainable through conventional state-estimation methods. For most of the scenarios studied, where the noise is essentially Gaussian noise, the bounds are asymptotically achievable with respect to the system's energy using Gaussian probes, and leave limited scope for further improvement using non-Gaussian states.

Our results establish practical benchmarks for the quantum-enhanced calibration of Gaussian measurements and open the door to provably near-optimal detector characterization within an entirely Gaussian framework.

\vspace{0.2cm}
\textbf{\emph{Preliminaries}.\,---}
In parameter estimation theory, the primary goal is to estimate an unknown parameter $\theta$ from a probability distribution $\{\Prob_\theta(x)\}_x$. The efficiency with which $\theta$ can be estimated depends critically on how sensitive the distribution $\{\Prob_\theta(x)\}_x$ is to changes in $\theta$. This sensitivity is quantified by the classical Fisher information (CFI)~\cite{10.1098/rsta.1922.0009, Oh2019Optimal, quantumestimationparis, Safranek_2019, Monras2013nxm, Pezz__2017}, defined as
\bal
\mF_\theta[\{\Prob_\theta(x)\}_x ]  &\coloneqq \int_x \frac{(\partial_\theta \Prob_\theta (x))^2}{\Prob_\theta(x)} dx
\label{CFI def}
\eal
with $\partial_\theta \coloneq\frac{\partial}{\partial \theta}$. For $N$ identical and independent probes, the minimum mean squared error (MSE) of the estimated parameter is lower bounded by $(N \mF_\theta)^{-1}$, known as the classical Cram{\'e}r-Rao bound (CCRB) ~\cite{10.1098/rsta.1922.0009, Helstrom1969}—the fundamental limit of parameter estimation.

We now recall the state estimation theory. Consider a quantum state $\rho_\theta$ that depends on an unknown parameter $\theta$. A measurement described by a positive operator valued measure (POVM) $\Pi = \{\Pi_x\}_x$ performed on $\rho_{\theta}$ yields a probability distribution $\{\Prob_\theta(x)\}_x = \{\Tr[\rho_\theta \Pi_x]\}_x$. The CFI can be calculated using $\{\Prob_\theta(x)\}_x$. Maximizing the CFI over all possible measurements yields the state quantum Fisher information (QFI), defined as $I_Q \coloneq \Tr[\rho_\theta L_\theta^2]$ where $L_\theta$ is the symmetric logarithmic derivative (SLD) operator of $\rho_\theta$ implicitly defined as $2\partial_\theta \rho_\theta \coloneq L_\theta \rho_\theta + \rho_\theta L_\theta$. This quantity offers an upper bound on the CFI, leading to the ultimate precision bound for state estimation as the quantum Cram{\'e}r-Rao bound (QCRB), as $(N I_Q)^{-1}$~\cite{Oh2019Optimal, quantumestimationparis, Safranek_2019, Monras2013nxm, Pezz__2017, Meyer_2021}.

\begin{figure}
\includegraphics[width=85mm]{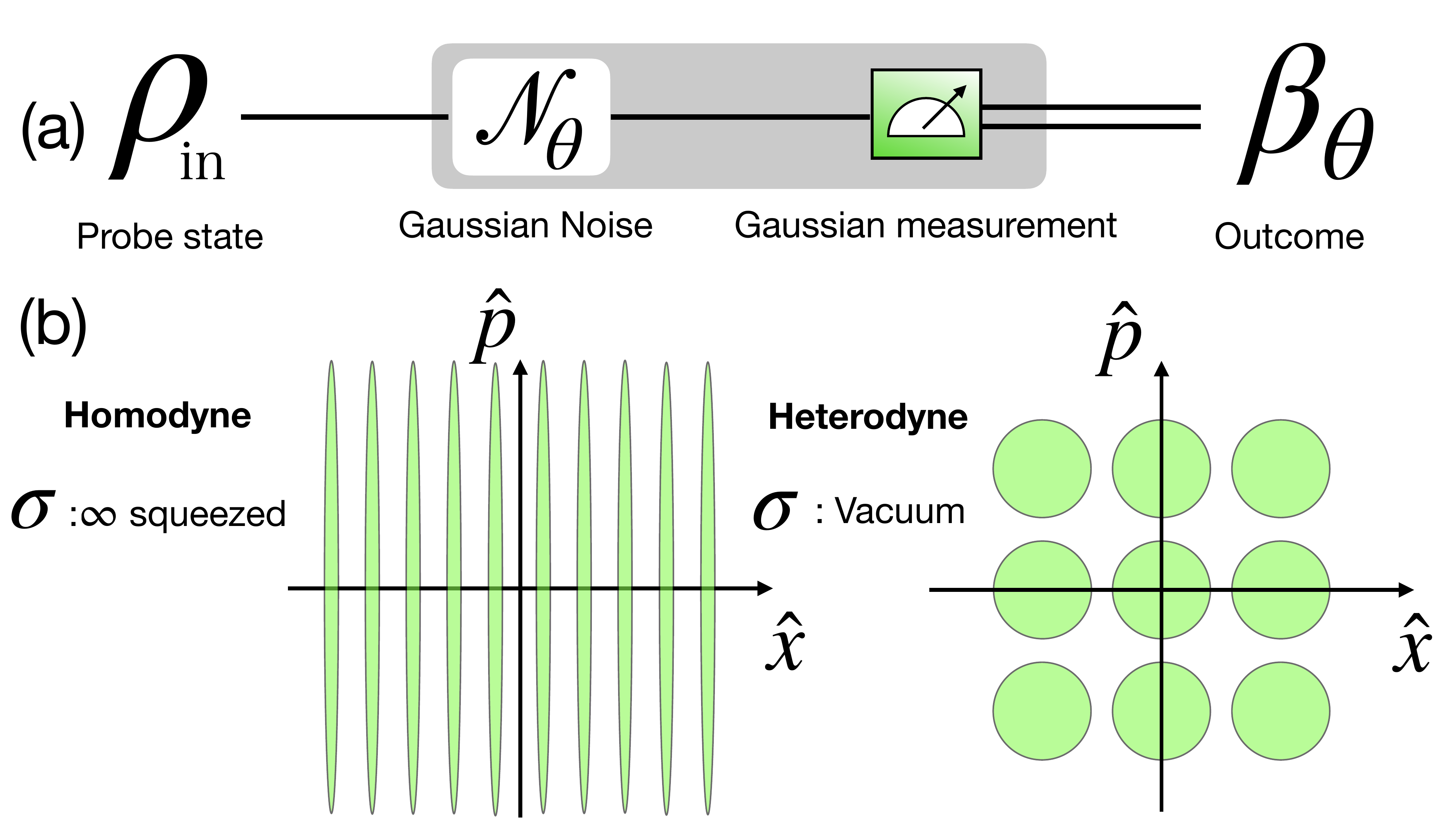}
\caption{(a) Gaussian measurement estimation. In estimating a noisy measurement device subject to an unknown process $\mN_\theta$, the task is to identify the optimal probe state, $\rho$, from the outcome distribution $\beta_{\theta}$. (b) POVM elements in phase space. The probability of obtaining $\alpha$ from the measurement is interpreted as the overlap between the displaced seed state and the probe state. For homodyne measurement, the seed state $\sigma$ is an infinitely squeezed vacuum. For heterodyne measurement, the seed state is the vacuum state. }
\label{fig: general}
\end{figure}

In contrast, in quantum detector estimation, the task is to estimate an unknown quantum measurement whose POVM depends on parameter $\theta$, as $\Pi_\theta \equiv \{\Pi_{x\theta}\}_x$. The detector QFI (DQFI) maximizes the CFI from the outcome distribution $\{\Prob_\theta(x)\}_x = \{\Tr[\rho \Pi_{\theta}]\}_x$ over all possible probe states $\rho_{\mathrm{in}}$. The parameter may describe detector noise, or other intrinsic properties of the detector, as illustrated in Fig.~\ref{fig: general}. For discrete-variable measurements, it was shown in Ref~\cite{PrecisionBounds} that the quantum Fisher information, $\mF^\mathrm{max}_\theta$, is given by the spectral DQFI $\mI^{DV}$,
\bal
\max_{\rho_\mathrm{in}} \mF_\theta{[\rho_{\mathrm{in}}, \Pi_\theta]} 
\eqqcolon \mF_\theta^\mathrm{max} \le \mI^{DV}[\Pi_\theta] \, ,
\label{eq: CFI DQFI}
\eal
where
\begin{equation}
 \mI^{DV} \coloneqq \left \Vert \, Q_\theta^{\text{DV}} \, \right \Vert_\mathrm{sp}^2  \, , \quad 
 Q_\theta^{\text{DV}} \coloneqq \sum_x \mL_{x\theta} \Pi_{x\theta}  \mL_{x\theta} \, ,
 \label{eq: dqfi dv defin}
\end{equation}
and~$\Vert A\Vert_{\text{sp}}^2$ denotes the largest eigenvalue of operator~$A$ and the SLD operators $\{\mL_{x\theta}\}_x$ are defined through $2\partial_\theta \Pi_{x\theta} \coloneqq \mL_{x\theta} \Pi_{x\theta} + \Pi_{x\theta} \mL_{x\theta}$. The DQFI in Eq.~\eqref{eq: dqfi dv defin} establishes a lower bound on the minimum MSE of any unbiased estimator for discrete-variable detector estimation, given by~$(N\mI^{DV})^{-1}$, referred to as the detector QCRB.

To extend the DQFI framework to CV systems, we first introduce the Gaussian formalism used in this work. For single-mode Gaussian systems described by infinite-dimensional Hilbert space $\mH = L^2(\mbR)$, the systems are characterized by annihilation and creation operators $\hat{A} \coloneqq (\hat{a}, \hat{a}^\dagger)^\top$, where $\hat{a} = \frac{1}{\sqrt{2}}(\hat{x}+i \hat{p})$ and $\hat{x}$ and $\hat{p}$ are the canonical quadrature operators. Gaussian states are fully characterized by their first and second moments, namely, the mean vector $d$ and the covariance matrix $\Sigma$, respectively. Adopting the complex convention~\cite{Safranek_2019, Adesso_2014, PhysRevA.49.1567}, we define, $d^m \coloneq \Tr[\hat{A}^m \rho]$, $\Sigma^{m,n} \coloneq \Tr[\{\Delta\hat{A}^m,{\Delta\hat{A}^{n\dagger}}\}\rho] $ where $\{\cdot, \cdot\}$ denotes the anti-commutator and $\Delta\hat{A}\coloneq \hat{A}-d$.

We focus on Gaussian CV measurements, where the measurement outcomes form a Gaussian distribution for any Gaussian input state. The POVM of any Gaussian measurement $\Pi_G \coloneq \{\Pi_\alpha^G d^2\alpha\}_\alpha$ can be written as~\cite{PhysRevA.66.032316, Weedbrook_2012, Oh2019Optimal}
\bal
\Pi_\alpha^G d^2 \alpha= \frac{1}{\pi}\hat{D}(\alpha) \sigma \hat{D}(\alpha)^\dagger d^2 \alpha \quad (\alpha \in \mbC) \, ,
\label{POVM element}
\eal
where $\hat{D}(\alpha) \coloneq \exp(\alpha \hat{a}^\dagger - \alpha^* \hat{a})$ is the displacement operator. The seed state~$\sigma$ defines the POVM projection in phase space and is represented by a single-mode Gaussian state~$(d,\Sigma$). The displacement translates the seed state across the phase space so that $\int \Pi_{\alpha}^{G} d^2 \alpha{=}\mathbb{I}$. Special cases of this measurement include homodyne detection, where $\sigma$ is an infinitely squeezed state, and heterodyne detection, where $\sigma$ is the vacuum~\cite{Oh2019Optimal}.  Fig.~\ref{fig: general} (b) illustrates the roles of the seed state and displacement for Gaussian measurements.

\textbf{\emph{Gaussian DQFI}.\,---}
We first consider estimating a single real parameter, $\theta \in \mathbb{R}$, of a Gaussian measurement. This parameter could correspond to some intrinsic property of the detector or to the effect of noise from external sources. This includes Gaussian noise that preserves the Gaussian nature of the measurement.

In light of the DQFI framework for DV measurements~\cite{PrecisionBounds}, we first define the operator $Q_\theta$, which is the CV equivalent of the operator~$Q_\theta^{\text{DV}}$ from Eq.~\eqref{eq: dqfi dv defin}.
\begin{definition}[DQFI operator]
\label{defn:Qop}
For SLD operators $\{\mL_{\alpha\theta}\}_\alpha$ of a POVM~$\{\Pi_{\alpha \theta}\}_\alpha$ (Eq.~\eqref{POVM element}), define the DQFI operator $Q_\theta$ as
\bal
Q_\theta \coloneqq \int_{\alpha\in \mbC} \mL_{\alpha\theta}\Pi_{\alpha\theta} \mL_{\alpha\theta}
 d^2\alpha. 
\label{eq: DQFI}
\eal
\end{definition}
\noindent In contrast to the discrete-variable case in Eq.~\eqref{eq: CFI DQFI}, here the QCRB given by $1/\Vert Q_\theta \Vert^2_\mathrm{sp}$ is not always informative, because the largest eigenvalue $\Vert Q_\theta \Vert^2_\mathrm{sp}$ may be unbounded for CV quantum systems. Therefore, a practically relevant precision limit requires incorporating energy constraints on the input state, such as through~$\langle\hat{N}\rangle_{\rho_\mathrm{in}} \coloneqq \Tr[\hat{N}\rho_{\text{in}}] \le E$, where $\hat{N}\coloneq \hat{a}^\dagger \hat{a}$ is the number operator. Under this constraint, the maximum CFI (from Eq.~\eqref{eq: CFI DQFI}) can be bounded by the maximum value of ~$\Tr[Q_\theta \rho_{\text{in}}]$ over eligible states~$\rho_{\text{in}}$ which may be finite.

\begin{definition}[DQFI for CV system]
\label{defn:DQFICV}
Define the DQFI~$\mI_D$ for a Gaussian measurement~$\Pi_\theta$ subject to an input energy constraint~$E$ as
\bal
\mI_{D}[\Pi_\theta] \coloneqq \sup_{\langle\hat{N}\rangle_{\rho_\mathrm{in}}\le E}\Tr[Q_\theta\rho_{\text{in}}] \, ,
\label{eq: dqfi for sld}
\eal
leading to the precision bound~$(N\mI_{D})^{-1}$
on the minimum MSE.
\end{definition}

To explicitly derive the SLD operator, $\mL_{\alpha\theta}$, for this setting, we first formulate a parameter-dependent POVM for a Gaussian detector. We consider a general parameter-dependent displacement operator~$\hat{D}(\beta_\theta)$ with $\beta_\theta(\alpha, \alpha^*) \coloneq f_\theta \alpha + g_\theta \alpha^* + h_\theta$, where $f_\theta, g_\theta$ and~$h_\theta$ are complex functions of $\theta$. The parameter-dependent Gaussian POVM can then be expressed in the general form
\begin{equation}
\begin{aligned}
\Pi_{\alpha\theta}^G d^2 \alpha &=\frac{\det[J_\theta]}{\pi}\hat{D}( \beta_\theta(\alpha, \alpha^*))\sigma_\theta \hat{D}^\dagger(\beta_\theta(\alpha, \alpha^*)) d^2 \alpha \, ,
\label{parameter povm}
\end{aligned}
\end{equation}
where $J_\theta$ denotes the Jacobian of the variable conversion. The detector SLD operators~$\mL_{\theta, \alpha}$ for this Gaussian POVM can now be explicitly computed in terms of the first and second moments of the seed state~($d_\theta, \, \Sigma_\theta$) and the Jacobian~$J_\theta$ (see supplementary material \ref{supp: proof of main theorem})~\cite{Porat1985ComputationOT, Monras2013nxm, Safranek_2019}.

Importantly, although the detector SLD operator depends on quantities beyond the seed state's moments, its explicit expression enables us to evaluate the DQFI operator efficiently and analytically, leading to one of our main results below.

\begin{theorem}[Gaussian DQFI operator]
\label{thm:main}
For the parameterized Gaussian POVM in Eq.~\eqref{parameter povm}, the DQFI operator~$Q_\theta$ from Definition~\ref{defn:Qop} is at most quadratic in the mode operators,
\begin{equation}
  Q_\theta
  = \mathcal I_Q[\sigma_\theta]\,I
  + \hat{A}^\dagger \mathcal M \hat{A}
  + \big( b^\dagger \hat{A} + \mathrm{h.c.}\big)
  + c_0 \,I ,
  \label{eq:Qmoment}
\end{equation}
where
\begin{equation}
\begin{gathered}
\vec{h} = (h_\theta, h_\theta^*)^{\top}, \quad 
 V_\theta = (\partial_\theta J_\theta)\, J_\theta^{-1}, \\
  \mathcal M = 2\,V_\theta^\dagger \Sigma_\theta^{-1} V_\theta ,\quad
   b = 2\,V_\theta^\dagger \Sigma_\theta^{-1} D_\theta \vec h ,\\
  c_0 = 2\,(D_\theta\vec h)^\dagger \Sigma_\theta^{-1} (D_\theta \vec h)
           + R_V - 2\,\Tr \big[\Sigma_\theta^{-1} V_\theta\, \partial_\theta \Sigma_\theta\big],
\end{gathered}
\label{eq:Mbc}
\end{equation}
and~$\mathcal I_Q[\sigma_\theta]=\mathrm{Tr}[\sigma_\theta L_\theta^2]$ is the state QFI of the seed state, $R_V$ is a scalar depending only on $V_\theta$ and~$\Sigma_\theta$. Also, we define the derivative~$D_\theta \vec h \coloneqq \partial_\theta \vec h- V_\theta \vec h$. (see Eq.~\eqref{eq:DQFIOperatorConstants} in Supplementary Material~\ref{supp: proof of main theorem}).\label{thm: dqfi operator}
\end{theorem}

Theorem~\ref{thm:main} decomposes the information extractable from a Gaussian measurement into four distinct terms. The first term coincides with the seed-state QFI~$\mathcal{I}_Q$, representing parameter information extractable from $\sigma_\theta$ via state estimation tools. The remaining three terms arise from the parameter dependence of the displacement operator and are therefore absent from the state QFI alone. The structure of the DQFI operator highlights both the connection and the intrinsic distinction between Gaussian measurement estimation and quantum state estimation.

We note that $V_\theta$ captures how the measurement outcome $\beta_\theta$ drifts due to changes in the parameter. This means the quadratic term in Eq.~\eqref{eq:Mbc} couples this $\beta_\theta$ drift and the seed state's covariance parameter contribution. Physically, this term shows that our ability to extract parameter information from the outcome shift~$(\alpha, \alpha^*) \mapsto (\beta_\theta, \beta_\theta^*)$ is constrained by the covariances of the seed state, not merely by those of the probe state. This means, for instance, that a thermalized seed state becomes less sensitive than a vacuum seed state, whereas a squeezed seed state may improve sensitivity. The third, linear term couples the origin drift rate~$D_\theta \vec{h}$ to the probe's first moments through the matrix~$b$. For parameter-dependent drift~($D_\theta \vec{h} \neq 0$), displaced input states can amplify this effect and thereby extract more information from the measurement. The constant term~$c_0$ is a scalar that is independent of the probe state.

Using Theorem~\ref{thm:main}, we can now evaluate the DQFI that maximizes~$\Tr[Q_\theta \rho_{\mathrm{in}}]$ over feasible states~$\rho_\mathrm{in}$ for a given detector estimation problem. For any input probe state $\rho_{\mathrm{in}}\,$,
\begin{equation}
\begin{aligned}
  \Tr[Q_\theta \rho_{\mathrm{in}}]
  = & \mathcal{I}_Q[\sigma_\theta] 
  + 2 \, \mathcal M_{11} \langle \hat N\rangle_{\rho_{\mathrm{in}}}
  + 2\, \Re \big[\mathcal M_{21}\langle \hat a^2\rangle_{\rho_{\mathrm{in}}}\big] \\
  &+ 2\,\Re \big[\ell_\theta\langle \hat a\rangle_{\rho_{\mathrm{in}}}\big]
   + C_0 ,\
\end{aligned}
  \label{eq:functional}
\end{equation}
where~$C_0 \coloneqq \mathcal M_{11} + c_0$ and~$\ell_\theta \coloneqq b_2 + b_1^*$. The analysis of the DQFI scaling with the energy constraint provides the following proposition.

\begin{prop}[Closed-form energy-constrained DQFI]
\label{prop:closed}
The supremum in Definition~\ref{defn:DQFICV} is attained by a Gaussian probe. In the drift-free case $\ell_\theta=0$ (in particular whenever $h_\theta=0$) it is
\begin{equation}
\begin{aligned}
  \mathcal I_D[\Pi_\theta]
  &= \mathcal I_Q[\sigma_\theta] + 2E\mathcal{M}_{11}+C_{0} + 2|\mathcal M_{12}|\sqrt{E(E+1)} \\
  &= O(2\,\|\mathcal M_\theta\|^2_{\rm sp}\, E).
\end{aligned}
  \label{eq:ID}
\end{equation}
achieved by a squeezed vacuum of energy $E$ with its squeezing axis fixed by $\arg\mathcal M_{21}$. Also, for $\ell_\theta\neq0$ the optimal probe is a displaced squeezed vacuum, and the asymptotic form of DQFI can be represented as depending on the ratio $\vert \ell\vert / \vert \mathcal{M}_{21}\vert$ (Supplementary Material~\ref{Closed-form Gaussian DQFI bound
for~$h=0$}). 
\end{prop}

Hereafter, we consider the $h_\theta = 0$ case since many practically motivated examples fall within this class. Eq.~\eqref{eq:ID} is the central practical result of this work: the energy-constrained DQFI scales linearly with the probe energy when $\|\mathcal M_\theta\|^2_{\rm sp}$ is finite, and is maximized by a Gaussian probe.

Eq.~\eqref{eq: dqfi for sld} may or may not be tight, i.e., there may or may not exist a probe $\rho_{\text{in}}$ with CFI equal to $\mI_D$. Similar to previous cases~\cite{PrecisionBounds, Alipour_2015}, non-Hermitian SLD (nSLD) operators can also give us a valid bound on CFI. To further tighten the DQFI, we define nSLD DQFI as follows.

\begin{definition}[Extended DQFI] For any set of non-Hermitian SLD operators $\{\tilde{\mL}_{\alpha, \theta}\}_\alpha$ defined as $2\partial_\theta \Pi_{\alpha, \theta} = \tilde{\mL}_{\alpha, \theta}^\dagger \Pi_{\alpha, \theta}+ \Pi_{\alpha, \theta}\tilde{\mL}_{\alpha, \theta}$, we define extended DQFI of POVM $\{\Pi_{\alpha, \theta}\}$ as
\bal
\tilde{\mI}_{D}[\Pi_\theta] \coloneqq \sup_{\langle\hat{N}\rangle_{\rho_\mathrm{in}}\le E}\Tr[\tilde{Q}_\theta\rho_{\text{in}}] \, ,
\label{eq: dqfi of nsld}
\eal
where $\tilde{Q}_\theta \coloneqq \int_{\alpha\in \mbC} \tilde{\mL}_{\alpha, \theta}^\dagger \Pi_{\alpha\theta} \tilde{\mL}_{\alpha, \theta} d^2\alpha$.
\end{definition}
The extended DQFI $\tilde{\mI}_{D}[\Pi_\theta]$ also provides valid precision bounds on the CFI. Note that we have a choice of nSLD operators, which provides different values of $\tilde{\mI}_{D}[\Pi_\theta]$. Thus, optimizing the nSLD operators is important to further tighten the bound. In the physical examples considered below, we present $\tilde{\mI}_{D}$ when it produces a tighter bound than the original DQFI $I_{D}$.  

\begin{figure*}
\centering
\includegraphics[width=0.95\linewidth]{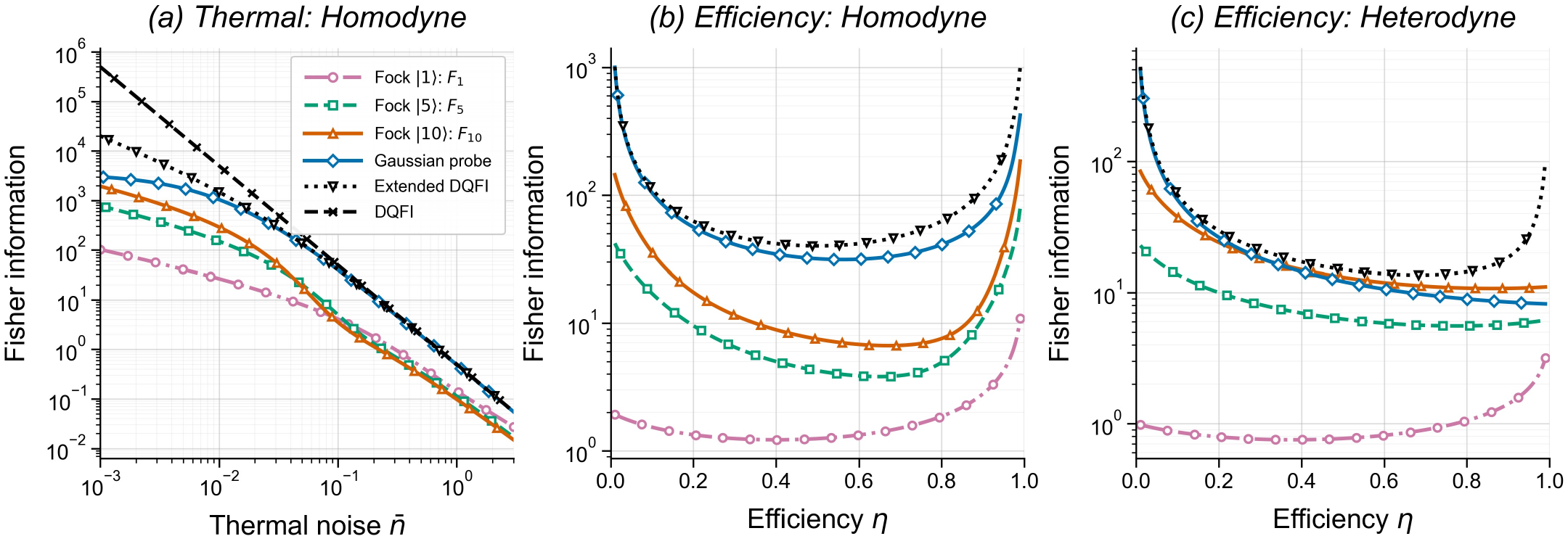}
\caption{Comparison between CFI of Gaussian probe, non-Gaussian probe, and DQFI, assuming a maximum energy of $E {=} 10$ for all probes. Fock probes $\ket{k}$ have energy $k \le E$. For a comparison at fixed total energy, see Supplementary Material \ref{supp: examples}. (a) Thermal noise estimation for homodyne detection. It can be seen that an optimal Gaussian probe, which is a squeezed vacuum, gets close to the DQFI bound, whereas a Fock probe cannot saturate the bound. (b), (c) Efficiency estimation of Homodyne detection and Heterodyne detection, respectively. Similar to the thermal noise estimation case, each plot shows the Fisher information of different efficiency parameters. For all examples presented, the Gaussian probe represents the optimal displaced squeezed vacuum state. Especially for thermal noise estimation (a), the optimal Gaussian state is a squeezed state.}
\label{fig: main plot}
\end{figure*}

\textbf{\emph{Examples}.\,---} Now we apply our general technique to specific parameterized POVMs corresponding to practically relevant measurement calibration problems, and compare the DQFI with CFI from Gaussian probes. For homodyne detection, we consider $\hat{x}$ quadrature detection without loss of generality. For the input, we consider the most general Gaussian probe state, that is a displaced squeezed thermal state characterized by three parameters: mean thermal photon number~$n_\mathrm{th} \ge 0$, squeezing parameter~$r\in \mbR$, and displacement~$\alpha \in \mbC$. By rotating to the appropriate direction as the $\hat{x}, \hat{p}$ quadratures, we can consider $r \in \mbR$ without loss of generality. We take $r>0$ to denote that the state is $\hat{x}$-squeezed and $r<0$ to refer to $\hat{p}$-squeezed. Importantly, we find that the optimal mean thermal photon number is always zero, which can be explained by the convexity of CFI~\cite{Zamir1998APO, Ferrie_2014}. Below, we denote the mean photon number of the displaced-squeezed state as $E = |\alpha|^2 + \sinh^2 r$. From the relation $2E + 1 = \braket{x^2} + \braket{p^2}$ and the uncertainty principle $\braket{\hat{x}^2} \braket{\hat{p}^2}\ge \frac{1}{4}$, the minimum value of $\braket{\hat{x}^2}$ for a given $E$ is $\frac{1}{2} + E -\sqrt{E(E + 1)}$. Unless otherwise specified, $\braket{\hat{x}^2}$ in the following analysis denotes this minimum value. For each example below, we provide a detailed analysis in Supplementary Material \ref{supp: examples}.

\noindent \textbf{Thermal noise.} Thermal noise of Gaussian detectors adds phase-insensitive classical noise to the seed state, transforming its covariance matrix as~$\Sigma \to \Sigma + 2\bar{n}I$. For estimating the added mean thermal photon number~$\bar{n}$, the DQFI $I_{D}$ can be obtained as the state QFI of the seed state $\mI_Q [\sigma_{\bar{n}} ]$, and provides a valid bound on the CFI of any probe state with any energy constraint. We show that the bound can be further tightened by considering the nSLD operators, leading to the extended DQFI as
\bal
\tilde{\mI}_D
  &=\begin{cases}
  \displaystyle \frac{1}{2\bar{n}(\bar{n}+2\braket{\hat{x}^2})}\quad \text{(Homodyne)} 
\\[9pt]
\displaystyle \frac{\bar{n} + (2\bar{n} + 1)E}{\bar{n}(\bar{n}+1)(\bar{n} + 1 + (2\bar{n} + 1)E)}\quad \text{(Heterodyne)} 
  \end{cases}
\label{dqfi efficency_m}
\eal
Importantly, in the high energy limit, for both detection schemes, $\tilde{I}_{D}$ converges to $I_{D}$, which coincides with the seed state QFI as $\mI_D = \mI_Q [\sigma_{\bar{n}} ]$. Therefore, the DQFI suffices to provide a useful asymptotic bound.

We note that the CFI for Gaussian state estimation can be written as~\cite{Cenni2022thermometryof} 
\begin{equation}
\label{eq:CFIthermal_m}
\mF_{\mathrm{Gauss}}^\mathrm{max}=
  \begin{cases}
    \displaystyle \frac{1}{2\bar{n}(\bar{n}+2\braket{\hat{x}^2}) +  2\braket{\hat{x}^2}^2}, \quad \text{(Homodyne)} \\[10pt]
    \displaystyle     \displaystyle \max\bigg\{\frac{1}{(\bar{n}+1)^2}, \\ \displaystyle \quad \quad \frac{(\bar{n} + 1)^2 + (2\bar{n} + 3)E + 2E^2}{[(\bar{n} + 1)^2 + (2 \bar{n} + 1)E]^2}\bigg\} . \quad\text{(Heterodyne)}   \\
  \end{cases}
\end{equation}

The comparison between the CFI in Eq.~\eqref{eq:CFIthermal_m} and the extended DQFI in Eq.~\eqref{dqfi efficency_m} clearly shows that a Gaussian probe state can achieve near-optimal precision. For homodyne detection, as energy increases, we can take smaller $\braket{\hat{x}^2}$, leading to CFI approaching DQFI. Figure~\ref{fig: main plot} (a) illustrates the Fisher information for Gaussian states and the DQFIs for Homodyne estimation. For comparison, we also consider Fock states as non-Gaussian probes, because they are commonly used as non-Gaussian resources in similar parameter estimation tasks~\cite{Wang_2020, Ullah_2025}. Interestingly, the Fock state offers no advantage and performs worse in most scenarios than the optimal Gaussian probe, that is, a squeezed vacuum state. These results demonstrate that Gaussian probes are sufficient to provide near-optimal precision in estimating thermal noise of Homodyne detection, particularly in the noisy regime. For heterodyne detection, the extended DQFI coincides with the Gaussian CFI on vacuum probe's optimality for $E = 0$. In more general settings, we note that both CFI and extended DQFI share the same scaling for large $E$ and $\bar{n}$.

\noindent \textbf{Efficiency.} We then consider the characterization of a lossy Gaussian detector~\cite{Jonsson_2022, PhysRevA.79.040305}. The standard model for simulating the detector inefficiency is to place a beam-splitter before the measurement. Denoting the efficiency of the detector by $\eta$, the action of the beam-splitter transforms $
\Sigma \to \frac{\Sigma}{\eta} + \frac{1-\eta}{\eta}I$ leading to $
\beta_\eta= \eta^{-\frac{1}{2}}\alpha$. With this, the extended DQFI can be calculated
\bal
\tilde{\mI}_D
  &=\begin{cases}
\displaystyle \frac{E}{\eta(1-\eta)}\quad\text{(Homodyne)}, \\[12pt]
 \displaystyle \frac{E(1 + (1-\eta)E)}{\eta(1-\eta)(1 +(2-\eta)E)}\quad\text{(Heterodyne)} .\\
  \end{cases}
\label{dqfi efficency}
\eal
Although the $\tilde{I}_{D}$ here can always provide a tighter bound on CFI than the original DQFI, it is important to note that $\tilde{I}_{D}$ has the same leading order as the original DQFI for both cases. 

 Interestingly, the extended DQFI of homodyne detection coincides with the QFI for quantum channel estimation of loss. However, our DQFI framework eliminates the need to optimize over both the probe and the measurement, as generally required in channel estimation~\cite{Demkowicz_Dobrza_ski_2012, PhysRevA.79.040305, Nair_2018}. Our framework further reveals that, under any mean-energy constraint, the extended DQFI can be approached arbitrarily closely by a non-Gaussian probe consisting of a classical mixture of the vacuum with high probability and a high-energy squeezed vacuum with low probability. Fig.~\ref{fig: main plot} (b) and (c) show the CFI for the Gaussian probe and the Fock probe, alongside the DQFI. While previous analysis of efficiency estimation only considered Fock and coherent state probes~\cite{Barbieri_2016}, our results show that displaced squeezed states can outperform Fock states. 
\\

\textbf{Phase shift.} We consider the estimation of a phase shift, ~$U_\theta =  e^{i\theta \hat{N}}$, imparted by a Gaussian measurement, which is a well-studied problem in state estimation~\cite{Oh2019Optimal, PhysRevA.79.033834, Šafránek_2015}. In this case, the measurement involves parameter-dependent displacements~(Eq.~\eqref{parameter povm}) with $\beta_\theta = e^{i\theta}\alpha$ and transforming the seed state covariance matrix~$\Sigma$ into~$R^\top(\theta)\Sigma R(\theta)$ where~$R(\theta)$ is the phase rotation operator. For heterodyne detection, the extended DQFI can be written as
\bal
\tilde{\mI}_D = 4 E + 4 \quad\text{(Heterodyne)}.
\label{eq:dqfiPhase}
\eal
The optimal Gaussian probe state is a squeezed state, and its CFI can be calculated as
\begin{equation}
\mF_{{\mathrm{Gauss}}}^\mathrm{max} = 4E, \quad \text{(Heterodyne)}.
\label{eq:cfiPhase}
\end{equation}
In fact, further minimization of the extended DQFI allows zero DQFI for $E = 0$, which reflects the natural intuition that the vacuum state cannot provide any information about the phase shift. Notably, the Gaussian bound and the extended DQFI differ only in their constant terms and agree asymptotically ($\lim_{E\to \infty} \mF^\text{max}_{\text{Gauss}} / \tilde{\mI}_D = 1$). This fact clearly shows that a Gaussian probe state can capture optimal energy scaling. 

For homodyne detection, we get an operator $Q_\theta$ whose eigenvalues are unbounded. This can be justified by considering a non-Gaussian probe $\ket{\psi}_\mathrm{in} = \sqrt{1-\varepsilon_k} \ket{0} + \sqrt{\varepsilon_k} \ket{k}$ ~\cite{Rivas_2012}. The energy of this probe state is $\epsilon_k k$. By choosing an arbitrarily large $k$, and consequently taking $\epsilon_k = E/k$ with fixed $E$, it provides arbitrarily large CFI, as $\mF_\theta \sim O(k\sqrt{N})$. Therefore, unbounded DQFI correctly captures the features of the system's sensitivity. Although this is true, CFI with Gaussian probes has high efficiency with $\mF_{\text{Gauss}} \sim O(E^2)$, and large $k$ is required to beat the Gaussian probes (See Supplementary Material \ref{supp: phase shift}).

Beyond estimating noise and loss in Gaussian detectors, we can also characterize their internal characteristics. As a practically relevant example, we consider a POVM with the parameter-dependent transformation $\beta_\theta = (1+\theta)\alpha$ (see Eq.~\eqref{parameter povm}). This models a detector with an unknown electronic gain, whereby the measurement outcomes are rescaled by $1/(1+\theta)$. Here $\theta = 0$ corresponds to the nominal gain. This POVM cannot be represented by a parameter-independent POVM with Gaussian noise, posing a unique detector-estimation problem. The DQFI in this scenario can be written as follows 
\bal
\mI_D=\frac{4}{(1+\theta)^2}(E + 1),\quad\quad\quad\text{(Heterodyne)} 
\label{borading}
\eal
and can be saturated with a non-Gaussian Fock state probe. In comparison, the maximum CFI with a Gaussian probe state is found to be 
\begin{equation}
    \mF^{\mathrm{max}}_{{\mathrm{Gauss}}} 
     =\frac{4\big(E+2-\sqrt{E+1}\big)}{(1+\theta)^2} , \quad (\text{Heterodyne}).\
     \label{borading CFI}
\end{equation}
Remarkably, the optimal Gaussian probe achieves at least 75\% of the DQFI for any mean energy $E$. The relative gap, $\Delta_E =\big(\mI_D - \mF^{\mathrm{max}}_{G,\theta}\big)/\mF^{\mathrm{max}}_{G,\theta} \sim \mO\big(\frac1{\sqrt{E}}\big)$ vanishes as~$1/\sqrt{E}$ in the high-energy limit, indicating that the relative advantage of non-Gaussian probes diminishes with increasing energy. 

As in phase estimation, the DQFI for homodyne detection is unbounded, and the same non-Gaussian state $\ket{\psi}$ yields arbitrarily large CFI, justifying the unbounded DQFI.

\textbf{\emph{Discussions}.\,---} A unique feature of
CV detector estimation appears in heterodyne phase estimation, where the Hermitian SLD operators lead to~$Q_\theta = 4 \hat{N} + 8$ (the chosen nSLD operators reduce this to~$\tilde{Q}_\theta = 4 \hat{N} + 4$). Subject to energy constraints, the largest eigenvector of~$Q_\theta$ (or~$\tilde{Q}_\theta$) is a Fock state and achieves exactly zero CFI since it accrues only a global phase, thereby producing an outcome distribution independent of the parameter~$\theta$. This marks a deviation from the DV detector estimation theory~\cite{PrecisionBounds}, where the largest eigenvector generally constitutes a good, if not optimal, probe state. Mathematically, this is because the first inequality in the CV DQFI derivation (Eq.~\eqref{eq: dqfi bound constricution} in Appendix~\ref{supp: dqft summary}) maximally overestimates the information content, and physically, it arises because~$Q_\theta$ (and~$\tilde{Q}_\theta$) commutes with the phase unitary generator,~$\hat{N}$, so eigenstates of~$Q_\theta$ are insensitive to the parameter. More generally, whenever the generator of a unitarily encoded parameter commutes with~$Q_\theta$, and both operators have non-degenerate spectra, the eigenvectors of~$Q_\theta$ provide no information about the parameter: a situation with no counterpart in DV detector characterization.

Finally, our CV DQFI provides a framework for investigating entanglement-enhanced detector estimation. Recall the classical limit for parameter estimation where the estimation variance scales as $\mO(N^{-1})$. $N$ is the number of repetitions of the experiment. By considering entangled probes across $N$ identical copies of a Gaussian detector, we find that the DQFI can contain a contribution quadratic in $N$, suggesting that Heisenberg scaling,~$\mO(N^{-2})$, may be achievable. Similar quantum enhancements were observed in DV detector estimation~\cite{PrecisionBounds} and channel estimation~\cite{Conlon_2023}. This result is also reminiscent of the superadditivity of Fisher information recently reported for single-parameter state estimation when restricted to Gaussian measurements~\cite{navarro2025superadditivityfisherinformation, liu2026gaussianfisherinformationsuperadditive}.

\setlength{\parskip}{0pt}
\textbf{\emph{Conclusions}.\,---}
We establish fundamental precision bounds for Gaussian measurement estimation in continuous-variable systems under an explicit energy constraint. The analytical expression for the Gaussian DQFI operator reveals contributions to estimation precision arising from both the seed state and the displacement of the measurement, highlighting both the connection and distinction between Gaussian state and detector estimation. Our results show explicitly how the usefulness of quantum resources depends fundamentally on the parameter being estimated. The same Fock probe maximizing the DQFI yields zero classical Fisher information for heterodyne phase estimation, yet attains the ultimate precision for detector gain estimation. 

Through a range of practically relevant examples, including thermal noise, detection efficiency, phase shifts and readout gain, we investigate the role of squeezing and non-Gaussianity in approaching these bounds. While non-Gaussian probes can offer an advantage at finite energies, Gaussian probes asymptotically approach the ultimate precision in many of the scenarios considered. These findings establish practical benchmarks for Gaussian detector calibration in many relevant settings and highlight the potential of experimentally accessible Gaussian resources for precise characterization of CV detectors.

\textbf{\emph{Data availability}.\,---}
The data that support the findings of this article are available from the authors upon reasonable request.

\textbf{\emph{Disclosure of AI use}.\,---} OpenAI's ChatGPT models 6 Astra were used to assist with double-checking derivation strategies and proofreading. The authors reviewed and verified the outputs and take full responsibility for the content of this work.

\textbf{\emph{Acknowledgment}.\,---} 
We are grateful to Jayne Thompson and Ranjith Nair for giving us comments on the preliminary version of the manuscript. This work was supported by the National Research Foundation, Republic of Korea (RS-2024-00509800), partially supported by the Australian Research Council Centre of Excellence for Quantum Computation and Communication Technology (Project No. CE260100009). J.Z. acknowledges support from the Australian Research Council Discovery Early Career Research Award, Grant No. DE260101046.

\let\oldaddcontentsline\addcontentsline
\renewcommand{\addcontentsline}[3]{}

\bibliography{myref_linked}

@article{PrecisionBounds,
  title = {Precision bounds for characterising quantum measurements},
  volume = {17},
  ISSN = {2041-1723},
  url = {http://dx.doi.org/10.1038/s41467-026-68529-7},
  DOI = {10.1038/s41467-026-68529-7},
  number = {1},
  journal = {Nat. Commun.},
  publisher = {Springer Science and Business Media LLC},
  author = {Das,  Aritra and Yung,  Simon K. and Conlon,  Lorcán O. and Erkılı\c{c},  \"{O}zlem and Walsh,  Angus and Kim,  Yong-Su and Lam,  Ping K. and Assad,  Syed M. and Zhao,  Jie},
  pages = {1821},
  year = {2026},
  month = jan 
}

@article{Oh2019Optimal,
  title        = {Optimal Gaussian measurements for phase estimation in single-mode Gaussian metrology},
  author       = {Oh, Changhun and Lee, Changhyoup and Rockstuhl, Carsten and Jeong, Hyunseok and Kim, Jaewan and Nha, Hyunchul and Lee, Su-Yong},
  journal      = {Npj Quantum Inf.},
  volume       = {5},
  number       = {1},
  pages        = {10},
  year         = {2019},
  doi          = {10.1038/s41534-019-0124-4},
  url          = {https://doi.org/10.1038/s41534-019-0124-4},
}

@article{quantumestimationparis,
author = {PARIS, MATTEO G. A.},
title = {QUANTUM ESTIMATION FOR QUANTUM TECHNOLOGY},
journal = {Int. J. Quantum Inf.},
volume = {07},
number = {supp01},
pages = {125-137},
year = {2009},
doi = {10.1142/S0219749909004839}
}

@article{Helstrom1969,
  author       = {Helstrom, Carl W.},
  title        = {Quantum Detection and Estimation Theory},
  journal      = {J. Stat. Phys.},
  volume       = {1},
  number       = {3},
  pages        = {231--252},
  year         = {1969},
  doi          = {10.1007/BF01007479},
}

@article{Safranek_2019,
  doi = {10.1088/1751-8121/aaf068},
  url = {https://dx.doi.org/10.1088/1751-8121/aaf068},
  year = {2018},
  month = {dec},
  publisher = {IOP Publishing},
  volume = {52},
  number = {3},
  pages = {035304},
  author = {{\v{S}}afr{\'a}nek, Dominik},
  title = {Estimation of Gaussian quantum states},
  journal = {J. Phys. A: Math. Theor.}
}

@article{Cenni2022thermometryof,
  doi = {10.22331/q-2022-06-23-743},
  url = {https://doi.org/10.22331/q-2022-06-23-743},
  title = {Thermometry of {G}aussian quantum systems using {G}aussian measurements},
  author = {Cenni, Marina F.B. and Lami, Ludovico and Ac{\'{i}}n, Antonio and Mehboudi, Mohammad},
  journal = {{Quantum}},
  issn = {2521-327X},
  publisher = {{Verein zur F{\"{o}}rderung des Open Access Publizierens in den Quantenwissenschaften}},
  volume = {6},
  pages = {743},
  month = jun,
  year = {2022}
}

@misc{Monras2013nxm,
    author = "Monras, Alex",
    title = "Phase space formalism for quantum estimation of {G}aussian states",
    eprint = "1303.3682",
    archivePrefix = "arXiv",
    primaryClass = "quant-ph",
    doi = "10.48550/arXiv.1303.3682",
    month = {Mar},
    year = "2013"
}

@misc{ferraro2005gaussianstatescontinuousvariable,
      title={Gaussian states in continuous variable quantum information}, 
      author={Alessandro Ferraro and Stefano Olivares and Matteo G. A. Paris},
      year={2005},
      eprint={quant-ph/0503237},
      archivePrefix={arXiv},
      primaryClass={quant-ph},
      url={https://arxiv.org/abs/quant-ph/0503237}, 
}

@article{Hackl2020ken,
    author = "Hackl, Lucas and Bianchi, Eugenio",
    title = {{Bosonic and fermionic Gaussian states from K{\"a}hler structures}},
    eprint = "2010.15518",
    archivePrefix = "arXiv",
    primaryClass = "quant-ph",
    doi = "10.21468/SciPostPhysCore.4.3.025",
    journal = "SciPost Phys. Core",
    volume = "4",
    pages = "025",
    year = "2021"
}

@article{Barbieri_2016,
   title={Quantum enhanced estimation of optical detector efficiencies},
   volume={3},
   ISSN={2299-114X},
   url={http://dx.doi.org/10.1515/qmetro-2016-0002},
   DOI={10.1515/qmetro-2016-0002},
   number={1},
   journal={Quantum Meas. Quantum Metrol.},
   publisher={Portico},
   author={Barbieri, Marco and Datta, Animesh and Bartley, Tim J. and Jin, Xian-Min and Kolthammer, W. Steven and Walmsley, Ian A.},
   pages={9--14},
   year={2016},
   month=jan
}

@article{PhysRevA.66.032316,
  title = {Characterization of Gaussian operations and distillation of Gaussian states},
  author = {Giedke, G\'eza and Ignacio Cirac, J.},
  journal = {Phys. Rev. A},
  volume = {66},
  issue = {3},
  pages = {032316},
  numpages = {7},
  year = {2002},
  month = {Sep},
  publisher = {American Physical Society},
  doi = {10.1103/PhysRevA.66.032316},
  url = {https://link.aps.org/doi/10.1103/PhysRevA.66.032316}
}

@inproceedings{Porat1985ComputationOT,
  title={Computation of the exact information matrix of Gaussian time series with stationary random components},
  author={Boaz Porat and Benjamin Friedlander},
  booktitle={Proc. 24th IEEE Conf. Decis. Control},
  year={1985},
  pages={422-427},
  doi={10.1109/CDC.1985.268899}
}

@article{PhysRevA.64.012310,
  title = {Encoding a qubit in an oscillator},
  author = {Gottesman, Daniel and Kitaev, Alexei and Preskill, John},
  journal = {Phys. Rev. A},
  volume = {64},
  issue = {1},
  pages = {012310},
  numpages = {21},
  year = {2001},
  month = {Jun},
  publisher = {American Physical Society},
  doi = {10.1103/PhysRevA.64.012310},
  url = {https://link.aps.org/doi/10.1103/PhysRevA.64.012310}
}

@article{PhysRevA.94.042332,
  title = {Quantum error correction against photon loss using multicomponent cat states},
  author = {Bergmann, Marcel and van Loock, Peter},
  journal = {Phys. Rev. A},
  volume = {94},
  issue = {4},
  pages = {042332},
  numpages = {20},
  year = {2016},
  month = {Oct},
  publisher = {American Physical Society},
  doi = {10.1103/PhysRevA.94.042332},
  url = {https://link.aps.org/doi/10.1103/PhysRevA.94.042332}
}

@misc{navarro2025superadditivityfisherinformation,
      title={On super additivity of Fisher information in fully Gaussian metrology}, 
      author={Javier Navarro and Simon Morelli and Mikel Sanz and Mohammad Mehboudi},
      year={2025},
      eprint={2512.20534},
      archivePrefix={arXiv},
      primaryClass={quant-ph},
      url={https://arxiv.org/abs/2512.20534}, 
}

@article{Conlon_2023,
   title={Approaching optimal entangling collective measurements on quantum computing platforms},
   volume={19},
   ISSN={1745-2481},
   url={http://dx.doi.org/10.1038/s41567-022-01875-7},
   DOI={10.1038/s41567-022-01875-7},
   number={3},
   journal={Nat. Phys},
   publisher={Springer Science and Business Media LLC},
   author={Conlon, Lorcán O. and Vogl, Tobias and Marciniak, Christian D. and Pogorelov, Ivan and Yung, Simon K. and Eilenberger, Falk and Berry, Dominic W. and Santana, Fabiana S. and Blatt, Rainer and Monz, Thomas and Lam, Ping Koy and Assad, Syed M.},
   year={2023},
   month=Jan,
   pages={351–357}
}

@article{Ferrie_2014,
   title={Data-processing inequalities for quantum metrology},
   volume={90},
   ISSN={1094-1622},
   url={http://dx.doi.org/10.1103/PhysRevA.90.014101},
   DOI={10.1103/physreva.90.014101},
   number={1},
   journal={ Phys. Rev. A},
   publisher={American Physical Society (APS)},
   author={Ferrie, Christopher},
   pages={014101},
   year={2014},
   month={Jul}
}

@article{Zamir1998APO,
  title={A Proof of the Fisher Information Inequality via a Data Processing Argument},
  author={Ram Zamir},
  journal={IEEE Trans. Inf. Theory},
  year={1998},
  volume={44},
  pages={1246-1250},
  doi={10.1109/18.669301}
}

@article{Scarani_2009,
   title={The security of practical quantum key distribution},
   volume={81},
   ISSN={1539-0756},
   url={http://dx.doi.org/10.1103/RevModPhys.81.1301},
   DOI={10.1103/revmodphys.81.1301},
   number={3},
   journal={Rev. Mod. Phys.},
   publisher={American Physical Society (APS)},
   author={Scarani, Valerio and Bechmann-Pasquinucci, Helle and Cerf, Nicolas J. and Dušek, Miloslav and Lütkenhaus, Norbert and Peev, Momtchil},
   year={2009},
   month={Sep},
   pages={1301–1350}}

@article{Pezz__2017,
   title={Optimal Measurements for Simultaneous Quantum Estimation of Multiple Phases},
   volume={119},
   ISSN={1079-7114},
   url={http://dx.doi.org/10.1103/PhysRevLett.119.130504},
   DOI={10.1103/physrevlett.119.130504},
   number={13},
   journal={ Phys. Rev. Lett.},
   publisher={American Physical Society (APS)},
   author={Pezzè, Luca and Ciampini, Mario A. and Spagnolo, Nicolò and Humphreys, Peter C. and Datta, Animesh and Walmsley, Ian A. and Barbieri, Marco and Sciarrino, Fabio and Smerzi, Augusto},
   pages={130504},
   year={2017},
   month={Sep}
}

@article{Adesso_2014,
   title={Continuous Variable Quantum Information: Gaussian States and Beyond},
   volume={21},
   ISSN={1793-7191},
   url={http://dx.doi.org/10.1142/S1230161214400010},
   DOI={10.1142/s1230161214400010},
   number={01n02},
   journal={Open Syst. Inf. Dyn.},
   publisher={World Scientific Pub Co Pte Ltd},
   author={Adesso, Gerardo and Ragy, Sammy and Lee, Antony R.},
   year={2014},
   month=Mar,
   pages={1440001}
}

@article{Jonsson_2022,
   title={Gaussian quantum estimation of the loss parameter in a thermal environment},
   volume={55},
   ISSN={1751-8121},
   url={http://dx.doi.org/10.1088/1751-8121/ac83fa},
   DOI={10.1088/1751-8121/ac83fa},
   number={38},
   journal={J. Phys. A: Math. Theor.},
   publisher={IOP Publishing},
   author={Jonsson, Robert and Di Candia, Roberto},
   year={2022},
   month=Aug,
   pages={385301}
}

@misc{liu2026gaussianfisherinformationsuperadditive,
      title={Gaussian Fisher Information Is Superadditive}, 
      author={Jiaxin Liu and Zuoxian Wang and Danyue Ma},
      year={2026},
      eprint={2610.02625},
      archivePrefix={arXiv},
      primaryClass={quant-ph},
      url={https://arxiv.org/abs/2610.02625}, 
}

@article{Meyer_2021,
   title={Fisher Information in Noisy Intermediate-Scale Quantum Applications},
   volume={5},
   ISSN={2521-327X},
   url={http://dx.doi.org/10.22331/q-2021-09-09-539},
   DOI={10.22331/q-2021-09-09-539},
   journal={Quantum},
   publisher={Verein zur Forderung des Open Access Publizierens in den Quantenwissenschaften},
   author={Meyer, Johannes Jakob},
   year={2021},
   month={Sep},
   pages={539}
}

@article{Weedbrook_2012,
   title={Gaussian quantum information},
   volume={84},
   ISSN={1539-0756},
   url={http://dx.doi.org/10.1103/RevModPhys.84.621},
   DOI={10.1103/revmodphys.84.621},
   number={2},
   journal={Rev. Mod. Phys.},
   publisher={American Physical Society (APS)},
   author={Weedbrook, Christian and Pirandola, Stefano and García-Patrón, Raúl and Cerf, Nicolas J. and Ralph, Timothy C. and Shapiro, Jeffrey H. and Lloyd, Seth},
   year={2012},
   month={May},
   pages={621–669}
}

@article{Lundeen:2008vmf,
    author = "Lundeen, J. S. and Feito, A. and Coldenstrodt-Ronge, H. and Pregnell, K. L. and Silberhorn, Ch. and Ralph, T. C. and Eisert, J. and Plenio, M. B. and Walmsley, I. A.",
    title = "{Tomography of quantum detectors}",
    eprint = "0807.2444",
    archivePrefix = "arXiv",
    primaryClass = "quant-ph",
    doi = "10.1038/nphys1133",
    journal = "Nature Phys.",
    volume = "5",
    number = "1",
    pages = "27--30",
    year = "2008"
}

@article{PhysRevA.49.1567,
  title = {Quantum-noise matrix for multimode systems: U(n) invariance, squeezing, and normal forms},
  author = {Simon, R. and Mukunda, N. and Dutta, Biswadeb},
  journal = {Phys. Rev. A},
  volume = {49},
  issue = {3},
  pages = {1567--1583},
  numpages = {0},
  year = {1994},
  month = {Mar},
  publisher = {American Physical Society},
  doi = {10.1103/PhysRevA.49.1567},
  url = {https://link.aps.org/doi/10.1103/PhysRevA.49.1567}
}

@article{PhysRevA.79.033834,
  title = {Phase estimation for thermal Gaussian states},
  author = {Aspachs, M. and Calsamiglia, J. and Mu{\~n}oz-Tapia, R. and Bagan, E.},
  journal = {Phys. Rev. A},
  volume = {79},
  issue = {3},
  pages = {033834},
  numpages = {12},
  year = {2009},
  month = {Mar},
  publisher = {American Physical Society},
  doi = {10.1103/PhysRevA.79.033834},
  url = {https://link.aps.org/doi/10.1103/PhysRevA.79.033834}
}

@article{Šafránek_2015,
    doi = {10.1088/1367-2630/17/7/073016},
    url = {https://doi.org/10.1088/1367-2630/17/7/073016},
    year = {2015},
    month = {jul},
    publisher = {IOP Publishing},
    volume = {17},
    number = {7},
    pages = {073016},
    author = {{\v{S}}afr{\'a}nek, Dominik and Lee, Antony R and Fuentes, Ivette},
    title = {Quantum parameter estimation using multi-mode Gaussian states},
    journal = { New J. Phys. }
}

@article{PhysRevA.79.040305,
  title = {Optimal estimation of losses at the ultimate quantum limit with non-Gaussian states},
  author = {Adesso, G. and Dell'Anno, F. and De Siena, S. and Illuminati, F. and Souza, L. A. M.},
  journal = {Phys. Rev. A},
  volume = {79},
  issue = {4},
  pages = {040305(R)},
  numpages = {4},
  year = {2009},
  month = {Apr},
  publisher = {American Physical Society},
  doi = {10.1103/PhysRevA.79.040305},
  url = {https://link.aps.org/doi/10.1103/PhysRevA.79.040305}
}

@article{Demkowicz_Dobrza_ski_2012,
   title={The elusive Heisenberg limit in quantum-enhanced metrology},
   volume={3},
   ISSN={2041-1723},
   url={http://dx.doi.org/10.1038/ncomms2067},
   DOI={10.1038/ncomms2067},
   number={1},
   journal={Nat. Commun.},
   publisher={Springer Science and Business Media LLC},
   author={Demkowicz-Dobrzański, Rafał and Kołodyński, Jan and Guţă, Mădălin},
   pages={1063},
   year={2012},
   month={Sep}
}

@article{Alipour_2015,
   title={Extended convexity of quantum Fisher information in quantum metrology},
   volume={91},
   ISSN={1094-1622},
   url={http://dx.doi.org/10.1103/PhysRevA.91.042104},
   DOI={10.1103/physreva.91.042104},
   number={4},
   journal={ Phys. Rev. A},
   publisher={American Physical Society (APS)},
   author={Alipour, S. and Rezakhani, A. T.},
   pages={042104},
   year={2015},
   month=Apr }

@article{Nair_2018,
   title={Quantum-Limited Loss Sensing: Multiparameter Estimation and Bures Distance between Loss Channels},
   volume={121},
   ISSN={1079-7114},
   url={http://dx.doi.org/10.1103/PhysRevLett.121.230801},
   DOI={10.1103/physrevlett.121.230801},
   number={23},
   journal={ Phys. Rev. Lett.},
   publisher={American Physical Society (APS)},
   author={Nair, Ranjith},
   pages={230801},
   year={2018},
   month=Dec }

@article{Jin2013SequentialPE,
  title={Sequential Path Entanglement for Quantum Metrology},
  author={Xian-Min Jin and Cheng-Zhi Peng and You-Jin Deng and Marco Barbieri and Joshua Nunn and Ian A. Walmsley},
  journal={Scientific Reports},
  pages={1779},
  year={2013},
  volume={3},
  doi={10.1038/srep01779}
}

@article{cvqkd,
   title={Continuous-variable quantum key distribution system: Past, present, and future},
   volume={11},
   ISSN={1931-9401},
   url={http://dx.doi.org/10.1063/5.0179566},
   DOI={10.1063/5.0179566},
   number={1},
   journal={Appl. Phys. Rev.},
   publisher={AIP Publishing},
   author={Zhang, Yichen and Bian, Yiming and Li, Zhengyu and Yu, Song and Guo, Hong},
   pages={011318},
   year={2024},
   month=Mar }

@misc{yoo2026timemultiplexeddistributedquantumsensing,
      title={Time-Multiplexed Distributed Quantum Sensing}, 
      author={Hanbom Yoo and Hyukgun Kwon and Seongjin Hong},
      year={2026},
      eprint={2603.18807},
      archivePrefix={arXiv},
      primaryClass={quant-ph},
      url={https://arxiv.org/abs/2603.18807}, 
}

@article{Monras_2011,
   title={Measurement of damping and temperature: Precision bounds in Gaussian dissipative channels},
   volume={83},
   ISSN={1094-1622},
   url={http://dx.doi.org/10.1103/PhysRevA.83.012315},
   DOI={10.1103/physreva.83.012315},
   number={1},
   journal={ Phys. Rev. A},
   publisher={American Physical Society (APS)},
   author={Monras, Alex and Illuminati, Fabrizio},
   pages={012315},
   year={2011},
   month=Jan
}

@article{K&ocirc;di,
  title={Some Formal Properties of the Density Matrix},
  author={K{\^o}di Husimi},
  journal={Proc. Phys.-Math. Soc. Jpn.},
  volume={22},
  number={4},
  pages={264-314},
  year={1940},
  doi={10.11429/ppmsj1919.22.4_264}
}

@article{10.1098/rsta.1922.0009,
    author = {Fisher, R. A.},
    title = {On the mathematical foundations of theoretical statistics},
    journal = {Phil. Trans. R. Soc. A},
    volume = {222},
    number = {594-604},
    pages = {309-368},
    year = {1922},
    month = {Jan},
    issn = {0264-3952},
    doi = {10.1098/rsta.1922.0009},
    url = {https://doi.org/10.1098/rsta.1922.0009}
}

@article{Wang_2020,
   title={Quantum sensing of open systems: Estimation of damping constants and temperature},
   author={Wang, J. and Davidovich, L. and Agarwal, G. S.},
   volume={2},
   ISSN={2643-1564},
   url={http://dx.doi.org/10.1103/PhysRevResearch.2.033389},
   doi={10.1103/physrevresearch.2.033389},
   number={3},
   journal={Phys. Rev. Res.},
   publisher={American Physical Society (APS)},
   pages={033389},
   year={2020},
   month= {Sep}
}

@article{Ullah_2025,
   title={Optimal strategies for transient and equilibrium quantum thermometry using Gaussian and non-Gaussian probes},
   volume={112},
   ISSN={2469-9934},
   number={6},
   journal={Phys. Rev. A},
   publisher={American Physical Society (APS)},
   author = {Ullah, Asghar and Naseem, M. Tahir and M{\"u}stecaplio{\u{g}}lu, {\"O}zg{\"u}r E.},
   url={http://dx.doi.org/10.1103/62ks-19fs},
   doi={10.1103/62ks-19fs},
   pages={062601},
   year={2025},
   month={Dec}
}

@article{Rivas_2012,
   title={Sub-Heisenberg estimation of non-random phase shifts},
   volume={14},
   ISSN={1367-2630},
   url={http://dx.doi.org/10.1088/1367-2630/14/9/093052},
   DOI={10.1088/1367-2630/14/9/093052},
   number={9},
   journal={New J. Phys.},
   publisher={IOP Publishing},
   author={Rivas, {\'A}ngel and Luis, Alfredo},
   year={2012},
   month= {Sep},
   pages={093052}
}

@article{Aasi2013EnhancedSensitivity,
  author  = {Aasi, Junaid and Abadie, J. and Abbott, B. P. and others},
  title   = {Enhanced sensitivity of the {LIGO} gravitational wave detector by using squeezed states of light},
  journal = {Nat. Photon.},
  volume  = {7},
  number  = {8},
  pages   = {613--619},
  year    = {2013},
  doi     = {10.1038/nphoton.2013.177},
  url     = {https://doi.org/10.1038/nphoton.2013.177}
}

\let\addcontentsline\oldaddcontentsline

\clearpage
\newgeometry{hmargin=0.8in,vmargin=0.8in}

\appendix
\onecolumngrid

\begin{center}
    \textbf{\large Supplemental Material}
\end{center}

\setcounter{tocdepth}{2}
\addtocontents{toc}{\protect\setcounter{tocdepth}{2}}

\tableofcontents

\section{List of symbols}

\begin{center}
\begin{tabular}{@{}  l @{\hspace{1.5em}}|@{\hspace{1.5em}}  l @{}}
$K = \begin{pmatrix} 1 & 0\\0 & -1\\ \end{pmatrix}$ 
& $B = \beta - \hat{a}$\\[9pt]
$N = 2\Tr[\hat{N}\sigma]+1$ 
& $P = -\mu^* \hat{a} -\nu^* \hat{a}^\dagger - \tau^*$\\[5pt]
$n = \Tr[\hat{N}\sigma]$ 
& $H = \begin{pmatrix}h\\ -h^*\end{pmatrix}$\\[9pt] 
$A = 2\Tr[\hat{a}^2\sigma]$ 
& For $M = \begin{pmatrix}a & b \\ c&d\end{pmatrix}$, $\mbox{vec}(M) = \begin{pmatrix}a&c&b&d \end{pmatrix}^\top$\\[5pt]
$\Sigma = \begin{pmatrix} N & A\\A^* & N\\ \end{pmatrix}$
& $T =\begin{pmatrix}\tau\\\tau^* \end{pmatrix}$\\[9pt]
$d =  \begin{pmatrix} \Tr[\hat{a}\sigma] \\\Tr[\hat{a}^\dagger\sigma]  \\ \end{pmatrix}$ 
& $\Gamma = \begin{pmatrix}N\\A\end{pmatrix}$ \\[9pt]
$\beta = f\alpha + g\alpha^* + h$ \\[5pt]
$J =  \begin{pmatrix} f&g \\g^* & f^*  \\ \end{pmatrix}$ 
&$F=\begin{pmatrix}-\dot{f} f^*+\dot{g}g^*  \\\dot{g}^* f^* - \dot{f}^*g^* \end{pmatrix}$ \\[9pt]
$\det[J] = |f|^2 - |g|^2$ 
\\[5pt]
$\mu = (\dot{g}f-\dot{f}g)N- (\dot{f}^*f-\dot{g}^* g)A$
&$\Omega = \begin{pmatrix} \nu & \mu\\
\mu^* &\nu^*\end{pmatrix} =-K \begin{pmatrix} N & A\\
A^* &N\end{pmatrix}\begin{pmatrix}  F&-XF^*\end{pmatrix}$\\[9pt]
$\nu = (\dot{f}f^*-\dot{g} g^*)N- (\dot{g}^*f^*-\dot{f}^*g^*)A$
\\[5pt]
$\tau = \det[J](N\dot{h}-A\dot{h}^*) -\nu h - \mu h^*$
& $\displaystyle \partial_\theta J (J^{-1}) = \frac{1}{\det[J]}\begin{pmatrix}\dot{f}f^* - \dot{g}g^*& \dot{g} f -\dot{f} g\\\dot{g}^* f^* -\dot{f}^* g^* & \dot{f}^*f - \dot{g}^*g
\end{pmatrix}$\\[9pt]
$\phi =  \det[\Sigma](\dot{f}f^* - \dot{g}g^*)$\\[5pt]
$\psi =  \det[\Sigma](\dot{g}f - \dot{f}g)$
& $\displaystyle \Sigma Z\partial_\theta J (J^{-1}) = \frac{1}{\det[J]}\begin{pmatrix}\nu & \mu\\ -\mu^*& -\nu^*
\end{pmatrix}$\\[5pt]
\end{tabular}
\end{center}

\section{Gaussian optics}
In this section, we introduce the necessary background for the CV quantum system. In this work, we consider single-mode Gaussian optics. Creation and annihilation operators characterize the Gaussian state. It fulfills the commutation relations as
\bal
[\hat{a}, \hat{a}^\dagger] = I.
\eal

Gaussian operation maps a Gaussian state to a Gaussian state. It is characterized by a symplectic transformation as follows
\bal
d = \begin{pmatrix}\Tr[\hat{a}\rho]\\
\Tr[\hat{a}^\dagger\rho]
\end{pmatrix}, \quad \Sigma_{ij} =\Tr[\{\Delta \hat{\xi}_i, \Delta \hat{\xi}_j^\dagger\}\rho], \quad(\Delta \xi = \hat{\xi}-\Tr[\hat{\xi}\rho], \hat{\xi}_1 = \hat{a}, \hat{\xi}_2 = \hat{a}^\dagger).
\eal

For a Gaussian operation, which is the class of operations that maps a Gaussian state to a Gaussian state, it is characterized by a symplectic transformation as 
\bal
d \to Sd + d', \quad \Sigma \to S^\dagger\Sigma S  + \Sigma',
\label{eq: transformaiton}
\eal
where $S$ satisfies 
\bal
S^\dagger KS = K, \quad K = \begin{pmatrix}1,~~ 0\\0,-1\end{pmatrix}.
\eal

When we consider a parameter dependent Gaussian operation $\Lambda^G_\theta(\cdot)$, with POVM $\{\frac{1}{\pi}\hat{D}(\alpha)\sigma\hat{D}^\dagger(\alpha)d^2\alpha\}_\alpha$, the probability of obtaining a measurement outcome as $\alpha$ can be written as 
\bal
\Prob(\alpha)d^2 \alpha &= \Tr[\Lambda^G_\theta(\rho_{\text{in}})\frac{1}{\pi}\hat{D}(\alpha)\sigma\hat{D}^\dagger(\alpha)]d^2 \alpha\\
&= \frac{d^2\alpha}{\pi \sqrt{\det[ S_\theta^\dagger\Sigma_S S_\theta + \Sigma'_\theta +   \Sigma_G]}} \exp\left(-\frac{1}{2}(S_\theta d_S + d'_\theta -d_G)^\dagger ( S_\theta^\dagger\Sigma_S S_\theta + \Sigma'_\theta +   \Sigma_G)^{-1}(S_\theta d_S + d'_\theta -d_G)\right)\\
&= \frac{d^2\alpha}{\pi \sqrt{\det[S_\theta]^2\det[ \Sigma_S + \Sigma_\theta]}} \exp\left(-\frac{1}{2}(d_S + S_\theta^{-1}(d'_\theta -d_G))^\dagger ( \Sigma_S+  \Sigma_\theta)^{-1}(d_S + S_\theta^{-1}(d'_\theta -d_G))\right).\\
\eal
where $\Sigma_\theta = (S^\dagger_\theta)^{-1}(\Sigma'_\theta +   \Sigma_G)S_\theta^{-1}$. Note that $S_\theta$ is always invertible as $S^{-1}_\theta =K S_\theta^\dagger K$. Because $S_\theta^{-1}$ is the parameter conversion of the mean vector for POVM, we get
\bal
\Prob(\alpha)d^2 \alpha &= \frac{\det[ S_\theta^{-1} ]d^2\alpha}{\pi \sqrt{\det[\Sigma_S + \Sigma_\theta]}} \exp\left(-\frac{1}{2}(d_S + S_\theta^{-1}(d' -d_G))^\dagger ( \Sigma_S+  \Sigma_\theta)^{-1}(d_S + S_\theta^{-1}(d' -d_G))\right)\\
&= \frac{\det[J_\theta]d^2\alpha}{\pi \sqrt{\det[ \Sigma_S + \Sigma_\theta]}} \exp\left(-\frac{1}{2}(d_S -( J_\theta d_G + d'') )^\dagger ( \Sigma_S+  \Sigma_\theta)^{-1}(d_S - (J_\theta d_G + d''))\right)\\
&= \Tr[\rho_{\text{in}} \frac{\det[J_\theta]}{\pi}\hat{D}(\beta_\theta)\sigma_\theta \hat{D}^\dagger (\beta_\theta) ]d^2 \alpha,
\eal
where we take $S_\theta^{-1} = J_\theta$, $-S_\theta^{-1} d' = d''$. This tells us that instead of considering a parameter-dependent operation on the state, we can consider a parameter-dependent POVM as
\bal
\frac{1}{\pi}\hat{D}(\alpha)\sigma\hat{D}^\dagger(\alpha)\to \frac{\det[J_\theta]}{\pi}\hat{D}(\beta_\theta)\sigma_\theta\hat{D}^\dagger(\beta_\theta),
\eal
where $\beta_\theta = f_\theta\alpha + g_\theta\alpha^* +h_\theta$ and $f,g,h$ are complex functions that depends on $\theta$.

Importantly, although we consider Gaussian operation as a noise model or generator of the parameter dependency, we can construct the class of POVMs that cannot be described with this formalism. The broadening, in the main text example, is one example where we cannot separate the generator of the parameter and parameter-independent POVMs. Therefore, our formalism contains a strictly wider range of detector estimation models than simply considering Gaussian noise of a detector.

Note that when $\sigma$ is a vacuum state, the detector is called Heterodyne detection, and when $\sigma$ is an infinitely squeezed state, the detector is called homodyne detection. Also, $1/\sqrt{\det[\Sigma]}$ is known as the purity of the state $\sigma$. 
\section{State quantum Fisher Information}

In this section, we introduce a state estimation scheme. As opposed to the detector estimation problem, our interest is in estimating the unknown quantum state $\rho_\theta$.

Recall that one can obtain a sample from a Gaussian distribution when making a measurement with a Gaussian state and a Gaussian measurment. It is known that the classical Fisher information of a Gaussian distribution is computable as
\bal
\mF_\theta &= 2\partial_\theta (d_D + d_S)^\dagger (\Sigma_D + \Sigma_S)^{-1}\partial_\theta (d_D + d_S) + \frac{1}{2}\Tr[\big((\Sigma_D + \Sigma_S)^{-1}\partial_\theta (\Sigma_D + \Sigma_S)\big)^2],
\label{eq: classical fisher information}
\eal
where $d_D, \Sigma_D$ represents the first and second moment of detector seed state $\sigma$, while $d_S, \Sigma_S$ represents the first and second moment of input state $\rho_{\text{in}}$~\cite{Porat1985ComputationOT, Monras2013nxm}.

Beyond Gaussian measurement, one can maximize CFI by choosing an optimal measurement, and state QFI is the maximum value of CFI. The SLD operator $L_\theta$ can be defined implicitly as
\bal
2 \partial_\theta \rho_\theta = L_\theta \rho_\theta + \rho_\theta L_\theta.
\eal
This leads to the definition of state quantum Fisher information, such as
\bal
I_S = \Tr[\rho_\theta L_\theta^2].
\eal

When $\rho_\theta$ is known to be a Gaussian state, state QFI is also computable with the first moment and the second moment of $\rho_\theta$. For a matrix $M = \begin{pmatrix}a & b \\ c&d\end{pmatrix}$, define $\mbox{vec}(M) = \begin{pmatrix}a&c&b&d \end{pmatrix}^\top$ ~\cite{Porat1985ComputationOT, Monras2013nxm, Safranek_2019}. We then obtain an explicit calculation of state QFI as
\bal
\Tr[\rho_\theta L_\theta^2] = \frac{1}{2} \text{vec}(\partial_\theta \Sigma_S)^\dagger (\Sigma_S \otimes \Sigma_S - K\otimes K)\text{vec}(\partial_\theta \Sigma_S) + 2\partial_\theta d_S^\dagger \Sigma_S^{-1}\partial_\theta d_S.
\eal

\section{Detector quantum Fisher Information}\label{supp: dqft summary}
In this section, we recap the detector fisher information scheme proposed in Ref~\cite{PrecisionBounds}. Although the previous work only considers a discrete-variable system, same discussion can be done for continues variable system. Suppose we have parameter dependent POVM $\Pi_\theta =\{\Pi_{\theta x} \}_x$. Define the SLD operator of each element as
\bal
2\partial_\theta\Pi_{\theta x} =L_{\theta x} \Pi_{\theta x} + \Pi_{\theta x}L_{\theta x}. 
\eal
where $\partial_\theta \coloneq\frac{\partial}{\partial \theta}$. With this operator, we know CFI can be evaluated as
\bal
\mF_\theta[\rho, \Pi_\theta] 
&= \int_x dx \frac{(\partial_\theta \Tr[\Pi_{\theta x}\rho])^2}{\Tr[\Pi_{\theta x}\rho]}\\
&= \int_x dx \frac{\Re[\Tr[\Pi_{\theta x}\rho L_{\theta x}]]^2}{\Tr[\Pi_{\theta x}\rho]}\\
&\le \int_x dx\bigg|\frac{\Tr[\Pi_{\theta x}\rho L_{\theta x}]}{\sqrt{\Tr[\Pi_{\theta x}\rho]}}\bigg|^2\\
&= \int_x dx\bigg|\Tr\bigg[\frac{\sqrt{\Pi_{\theta x}}\sqrt{\rho}}{\sqrt{\Tr[\rho \Pi_{\theta x}]}}\sqrt{\rho}L_{\theta x}\sqrt{\Pi_{\theta x}}\bigg]\bigg|^2\\
&\le \int_x dx\Tr\bigg[\frac{\sqrt{\Pi_{\theta x}}\rho\sqrt{\Pi_{\theta x}}}{\Tr[\rho \Pi_{\theta x}]}\bigg]\Tr[\sqrt{\rho}L_{\theta x}\Pi_{\theta x}L_{\theta x}\sqrt{\rho}]\\
&= \Tr\bigg[\int_x dx L_{\theta x}\Pi_{\theta x}L_{\theta x} \rho \bigg]\\
&= \Tr[Q_\theta \rho]
\label{eq: dqfi bound constricution}
\eal
The first inequality comes from the fact that $\mbox{Re}(z)^2 \le |z|^2$ for any complex number. The second inequality is the operator Cauchy-Schwarz inequality, $|\Tr[A^\dagger B]|^2\le \Tr[A^\dagger A]\Tr[B^\dagger B]$. For a discrete-variable system, we read an integral as the sum of all $x$. 

For a discrete-variable system, the largest eigenvalue of the operator $Q_\theta$ is known as the spectral detector Fisher information, and the trace of $Q_\theta$ is called the trace Fisher information. Note that trace DQFI is always larger than Spectral DQFI, and neither is necessarily attainable with any physically valid state $\rho_{\text{in}}$. For a detailed attainability condition, see Ref.~\cite{PrecisionBounds}. 

Moreover, defining the non-Hermitian SLD operators $\{\tilde{\mL}_{x, \theta}\}$ as 
\bal
2\partial_\theta\Pi_{\theta x} =\tilde{L}_{x, \theta}^\dagger \Pi_{\theta x} + \Pi_{\theta x}\tilde{L}_{x, \theta}, 
\eal
we get 
\bal
\mF_\theta[\rho, \Pi_\theta] \le \Tr\bigg[\int_x dx \tilde{L}^\dagger_{\theta x}\Pi_{\theta x}\tilde{L}_{\theta x} \rho \bigg]
\eal 
from the same discussion.

\section{Proof of the main theorem \ref{thm:main}}\label{supp: proof of main theorem}
Here, we show the main theorem of the work. With mean zero seed state $\sigma_\theta$, consider the parameter $\theta$ dependent Gaussian measurement POVM 
\bal
\Pi_{\theta, \alpha}d^2 \alpha= \frac{\det[J_\theta ]}{\pi}\hat{D}(\beta_\theta )\sigma_\theta  \hat{D}^\dagger(\beta_\theta )d^2 \alpha,
\eal
where
\bal
\beta_\theta  \coloneq f_\theta  \alpha + g_\theta  \alpha^* + h_\theta ,
\eal
and this leads to the Jacobian
\bal
J_\theta  \coloneq 
\begin{pmatrix}
f_\theta  & g_\theta \\
g_\theta^* & f_\theta^*
\end{pmatrix}.\\ 
\eal
Also, we use $\Sigma_\theta$ as the covariance matrix of $\sigma $, i.e.
\bal
\Sigma_\theta  &\coloneq 
\begin{pmatrix}
\Tr[(\hat{a}\hat{a}^\dagger + \hat{a}^\dagger\hat{a}) \sigma_\theta ] & 2\Tr[\hat{a}^2\sigma_\theta ]\\
2\Tr[\hat{a}^{\dagger2}\sigma_\theta ] & \Tr[(\hat{a}\hat{a}^\dagger + \hat{a}^\dagger\hat{a}) \sigma_\theta ] 
\end{pmatrix}=
\begin{pmatrix}
N & A \\
A ^* &N 
\end{pmatrix}.
\eal
where we took $N = 2\Tr[\hat{N}\sigma_\theta ]+1, A = 2\Tr[\hat{a}^2\sigma_\theta ]$. Note that $\det[\Sigma_\theta] = N^2 - |A|^2$. We also use $n = \Tr[\hat{N}\sigma_\theta ]$ for future simplification. For convenience, we omit explicit $\theta$ dependency notation.

For simplicity, we also define 
\bal
\mu &\coloneq (\dot{g}f-\dot{f}g)N- (\dot{f}^*f-\dot{g}^* g)A,\\
\nu &\coloneq (\dot{f}f^*-\dot{g} g^*)N- (\dot{g}^*f^*-\dot{f}^*g^*)A,\\
\tau &\coloneq \left(\det[J]\dot{h}-\dot{f}(f^*h-gh^*)-\dot{g}(fh^*-g^*h)\right)N-\left(\det[J]\dot{h}^*-\dot{f}^*(fh^*-g^*h)-\dot{g}^*(f^*h-gh^*)\right)A  \\
&= \det[J](N\dot{h}-A\dot{h}^*) -\nu h - \mu h^*.\\
\eal
Also
\bal
\phi &\coloneq \nu N +  \mu^* A= \det[\Sigma](\dot{f}f^* - \dot{g}g^*).\\
\psi &\coloneq \mu N +  \nu^* A= \det[\Sigma](\dot{g}f - \dot{f}g).\\
\eal
Note that all $\beta,f, g, h, J, \Sigma, N,n, A, \mu, \nu, \tau, \phi, \psi$ depend on the parameter $\theta$.

We now see the main theorem of this work.

\begin{theorem}[Theorem \ref{thm:main} of the main text.]
\label{corr:supcorr3}
For the parameter-dependent Gaussian POVM, define $L_\theta$ is SLD operator of the seed state $\sigma_\theta$, $V \coloneqq ( \partial_\theta J_\theta) J_\theta^{-1}$ and~$D_\theta \vec{h} \coloneqq \partial_\theta \vec{h} - V \vec{h}$ for~$\vec{h} = (h, h^*)^\top$ and~$\Delta\hat{A} = (a, a^\dagger)^\top$. Then, the DQFI operator can be written as
\begin{equation}
    \label{eq:DQFISimpForm}
        Q_\theta = \mathcal{I}_1^\Sigma I
         +  \, \hat{A}^\dagger \mathcal{M} \hat{A} + (b^\dagger \hat{A} + \text{h.c.}) + c_0 I
    \end{equation}
    where
    \begin{equation}
    \label{eq:DQFIOperatorConstants}
    \begin{aligned}        
        \mathcal{I}_1^\Sigma &= \Tr[ \sigma_\theta L_\theta^2]\\
        \mathcal{M} &= 2 V^\dagger \Sigma_\theta^{-1} V \\
        b &= 2 V^\dagger \Sigma_\theta^{-1} D_\theta \vec{h} \\
        c_0 &= 2 \, \left ( D_\theta \vec{h} \right )^\dagger \Sigma^{-1}  \left ( D_\theta \vec{h} \right ) + R_V - 2 \Tr [ \Sigma_\theta^{-1} V \partial_\theta \Sigma_\theta] \\
        R_V &= (\det \Sigma_\theta + 2)  \left [ \left \Vert  \Sigma_\theta^{-1} V \right \Vert_F^2 - \left (\Tr \left [ \Sigma_\theta^{-1} V \right ] \right )^2 \right ] + 2 \left ( \Tr[V] \right )^2  - 2 \det V \frac{\det \Sigma_\theta - 1}{\det \Sigma_\theta} \, .
    \end{aligned}
    \end{equation}
    where $||A||_F$ denote the Frobenius norm of the matrix $A$ defined as $||A||_F = \sqrt{\Tr[A^\dagger A]}$.
\end{theorem}

To show this theorem, we first calculate the DQFI operator directly, and then we simplify the expression. Before the simplification, we first aim to get the following proposition. 

\begin{prop}
\label{th:theorem3Supp}
For the parameter-dependent Gaussian POVM, we know the DQFI operator as
\bal
Q_\theta &\coloneq \int_{\alpha \in \mbC} \mL_{\theta,\alpha}\Pi_{\theta, \alpha}\mL_{\theta,\alpha} d^2 \alpha\\
&=  \mI_1^{\Sigma}+\mI_2^{f,g,h}+ \mI_3^{f,g,h,\Sigma},
\eal
where
\bal
\mI_1^{\Sigma} =  \Tr[ \sigma_\theta L_\theta^2],
\eal
\bal
\label{eq:DQFIsecTermSupp}
\mI_2^{f,g,h} &=\frac{4}{\det[\Sigma]^2\det[J]^2}\bigg((\nu^* \phi + \mu \psi^*)\hat{N} 
+ \frac{1}{2}(\nu \psi^* + \mu^* \phi)\hat{a}^2 + \frac{1}{2}(\nu^* \psi + \mu \phi^*)\hat{a}^{\dagger2}+ (\tau \psi^* + \tau^* \phi)\hat{a} + (\tau^* \psi + \tau \phi^*)\hat{a}^\dagger+ |\tau|^2N \\
&+ \frac{\tau^{*2}A}{2}  + \frac{\tau^2A^*}{2} + \frac{1}{2}(\nu^*\phi + \mu \psi^*) + (\det[\Sigma]+2)(|\mu|^2-\frac{1}{4}(\nu + \nu^*)^2) 
 + \frac{3}{2}(|\nu|^2-|\mu|^2)\bigg)+2 \left(\frac{\partial_\theta \det[J]}{\det[J]}\right)^2,\\
\eal
\bal
\mI_3^{f,g,h,\Sigma} = - \frac{2}{\det[\Sigma]\det[J]}((\nu + \nu^*)\partial_\theta N +\mu^*\partial_\theta A+\mu\partial_\theta A^*) ,
\eal
\end{prop}

\subsection{Proof of Proposition \ref{th:theorem3Supp}}
\begin{proof}
In the argument below, when $\sigma$ is a pure state, because $\det[\Sigma] = 1$, we define 
\bal
\frac{\partial_\theta \det[\Sigma]}{\det[\Sigma]-1} \coloneq 0.
\eal
This definition ensures the correct argument~\cite{Safranek_2019}.

For a Gaussian detector POVM, with the SLD operator $\mL_{\theta, \alpha}$, the derivative is written as
\bal
2 \partial_\theta \Pi_{\theta, \alpha}
&=2\partial_\theta \left(\frac{\det[J]}{\pi}\hat{D}(\beta) \sigma \hat{D}^\dagger(\beta)\right)\\
&=\frac{2\partial_\theta \det[J]}{\pi}\hat{D}(\beta) \sigma \hat{D}^\dagger(\beta) + \frac{\det[J]}{\pi}\left(2\partial_\theta (\hat{D}(\beta) \sigma \hat{D}^\dagger(\beta))\right)\\
&=\frac{2\partial_\theta \det[J]}{\pi}\hat{D}(\beta) \sigma \hat{D}^\dagger(\beta) + \frac{\det[J]}{\pi}\left(R_{\theta,\alpha}\hat{D}(\beta) \sigma \hat{D}^\dagger(\beta)+\hat{D}(\beta) \sigma \hat{D}^\dagger(\beta)R_{\theta,\alpha}\right)\\
&= \left(R_{\theta,\alpha} + \frac{\partial_\theta \det[J]}{\det[J]}\right)\Pi_{\theta, \alpha} + \Pi_{\theta, \alpha}\left(R_{\theta,\alpha}+ \frac{\partial_\theta \det[J]}{\det[J]}\right)\\
&= \mL_{\theta, \alpha} \Pi_{\theta, \alpha}+ \Pi_{\theta, \alpha}\mL_{\theta, \alpha} 
\eal
where $R_{\theta,\alpha}$ is the SLD operator of $\hat{D}(\beta) \sigma \hat{D}^\dagger(\beta)$, such as $2\partial_\theta (\hat{D}(\beta) \sigma \hat{D}^\dagger(\beta)) = R_{\theta,\alpha}\hat{D}(\beta) \sigma \hat{D}^\dagger(\beta) + \hat{D}(\beta) \sigma \hat{D}^\dagger(\beta)R_{\theta, \alpha}$. First of all, we calculate the exact expression of this SLD operator $R_{\theta,\alpha}$. We first define some of the notations. We take $\Delta\hat{A} = (\hat{a}, \hat{a}^\dagger)^\top$, $\Delta\hat{B} = (\hat{a}-\beta, \hat{a}^\dagger-\beta^*)^\top$, $d = (\beta, \beta^*)^\top$ and $\mN = \Sigma^* \otimes \Sigma - \begin{pmatrix}
1 & 0  \\
0 & -1
\end{pmatrix} \otimes \begin{pmatrix}
1 & 0  \\
0 & -1
\end{pmatrix}$, and it leads the definition of $\mA$ as
\bal
\mbox{vec}(\mA)&= \mN^{-1}\mbox{vec}(\partial_\theta \Sigma)\\  &= \begin{pmatrix}
N^2 - 1 & NA & NA^* & |A|^2 \\
NA^*  & N^2 +1&A^{*2}&NA^* \\
NA & A^2  &N^2 + 1 & NA \\
|A|^{2}&NA &NA^*  & N^2 -1 \\
\end{pmatrix}^{-1}\begin{pmatrix}
\partial_\theta N   \\
\partial_\theta A^* \\
\partial_\theta A \\
\partial_\theta N\\
\end{pmatrix}\\ 
&= \frac{1}{(N^2 - |A|^2)^2-1}\begin{pmatrix}
N^2 + 1 & -NA & -NA^* & |A|^2 \\
-NA^*  & N^2 -1&A^{*2}&-NA^* \\
-NA & A^2  &N^2 - 1 & -NA \\
|A|^{2}&-NA &-NA^*  & N^2 +1 \\
\end{pmatrix}\begin{pmatrix}
\partial_\theta N   \\
\partial_\theta A^* \\
\partial_\theta A \\
\partial_\theta N\\
\end{pmatrix}\\ 
&= \frac{1}{(N^2 - |A|^2)^2-1}\begin{pmatrix}
\partial_\theta N  (N^2 + |A|^2 + 1) -NA \partial_\theta A^* -NA^* \partial_\theta A \\
 -2NA^*\partial_\theta N  +A^{*2} \partial_\theta A +(N^2-1)\partial_\theta A^* \\
 -2NA\partial_\theta N +A^2 \partial_\theta A^* +(N^2-1)\partial_\theta A \\
\partial_\theta N  (N^2 + |A|^2 + 1) -NA \partial_\theta A^* -NA^* \partial_\theta A \\
\end{pmatrix}\\ 
&= \frac{1}{\det[\Sigma]^2-1}\begin{pmatrix}
N\partial_\theta \det[\Sigma] - (\det[\Sigma]-1)\partial_\theta N \\
 -A^* \partial_\theta \det[\Sigma] + (\det[\Sigma]-1)\partial_\theta A^*\\
 -A \partial_\theta \det[\Sigma] + (\det[\Sigma]-1)\partial_\theta A\\
N\partial_\theta \det[\Sigma]  - (\det[\Sigma]-1)\partial_\theta N\\
\end{pmatrix},\\ 
\eal
meaning we know $\mA$ as
\bal
\mA &= \frac{1}{\det[\Sigma]^2-1} \begin{pmatrix}
N\partial_\theta \det[\Sigma]  - (\det[\Sigma]-1)\partial_\theta N& -A \partial_\theta \det[\Sigma] + (\det[\Sigma]-1)\partial_\theta A\\
 -A^* \partial_\theta \det[\Sigma] + (\det[\Sigma]-1)\partial_\theta A^* & N\partial_\theta \det[\Sigma]  - (\det[\Sigma]-1)\partial_\theta N
\end{pmatrix}. 
\eal
With these, for a mix state $\sigma$, Ref \cite{Safranek_2019} suggests we can write the SLD operator $R_{\theta,\alpha}$ as
\bal
R_{\theta,\alpha} &= \hat{D}(\beta)\left(\Delta \hat{A}^\dagger \mA \Delta \hat{A} -\frac{1}{2}\Tr[\Sigma \mA]\right)\hat{D}^\dagger (\beta) + 2\Delta \hat{B}^\dagger \Sigma^{-1}\partial_\theta d \\
&= \hat{D}(\beta) L_\theta \hat{D}(\beta)^\dagger + S_\beta
\label{SLD R}
\eal
where we take $L_\theta =\Delta \hat{A}^\dagger \mA \Delta \hat{A} -\frac{1}{2}\Tr[\Sigma \mA]$ as SLD operator of mean zero seed state $\sigma_\theta$ and $S_\beta = 2\Delta \hat{B}^\dagger \Sigma^{-1}\partial_\theta d$.

Now, we write \eqref{SLD R} explicitly in terms of the first moment and second moment of $\sigma_\theta$. We get
\bal
\Tr[\Sigma \mA] &= \frac{1}{\det[\Sigma]^2-1}  \left(2N(-\det[\Sigma]+1)\partial_\theta N +(2N^2 -2|A|^2)\partial_\theta \det[\Sigma]+A^*(\det[\Sigma]-1) \partial_\theta A +A(\det[\Sigma]-1)\partial_\theta A^*\right)\\&= \frac{1}{\det[\Sigma]^2-1}  \left(-(\det[\Sigma]-1)\partial_\theta \det[\Sigma] + 2\det[\Sigma]\partial_\theta \det[\Sigma]\right)\\
&= \frac{\partial_\theta \det[\Sigma]}{\det[\Sigma]-1}.
\eal
Also by taking $\det[\Sigma]^2-1 = D$,
\bal
\Delta \hat{A}^\dagger \mA \Delta \hat{A} &= \frac{1}{D} \begin{pmatrix}
\hat{a}^\dagger  &
\hat{a}
\end{pmatrix}\begin{pmatrix}
N\partial_\theta \det[\Sigma]  - (\det[\Sigma]-1)\partial_\theta N& -A \partial_\theta \det[\Sigma] + (\det[\Sigma]-1)\partial_\theta A\\
 -A^* \partial_\theta \det[\Sigma] + (\det[\Sigma]-1)\partial_\theta A^* & N\partial_\theta \det[\Sigma]  - (\det[\Sigma]-1)\partial_\theta N
\end{pmatrix}  \begin{pmatrix}
\hat{a}  \\
\hat{a}^\dagger
\end{pmatrix}  \\
&= \frac{1}{D}\left((\partial_\theta N  (N^2 + |A|^2 + 1) -NA \partial_\theta A^* -NA^* \partial_\theta A)(2\hat{N}+1) + (-2NA\partial_\theta N +A^2 \partial_\theta A^* +(N^2-1)\partial_\theta A)\hat{a}^{\dagger2} + c.c.\right)\\
&= \frac{1}{D}\left((N\partial_\theta \det[\Sigma] + (-\det[\Sigma]+1)\partial_\theta N )(2\hat{N}+1)  -(A \hat{a}^{\dagger2}+A^*\hat{a}^2)\partial_\theta \det[\Sigma]+(\det[\Sigma]-1)(\partial_\theta A\hat{a}^{\dagger2}+ \partial_\theta A^*\hat{a}^{2})\right)\\
&= \frac{1}{\det[\Sigma]^2-1}\left(\partial_\theta \det[\Sigma]\hat{\mM}-(\det[\Sigma]-1)\partial_\theta\hat{\mM}\right)\\
&= \frac{\hat{\mM}\partial_\theta \det[\Sigma]}{\det[\Sigma]^2-1}-\frac{\partial_\theta\hat{\mM}}{\det[\Sigma]+1}
\eal 
where we take $\hat{\mM} = N (2\hat{N}+1)  -(A \hat{a}^{\dagger2}+A^*\hat{a}^2)$. Overall
\bal
L_\theta &=\Delta \hat{A}^\dagger \mA \Delta \hat{A} -\frac{1}{2}\Tr[\Sigma \mA]\\
&= \left(\frac{2N\partial_\theta \det[\Sigma]}{\det[\Sigma]^2-1}-\frac{2\partial_\theta N}{\det[\Sigma]+1}\right)\hat{N} - \left(\frac{A^*\partial_\theta \det[\Sigma]}{\det[\Sigma]^2-1}-\frac{\partial_\theta A^*}{\det[\Sigma]+1}\right)\hat{a}^2 \\&\quad- \left(\frac{A\partial_\theta \det[\Sigma]}{\det[\Sigma]^2-1}-\frac{\partial_\theta A}{\det[\Sigma]+1}\right)\hat{a}^{\dagger2} + \frac{N\partial_\theta \det[\Sigma]}{\det[\Sigma]^2-1}-\frac{\partial_\theta N}{\det[\Sigma]+1}-\frac{1}{2} \frac{\partial_\theta \det[\Sigma]}{\det[\Sigma]-1}\\
\eal

For $S_\beta$ we use $B = \beta - \hat{a}$.
\bal
S_\beta &= 2 \begin{pmatrix}
\hat{a}^\dagger - \beta^* & \hat{a}-\beta
\end{pmatrix}
\begin{pmatrix}
N & A\\
A^* & N 
\end{pmatrix}^{-1}
\begin{pmatrix}
\partial_\theta \beta \\
\partial_\theta\beta^*
\end{pmatrix}\\
&=\frac{2}{\det[\Sigma]}\begin{pmatrix}
\hat{a}^\dagger - (f  \alpha + g  \alpha^* + h )^* & \hat{a}-(f  \alpha + g  \alpha^* + h )
\end{pmatrix}
\begin{pmatrix}
N & -A \\
-A^* & N 
\end{pmatrix}
\begin{pmatrix}
\dot{f}  \alpha + \dot{g}  \alpha^* + \dot{h}  \\
(\dot{f}  \alpha + \dot{g}  \alpha^* + \dot{h} )^*
\end{pmatrix}\\
&=\frac{2}{\det[\Sigma]\det[J]}\begin{pmatrix}
\hat{a}^\dagger - \beta^* & \hat{a}-\beta
\end{pmatrix}
\begin{pmatrix}
N & -A \\
-A^* & N 
\end{pmatrix}
\begin{pmatrix}
\dot{f}  (f ^* \beta - g  \beta^* - f ^* h  + g  h ^*) + \dot{g}  (- g ^* \beta+f  \beta^*  - f  h ^* + g ^* h ) + \det[J]\dot{h}  \\
(\dot{f}  (f ^* \beta - g  \beta^* - f ^* h  + g  h ^*) + \dot{g}  (- g ^* \beta+f  \beta^*  - f  h ^* + g ^* h ) + \det[J]\dot{h} )^*
\end{pmatrix}\\
&=\frac{2}{\det[\Sigma]\det[J]}\begin{pmatrix}
\hat{a}^\dagger - \beta^* & \hat{a}-\beta
\end{pmatrix}
\begin{pmatrix}
N & -A \\
-A^* & N 
\end{pmatrix}
\begin{pmatrix}
(\dot{f} f^*-\dot{g} g^*)\beta + (-\dot{f} g +\dot{g} f)\beta^* + \det[J]\dot{h} -\dot{f}( f^* h - g h^*) - \dot{g}(  f h^* - g^* h)\\
(-\dot{f}^* g^* +\dot{g}^* f^*)\beta
+(\dot{f}^* f-\dot{g}^* g)\beta^*  + \det[J]\dot{h}^* -\dot{f}^*( f h^* - g^* h) - \dot{g}^*(  f^* h - g h^*)
\end{pmatrix}\\
&= \frac{2}{\det[\Sigma]\det[J]}\left(\tau^* \hat{a} + \tau \hat{a}^\dagger + (\mu^* \hat{a} + \nu \hat{a}^\dagger -\tau^* )\beta + (\mu \hat{a}^\dagger + \nu^* \hat{a} -\tau )\beta^* - \mu^*\beta^2 - \mu \beta^{*2} -(\nu + \nu^*) |\beta|^2\right)\\
&= \frac{2}{\det[\Sigma]\det[J]}\bigg( (\mu^* \hat{a} + \nu \hat{a}^\dagger -\tau^* )(\beta-\hat{a}) + (\mu \hat{a}^\dagger + \nu^* \hat{a} -\tau )(\beta^*-\hat{a}^\dagger) - \mu^*(\beta-\hat{a})^2 - \mu (\beta^*-\hat{a}^\dagger)^2 -(\nu + \nu^*) (\beta^*-\hat{a}^\dagger)(\beta-\hat{a})\\
&\quad +\tau^* \hat{a} + \tau \hat{a}^\dagger +(\mu^* \hat{a} + \nu \hat{a}^\dagger -\tau^* )\hat{a} + (\mu \hat{a}^\dagger + \nu^* \hat{a} -\tau )\hat{a}^\dagger-2\mu^*\beta \hat{a} + \mu^* \hat{a}^2 - 2\mu\beta^*\hat{a}^\dagger + \mu \hat{a}^{\dagger2}+(\nu+\nu^*)(-\beta \hat{a}^\dagger - \beta^* \hat{a} + \hat{N})\bigg)\\
&= \frac{2}{\det[\Sigma]\det[J]}\bigg( (-\mu^* \hat{a} -\nu^*\hat{a}^\dagger  -\tau^* )B+ (-\mu \hat{a}^\dagger - \nu \hat{a} -\tau )B^\dagger - \mu^*B^2 - \mu B^{\dagger2} -(\nu + \nu^*) B^\dagger B\\
&\quad +\tau^* \hat{a} + \tau \hat{a}^\dagger +(\mu^* \hat{a} + \nu \hat{a}^\dagger -\tau^* )\hat{a} + (\mu \hat{a}^\dagger + \nu^* \hat{a} -\tau )\hat{a}^\dagger -\mu^* \hat{a}^2   -\mu \hat{a}^{\dagger2} +(\nu+\nu^*)(-\hat{a}\hat{a}^\dagger)\bigg)\\
&=  \frac{2}{\det[\Sigma]\det[J]}\left( (-\mu^* \hat{a} -\nu^*\hat{a}^\dagger  -\tau^* )B+ (-\mu \hat{a}^\dagger - \nu \hat{a} -\tau )B^\dagger - \mu^*B^2 - \mu B^{\dagger2} -(\nu + \nu^*) B^\dagger B-\nu \right)\\
\eal

Now, we calculate the DQFI operator. Using the fact that $\int d^2\alpha\Pi_{\theta,\alpha} = I$ and $\int d^2\alpha\partial_\theta \Pi_{\theta,\alpha} = 0$, the DQFI operator is calculated as
\bal
Q_\theta &= \int_\mbC d^2 \alpha \mL_\theta \Pi_\theta^\alpha \mL_\theta\\
&= \int_\mbC d^2 \alpha (R_{\theta,\alpha}+\frac{\partial_\theta \det[J]}{\det[J]})\Pi_{\theta,\alpha}(R_{\theta,\alpha}+\frac{\partial_\theta \det[J]}{\det[J]})\\
&=\int_\mbC d^2\alpha \left(R_{\theta,\alpha} \Pi_{\theta,\alpha} R_{\theta,\alpha}  + \left(\frac{\partial_\theta \det[J_\theta]}{\det[J_\theta]}\right)^2\Pi_{\theta,\alpha} + \frac{\partial_\theta \det[J_\theta]}{\det[J_\theta]}(R_{\theta,\alpha} \Pi_{\theta,\alpha} +\Pi_{\theta,\alpha}R_{\theta,\alpha})\right)\\
&=\int_\mbC d^2\alpha \left(R_{\theta,\alpha} \Pi_{\theta,\alpha} R_{\theta,\alpha}  + \left(\frac{\partial_\theta \det[J_\theta]}{\det[J_\theta]}\right)^2\Pi_{\theta,\alpha} + \frac{\partial_\theta \det[J_\theta]}{\det[J_\theta]}(R_{\theta,\alpha} \Pi_{\theta,\alpha} +\Pi_{\theta,\alpha}R_{\theta,\alpha}+2\frac{\partial_\theta \det[J]}{\det[J]}\Pi_{\theta,\alpha}-2\frac{\partial_\theta \det[J]}{\det[J]}\Pi_{\theta,\alpha})\right)\\
&=\int_\mbC d^2\alpha \left(R_{\theta,\alpha} \Pi_{\theta,\alpha} R_{\theta,\alpha}  + \left(\frac{\partial_\theta \det[J_\theta]}{\det[J_\theta]}\right)^2\Pi_{\theta,\alpha} + \frac{\partial_\theta \det[J_\theta]}{\det[J_\theta]}(2\partial_\theta \Pi_{\theta,\alpha}-2\frac{\partial_\theta \det[J]}{\det[J]}\Pi_{\theta,\alpha})\right)\\
&=\int_\mbC d^2\alpha R_{\theta,\alpha} \Pi_{\theta,\alpha} R_{\theta,\alpha}  - \left(\frac{\partial_\theta \det[J_\theta]}{\det[J_\theta]}\right)^2\\
\eal

For the first term integral, we can calculate it as
\bal
I &\coloneq \int_\mbC d^2 \alpha R_{\theta,\alpha} \Pi_{\theta,\alpha} R_{\theta,\alpha}\\
&=\int_\mbC d^2 \alpha  \frac{\det[J]}{\pi}\left(\hat{D}(\beta)L_\theta\hat{D}^\dagger (\beta) + S_\beta \right)\Pi_{\theta,\alpha}\left(\hat{D}(\beta)L_\theta\hat{D}^\dagger (\beta) + S_\beta  \right)\\
&= \int_\mbC d^2 \alpha \frac{\det[J]}{\pi}\left(\hat{D}(\beta)L_\theta\sigma L_\theta\hat{D}^\dagger(\beta) +S_\beta \hat{D}(\beta)\sigma \hat{D}^\dagger(\beta)S_\beta+ S_\beta \hat{D}(\beta)\sigma L_\theta\hat{D}^\dagger(\beta) + \hat{D}(\beta)L_\theta\sigma \hat{D}^\dagger(\beta)S_\beta    \right)\\
&= \int_\mbC \frac{d^2 \beta}{\pi} \left(\hat{D}(\beta)L_\theta\sigma L_\theta\hat{D}^\dagger(\beta) +S_\beta \hat{D}(\beta)\sigma \hat{D}^\dagger(\beta)S_\beta+ S_\beta \hat{D}(\beta)\sigma L_\theta\hat{D}^\dagger(\beta) + \hat{D}(\beta)L_\theta\sigma \hat{D}^\dagger(\beta)S_\beta    \right)\\
&\coloneq J_1 + J_2 + J_3 + J_4.
\label{eq: DQFI int}
\eal
From the second-to-last to the last line, we define each term of the integral as $J_1, J_2, J_3, J_4$ respectively.

To calculate the integral, we use the fact $
\int_\mbC  \frac{d^2 \alpha}{\pi} \hat{D}(\alpha )\hat{O}\hat{D}^\dagger(\alpha) = \Tr[\hat{O}]
$ for the operator $\hat{O}$. Since $R$ does not depend on $\beta$, the first term is calculated as
\bal
J_1 = I_1^{\Sigma} 
&=\int_\mbC \frac{d^2 \beta}{\pi}\hat{D}(\beta)L_\theta\sigma L_\theta\hat{D}^\dagger(\beta) \\
&= \Tr[\sigma L_\theta^2]\\.
\label{eq: first term of intergral}
\eal
This is indeed the same formulation as state estimation for a Gaussian state~\cite{Safranek_2019, Monras2013nxm}. 

Now we calculate the other integral of \eqref{eq: DQFI int}. To calculate the higher-order moment, we state the following statement.
\begin{lemma}[Wick Theorem~\cite{Hackl2020ken}]
\label{wick theorem}
Consider a mean-zero Gaussian state $\sigma$. Consider the operators $\{\xi_i\}_i, \xi_i \in \{\hat{a}, \hat{a}^\dagger\}$. For odd moments, they are zero. For even moments, we can calculate them as
\bal
\Tr[\xi_1...\xi_{2n}\sigma] =\sum_{all} \prod_{i,j}\Tr[\xi_i \xi_j \sigma]
\eal
where $i < j$ and every element of $\{\xi_i\}_i$ shows up exactly once in the product of the second moments.
\end{lemma}
From here, we use $P = -\mu^* \hat{a} -\nu^* \hat{a}^\dagger - \tau^*$ and $C=\left(\frac{2}{\det[\Sigma]\det[J]}\right)^2$ for simplicity. Also, the fact $
B\hat{D}(\beta)\sigma \hat{D}^\dagger(\beta) 
=(\beta - \hat{a})\hat{D}(\beta)\sigma \hat{D}^\dagger(\beta) 
=-\hat{D}(\beta)\hat{a} \sigma \hat{D}^\dagger(\beta)$ and so forth, or using the fact provided in the later section \ref{sup: integral formula}, we can calculate the second term of the integral as
\bal
J_2 &= \int_\mbC \frac{d^2 \beta}{\pi} S_\beta \hat{D}(\alpha)\sigma \hat{D}^\dagger(\alpha) S_\beta\\
&=  C \int_\mbC d^2\beta\left( PB+ P^\dagger B^\dagger - \mu^*B^2 - \mu B^{\dagger2} -(\nu + \nu^*) B^\dagger B-\nu I\right)\hat{D}\sigma\hat{D}^\dagger\left( B^\dagger P^\dagger+ BP - \mu B^{\dagger2} - \mu^* B^{2} -(\nu + \nu^*) B^\dagger B-\nu^* I\right)\\
&= C\bigg(PP^\dagger \Tr[\hat{a}\sigma \hat{a}^\dagger] + P^\dagger P \Tr[\hat{a}^\dagger \sigma \hat{a}] + PP \Tr[\hat{a}\sigma \hat{a}] + P^\dagger P^\dagger \Tr[\hat{a}^\dagger \sigma \hat{a}^\dagger] + |\mu|^2 (\Tr[\hat{a}^2 \sigma \hat{a}^{\dagger2}] + \Tr[\hat{a}^{\dagger2} \sigma \hat{a}^2])\\
&\quad + \mu^{*2} \Tr[\hat{a}^4 \sigma] + \mu^2 \Tr[\sigma \hat{a}^{\dagger4}] + \mu^*(\nu+\nu^*) (\Tr[\hat{a}^2\sigma \hat{a}^\dagger \hat{a}]+ \Tr[\hat{a}^\dagger \hat{a} \sigma \hat{a}^2]) + \mu(\nu+\nu^*)(\Tr[\hat{a}^{\dagger2}\sigma \hat{a}^\dagger \hat{a}]+ \Tr[\hat{a}^\dagger \hat{a}\sigma \hat{a}^{\dagger2}])\\
&\quad +\mu^*(\nu + \nu^*) \Tr[\hat{a}^2 \sigma] + \mu(\nu + \nu^*)\Tr[\hat{a}^{\dagger2}\sigma] + (\nu + \nu^*)^2\Tr[\hat{a}^\dagger \hat{a} \sigma] + |\nu|^2 + (\nu + \nu^*)^2\Tr[\hat{a}^\dagger \hat{a} \sigma \hat{a}^\dagger \hat{a}]\bigg)\\
&= C\bigg((PP^\dagger+ P^\dagger P + (\nu + \nu^*)^2)n + (PP + \mu^*(\nu + \nu^*))\frac{A}{2} + (P^\dagger P^\dagger+\mu(\nu + \nu^*))\frac{A^*}{2} +3\mu^{*2}\frac{A^2}{4} + 3\mu^2\frac{A^{*2}}{4}+ P^\dagger P + |\nu|^2\\
&\quad+|\mu|^2 (N^2 + 1 +\frac{1}{2}|A|^2) + \mu^*(\nu + \nu^*)(\frac{3A}{2} n + \frac{A}{2} n + A (n + 1))\\&\quad+ \mu (\nu + \nu^*)(\frac{3A^*}{2} n+ \frac{A^*}{2} n + A^* (n + 1))+ (\nu + \nu^*)^2(\frac{1}{4}|A|^2 + 2n^2 + n)\bigg)\\
&= C\bigg((PP^\dagger+ P^\dagger P  + (\nu + \nu^*)^2)n + (PP +3 \mu^*(\nu + \nu^*))\frac{A}{2} + (P^\dagger P^\dagger+3\mu(\nu + \nu^*))\frac{A^*}{2} +3\mu^{*2}\frac{A^2}{4} + 3\mu^2\frac{A^{*2}}{4}+ P^\dagger P + |\nu|^2\\
&\quad+|\mu|^2 (N^2 + 1 +\frac{1}{2}|A|^2) + 3\mu^*(\nu + \nu^*)nA  + 3\mu (\nu + \nu^*)n A^*+ (\nu + \nu^*)^2(\frac{1}{4}|A|^2 + 2n^2 + n)\bigg)\\
&=C\bigg(\big(N(|\mu|^2+|\nu|^2)+(\mu\nu A^*+\mu^*\nu^*A)\big)\hat{N} + (|\mu|^2+|\nu|^2)n+|\nu|^2+\frac{1}{2}\mu\nu A^*+\frac{1}{2}\mu^*\nu^*A\\
&\quad+ (\nu \mu^*N + \mu^{*2}\frac{A}{2} + \nu^2 \frac{A^*}{2})\hat{a}^2 + (\nu^* \mu N + \mu^2\frac{A^*}{2} + \nu^{*2} \frac{A}{2})\hat{a}^{\dagger2}\\
&\quad+ \big((\nu\tau^*+\mu^*\tau)N + \tau^*\mu^*A + \tau\nu A^*\big)\hat{a} + \big((\nu^*\tau+\mu\tau^*)N + \tau\mu A^* + \tau^*\nu^*A\big)\hat{a}^\dagger\\
&\quad+|\nu+\nu^*|^2(\frac{1}{4}|A|^2 + \frac{1}{2}N^2 -\frac{1}{2})+ |\tau|^2 N + 3N(\nu+\nu^*)(\mu\frac{A^*}{2}+\mu^*\frac{A}{2})+|\nu|^2\\&\quad + \tau^2 \frac{A^*}{2}+\tau^{*2}\frac{A}{2}+|\mu|^2(N^2+\frac{1}{2}|A|^2+1)+\frac{3}{4}(\mu^{*2}A^2+\mu^2A^{*2})\bigg)\\
 &=\left(\frac{2}{\det[\Sigma]\det[J]}\right)^2\bigg((\nu^* \phi + \mu \psi^*)\hat{N} + \frac{1}{2}(\nu \psi^* + \mu^* \phi)\hat{a}^2 + \frac{1}{2}(\nu^* \psi + \mu \phi^*)\hat{a}^{\dagger2}+ (\tau \psi^* + \tau^* \phi)\hat{a} + (\tau^* \psi + \tau \phi^*)\hat{a}^\dagger\\
&\quad+ |\tau|^2N + \frac{\tau^{*2}A}{2} + \frac{\tau^2 A^*}{2} + \frac{1}{2}(\nu^*\phi + \mu \psi^*) + \det[\Sigma](|\mu|^2-\frac{1}{4}(\nu + \nu^*)^2)+ \frac{3}{4}(\phi + \phi^*)^2 + \frac{1}{2}(|\nu|^2-\nu^2 - \nu^{*2}+|\mu|^2)\bigg)\\
&=\left(\frac{2}{\det[\Sigma]\det[J]}\right)^2\bigg((\nu^* \phi + \mu \psi^*)\hat{N} + \frac{1}{2}(\nu \psi^* + \mu^* \phi)\hat{a}^2 + \frac{1}{2}(\nu^* \psi + \mu \phi^*)\hat{a}^{\dagger2}+ (\tau \psi^* + \tau^* \phi)\hat{a} + (\tau^* \psi + \tau \phi^*)\hat{a}^\dagger\\
&\quad+ |\tau|^2N + \frac{\tau^{*2}A}{2} + \frac{\tau^2 A^*}{2} + \frac{1}{2}(\nu^*\phi + \mu \psi^*) + (\det[\Sigma]+ 2)(|\mu|^2-\frac{1}{4}(\nu + \nu^*)^2) + \frac{3}{2}(|\nu|^2-|\mu|^2)\bigg) + 3\bigg(\frac{\partial_\theta \det[J]}{\det[J]}\bigg)^2\\
\label{eq: 2nd integral}
\eal

Lastly, we calculate the third and fourth terms of the integral, $J_3, J_4$. With an operator $\hat{A}$, we can see
\bal
K[\hat{A}] &\coloneq \int \frac{d^2\beta}{\pi} S_\beta \hat{D}(\beta)\sigma \hat{A} \hat{D}^\dagger(\beta)\\
&= \frac{2}{\det[\Sigma]\det[J]}(- \mu^* \Tr[\hat{a}^2 \sigma \hat{A}] - \mu \Tr[\hat{a}^{\dagger2}\sigma \hat{A}]-(\nu + \nu^*)\Tr[\hat{a}^\dagger \hat{a} \sigma \hat{A}] - \nu \Tr[\sigma \hat{A}]).\\
\eal
Using this notation, we know
\bal
K[\hat{A}^\dagger]^\dagger &= \int \frac{d^2\beta}{\pi} \hat{D}(\beta) \hat{A}\sigma \hat{D}^\dagger(\beta)S_\beta.\\
\eal
We are going to calculate with $\hat{A} \in \{I, \hat{N}, \hat{a}^2, \hat{a}^{\dagger2}\}$
\bal
K[I] + K[I]^\dagger  &= \frac{2}{\det[\Sigma]\det[J]}(-\mu^*A - \mu A^* - (\nu + \nu^*)N)\\
&= -\frac{2\partial_\theta \det[J]}{\det[J]}\\
\eal
\bal
K[\hat{a}^2] + K[(\hat{a}^\dagger)^2]^\dagger   &=\frac{2}{\det[\Sigma]\det[J]}\bigg( 
-\frac{3}{2}\mu^* A^2 -\mu(\frac{1}{2}|A|^2+N^2+1)-\frac{3}{2}(\nu + \nu^*)NA\bigg)\\
&= \frac{1}{\det[\Sigma]\det[J]}\bigg(-3\partial_\theta \det[J]\det[\Sigma]A -2(\det[\Sigma]+1)\mu\bigg)\\
\eal
\bal
K[\hat{a}^{\dagger2}] + K[\hat{a}^{2}]^\dagger   &= \frac{2}{\det[\Sigma]\det[J]}\bigg(
-\frac{3}{2}\mu A^{*2} -\mu^*(\frac{1}{2}|A|^2+N^2+1)-\frac{3}{2}(\nu + \nu^*)NA^*\bigg)\\
&= \frac{1}{\det[\Sigma]\det[J]}\bigg(-3\partial_\theta \det[J]\det[\Sigma]A^* -2(\det[\Sigma]+1)\mu^*\bigg)\\
\eal
\bal
K[\hat{N}] + K[\hat{N}]^\dagger    &= \frac{2}{\det[\Sigma]\det[J]}\bigg(-\frac{\mu^*A}{2}(3N-1)-\frac{\mu A^*}{2}(3N-1) - (\nu + \nu^*)(N^2-n-1+\frac{1}{2}|A|^2)\bigg)\\
&=\frac{1}{\det[\Sigma]\det[J]}\bigg(-(3N-1)\partial_\theta \det[J]\det[\Sigma]+(\nu + \nu^*)(\det[\Sigma]+1)\bigg)\\
\eal
Using this, the sum of the third and fourth terms of \eqref{eq: DQFI int} can be written as
\bal
 \mI_3 &= J_3 + J_4
 = \left(\frac{2N\partial_\theta \det[\Sigma]}{\det[\Sigma]^2-1}-\frac{2\partial_\theta N}{\det[\Sigma]+1}\right)\big(K[\hat{N}] + K[\hat{N}]^\dagger \big) - \left(\frac{A^*\partial_\theta \det[\Sigma]}{\det[\Sigma]^2-1}-\frac{\partial_\theta A^*}{\det[\Sigma]+1}\right)\big(K[\hat{a}^2] + K[(\hat{a}^\dagger)^2]^\dagger \big)  \\
&\quad- \left(\frac{A\partial_\theta \det[\Sigma]}{\det[\Sigma]^2-1}-\frac{\partial_\theta A}{\det[\Sigma]+1}\right)\big(K[\hat{a}^{\dagger2}] + K[\hat{a}^{2}]^\dagger \big)  + \left(\frac{N\partial_\theta \det[\Sigma]}{\det[\Sigma]^2-1}-\frac{\partial_\theta N}{\det[\Sigma]+1}-\frac{1}{2} \frac{\partial_\theta \det[\Sigma]}{\det[\Sigma]-1}\right)\big(K[I] + K[I]^\dagger  \big)\\
\eal
\bal
&=\frac{1}{\det[\Sigma]\det[J]} \frac{\partial_\theta \det[\Sigma]}{\det[\Sigma]^2-1}\bigg(\det[\Sigma]\partial_\theta \det[J](-6N^2+2N+6|A|^2) + 2((\nu + \nu^*)N+\mu A^* + \mu^* A)(\det[\Sigma + 1])\bigg)\\
&\quad+ \frac{1}{\det[\Sigma]\det[J]}\frac{1}{\det[\Sigma]+1}\bigg(3\det[\Sigma]\partial_\theta \det[J](2N\partial_\theta N - A\partial_\theta A^* -A^*\partial_\theta A)-2\partial_\theta N \partial_\theta \det[J] \det[\Sigma]\bigg)\\
 &\quad+\frac{1}{\det[J]\det[\Sigma]}\bigg(-2(\nu + \nu^*)\partial_\theta N -2 \mu^* \partial_\theta A-2 \mu \partial_\theta A^*\bigg)-\frac{2\partial_\theta \det[J]}{\det[J]} \left(\frac{N\partial_\theta \det[\Sigma]}{\det[\Sigma]^2-1}-\frac{\partial_\theta N}{\det[\Sigma]+1}-\frac{1}{2} \frac{\partial_\theta \det[\Sigma]}{\det[\Sigma]-1}\right)\\
&=\frac{1}{\det[\Sigma]\det[J]} \frac{\partial_\theta \det[\Sigma]}{\det[\Sigma]^2-1}\bigg(-4\det[\Sigma]^2\partial_\theta \det[J] + 2(N+1)\det[\Sigma]\partial_\theta \det[J] \bigg)\\
&\quad+ \frac{1}{\det[J]}\frac{1}{\det[\Sigma]+1}\bigg(3\partial_\theta \det[J]\partial_\theta \det[\Sigma]-2\partial_\theta N \partial_\theta \det[J] \bigg)\\
&\quad +\frac{1}{\det[J]\det[\Sigma]}\bigg(-2(\nu + \nu^*)\partial_\theta N -2 \mu^* \partial_\theta A-2 \mu \partial_\theta A^*\bigg)-\frac{2\partial_\theta \det[J]}{\det[J]} \left(\frac{N\partial_\theta \det[\Sigma]}{\det[\Sigma]^2-1}-\frac{\partial_\theta N}{\det[\Sigma]+1}-\frac{1}{2} \frac{\partial_\theta \det[\Sigma]}{\det[\Sigma]-1}\right)\\
\eal
\bal
&=\frac{-4\det[\Sigma]\partial_\theta \det[J]}{\det[J]} \frac{\partial_\theta \det[\Sigma]}{\det[\Sigma]^2-1} + \frac{2(N+1)\partial_\theta \det[\Sigma]}{\det[\Sigma]^2-1}\frac{\partial_\theta \det[J]}{\det[J]} + \frac{1}{\det[J]}\frac{3\partial_\theta \det[J]\partial_\theta \det[\Sigma]}{\det[\Sigma]+1}-\frac{1}{\det[J]}\frac{2\partial_\theta N \partial_\theta \det[J]}{\det[\Sigma]+1} \\
&\quad +\frac{1}{\det[J]\det[\Sigma]}\bigg(-2(\nu + \nu^*)\partial_\theta N -2 \mu^* \partial_\theta A-2 \mu \partial_\theta A^*\bigg)-\frac{2\partial_\theta \det[J]}{\det[J]} \left(\frac{N\partial_\theta \det[\Sigma]}{\det[\Sigma]^2-1}-\frac{\partial_\theta N}{\det[\Sigma]+1}-\frac{1}{2} \frac{\partial_\theta \det[\Sigma]}{\det[\Sigma]-1}\right)\\
&=  -\frac{2}{\det[J]\det[\Sigma]}\bigg((\nu + \nu^*)\partial_\theta N + \mu^* \partial_\theta A+ \mu \partial_\theta A^*\bigg)\\
\label{eq: 3rd integral}
\eal
Combining \eqref{eq: first term of intergral}, \eqref{eq: 2nd integral}, and \eqref{eq: 3rd integral}, we get the statement of the first proposition. 
\end{proof}

\subsection{Derivation of Theorem \ref{corr:supcorr3}}
\begin{proof}
Now, we perform the following transformations or substitutions:
\begin{enumerate}[(i).]
\item Define~$V \coloneqq ( \partial_\theta J) J_\theta^{-1} = \begin{pmatrix}
        \kappa & \lambda \\ \lambda^* & \kappa^*
    \end{pmatrix}$ so that
    \begin{equation}
        V_{11} = V_{22}^*
        = \kappa = \frac{\dot{f} f^* - \dot{g} g^* }{\det J_\theta} \quad \text{and} \quad V_{12} = V_{21}^* = \lambda = \frac{\dot{g} f - \dot{f} g}{\det J_\theta} \, .
    \end{equation}
    This leads to
    \begin{align}
        \mu &= (\dot{g} f - \dot{f} g) N - (\dot{f^*} f - \dot{g^*} g) A = \det J_\theta \left ( V_{12} N - V_{22} A\right ) \, , \\
        \nu &= (\dot{f} f^* - \dot{g} g^*) N - (\dot{g^*} f^* - \dot{f^*} g^*) A = 
        \det J_\theta \left ( V_{11} N - V_{21} A \right ) \, ,
    \end{align}
    and
    \begin{align}
        \phi &= \nu N + \mu^* A 
        = (\det \Sigma) (\det J_\theta ) V_{11}
        \implies \phi + \phi^* = 
        (\det \Sigma) (\det J_\theta ) (V_{11} + V_{22}) = ( \det \Sigma ) (\partial_\theta \det J_\theta) 
        \, ,\\
        \psi &= \mu N + \nu^* A =
        (\det \Sigma) (\det J_\theta ) V_{12} 
        \, ,
    \end{align}
    where the second step in the first equation follows from
    \begin{equation}
        \Tr V = \kappa + \kappa^* =  (\partial_\theta \det J_\theta)/\det J_\theta \, .
    \end{equation}
    Further, the simplified forms for~$\mu$ and~$\nu$
    lead to
    \begin{align}
        \mu + \mu^* &= \det J_\theta \left ( V_{12} N - V_{22} A + V_{21} N - V_{11}  A^* \right )  = ( \det J_\theta ) (\det \Sigma_\theta ) \Tr [ \Sigma_\theta^{-1} V X ] \, , \\
        \nu + \nu^* &= \det J_\theta \left ( V_{11} N - V_{21} A + V_{22} N - V_{12}  A^* \right )  = ( \det J_\theta ) (\det \Sigma_\theta ) \Tr [ \Sigma_\theta^{-1} V ] \, .
    \end{align}
    where $X$ is Pauli $X$ matrix.
    \item The coefficients of the quadratic terms, previously written as~$\nu^* \phi + \mu \psi^*$,
    $\nu \psi^* + \mu^* \phi$,
    $\nu^* \psi + \mu \phi^*$, now become
    \begin{align}
        \nu^* \phi + \mu \psi^* &= (\det J_\theta )^2 \det \Sigma_\theta \left (  ( \kappa^* N - \lambda A^* ) \kappa 
        +   ( \lambda N - \kappa^* A )  \lambda^* \right ) 
        = (\det J_\theta \, \det \Sigma_\theta )^2  
        \left (V^\dagger \Sigma_\theta^{-1} V \right)_{11} \\
\nu \psi^* + \mu^* \phi &=
        (\det J_\theta \, \det \Sigma_\theta )^2  
        \left (V^\dagger \Sigma_\theta^{-1} V \right)_{21} \\
\nu^* \psi + \mu \phi^* &=
        (\det J_\theta \, \det \Sigma_\theta )^2  
        \left (V^\dagger \Sigma_\theta^{-1} V \right)_{12} \\
    \end{align}
    This clearly shows that the quadratic in~$a$ and~$a^\dagger$ terms in~$Q_\theta$ can be written as~$A^\dagger (  \mathcal{M}\otimes \mathds{1} ) A$ for a~$2 \times 2$ matrix~$\mathcal{M}\propto V^\dagger \Sigma_\theta^{-1} V$, leading to a precision bound term that is a linear combination of the second moments of the input state plus a constant term.
    \item Consider the substitution
    \begin{align}
    \tau &= \det[J_\theta](N\dot{h}-A\dot{h}^*) -\nu h - \mu h^*\\
    &= \det[J_\theta] \left ( N \dot{h} - A \dot{h}^* - (\kappa N - \lambda^* A) h - (\lambda N - \kappa^* A) h^* \right )\\
    & = \det[J_\theta] \det[\Sigma_\theta] \left ( \Sigma_\theta^{-1} (\partial_\theta - V) \begin{pmatrix} h \\ h^* \end{pmatrix}\right )_{1}\\
\end{align}
Therefore,
\bal
\begin{pmatrix} \tau, \tau^* \end{pmatrix}^\top &= \det[J_\theta] \det[\Sigma_\theta] \left ( \Sigma_\theta^{-1} (\partial_\theta - V) \begin{pmatrix} h \\ h^* \end{pmatrix}\right )= \det[J_\theta]\det[\Sigma_\theta]\Sigma_\theta^{-1} D_\theta\vec{h}.
\eal
    Then, as a result,
    we get the terms
    \begin{align}
        \tau \psi^* + \tau^* \phi &= (\det \Sigma_\theta )^2 (\det J_\theta)^2 \begin{pmatrix} \lambda^* & \kappa \end{pmatrix} \begin{pmatrix} \tau \\ \tau^* \end{pmatrix} \\
        \tau^* \psi + \tau \phi^* &= (\det \Sigma_\theta )^2 (\det J_\theta)^2 \begin{pmatrix} \kappa^* & \lambda \end{pmatrix} \begin{pmatrix} \tau \\ \tau^* \end{pmatrix} \\
        \vert \tau\vert^2 N + \frac{\tau^{*2} A}{2} + \frac{\tau^2 A^*}{2} &= \frac12 \begin{pmatrix} \tau^* & \tau \end{pmatrix} \Sigma_\theta \begin{pmatrix} \tau \\ \tau^* \end{pmatrix}
        = \frac12 \begin{pmatrix} \tau^* & \tau \end{pmatrix} \begin{pmatrix}
        N & A \\ A^* & N
    \end{pmatrix} \begin{pmatrix} \tau \\ \tau^* \end{pmatrix}
    \end{align}    
\end{enumerate}

Applying the above substitutions, we get the statement of the theorem \ref{corr:supcorr3}.
\end{proof}

\bal
X\equiv\int d^2\alpha\,\mathcal L_\alpha\Pi_\alpha = i x\,I,\qquad x=-
\frac{2\,\mathrm{Im}\,\nu}{\det\Sigma\,\det
J}=i\,\mathrm{Tr}\!\left[K\Sigma^{-1}V\right]
\eal
\bal
\tilde{\mathcal L}_\alpha=\mathcal L_\alpha+X,\qquad
\int\Pi_\alpha\tilde{\mathcal L}_\alpha\,d^2\alpha=X^\dagger+X=0,\qquad
\tilde Q=\int\tilde{\mathcal L}_\alpha^\dagger\Pi_\alpha\tilde{\mathcal
L}_\alpha\,d^2\alpha = Q-x^2 I
\eal

\bal
\mathcal F^{(n)}\le \mathrm{Tr}\big[\tilde
Q^{(n)}\rho\big]=\sum_{i=1}^{n}\mathrm{Tr}\big[\tilde Q\,\rho_i\big]\le
n\left[\mathcal I_D(E)-x^2\right]
\eal

\section{Proposition \ref{prop:closed} in the main text}\label{Closed-form Gaussian DQFI bound for~$h=0$}
We now see the proposition \ref{prop:closed} in the main text. Clearly, the first term in Eq.~\eqref{eq:DQFISimpForm} represents the seed-state QFI, the second term combines the second moments of the input state, the third term combines the first moments of the input state and the fourth term is a constant independent of the input state. Using Theorem~\ref{corr:supcorr3}, and writing the coefficient of~$a$ in Eq.~\eqref{eq:DQFISimpForm} as~$\ell:=b_{2}+ b_{1}^{*}$, we can express the DQFI functional~$\Tr[Q_\theta \rho_\mathrm{in}]$ as
\begin{equation}\label{eq:moment}
\mathrm{Tr}[Q_\theta\rho_\mathrm{in}]
=\Tr[\sigma_\theta L_\theta^2]+\mathcal{M}_{11}+c_{0}
+2\mathcal{M}_{11}\,\langle\hat{N}\rangle
+2\,\mathrm{Re}\big[\mathcal{M}_{21}\langle a^{2}\rangle\big]
+2\,\mathrm{Re}\big[\ell \, \langle a\rangle\big] \, ,
\end{equation}
which shows that this upper-bound to the CFI~$\mathcal{F}_\theta[\rho_\mathrm{in}]$ depends on $\rho_\mathrm{in}$ \emph{only} through $\langle\hat{N}\rangle$, $\langle a\rangle$ and~$\langle a^{2}\rangle$. Any two states with matching moments produce the same upper bound, no matter how non-Gaussian either is. For all the examples in the main text, we have~$h = 0$, in which case the maximization of~$\Tr[Q_\theta \rho_\mathrm{in}]$ can be solved in closed-form over all CV states satisfying some energy constraint. We show this below.

\begin{equation}
\label{eq:TrQMaxWithNoH}
    \mathcal{I}_D =  \sup_{\langle \hat{N} \rangle_{\rho_\mathrm{in}} \leq E} \! \Tr[Q_\theta \rho_\mathrm{in}] =\Tr[\sigma L_\theta^2] + C + 2 \mathcal{M}_{11} E  + 2 \vert \mathcal{M}_{12} \vert \sqrt{E(E+1)}
   = O(2 \left \Vert  \mathcal{M} \right \Vert_\mathrm{sp}^2  E ),
\end{equation}
where~$C =   \mathcal{M}_{11} + c_0$ and~$\Vert \, \cdot \,  \Vert_\mathrm{sp}^2$ denotes the spectral norm, here equaling the largest eigenvalue of~$\mathcal{M}$.

More generally, for any CV state, we can define the coherent split~$m \coloneqq \langle a\rangle$ and the two subtracted second-order quantities~~$s_1 \coloneqq \langle\hat{N}\rangle-\vert m\vert^{2}$ and $s_2 \coloneqq \langle a^{2}\rangle-m^{2}$. The uncertainty relation and a Cauchy--Schwarz inequality then lead to
\begin{equation}\label{eq:CS}
|s_{2}|^{2} \;\le\; s_1(s_1+1),
\end{equation}
which is saturated iff the input state is (a displacement of) a pure squeezed vacuum. Fixing the energy budget $\langle\hat{N}\rangle=|m|^{2}+s_1 = E$, the maximization of the expression in \eqref{eq:moment} proceeds by first aligning the phases of~$m$ and~$s_2$ to~$\mathcal{M}_{21}$ and~$\ell$, yielding
\begin{equation}\label{eq:sup1}
\sup_{|m|^{2}+s_1=E}\Big[2 \, \mathcal{M}_{11}E+
2 \, \vert\mathcal{M}_{21}\vert\big(\vert m \vert^{2}+\sqrt{s_1(s_1+1)}\big)+2\vert\ell\vert\,\vert m\vert\Big].
\end{equation}
Setting~$u \coloneqq \vert m \vert^{2}\in[0,E]$ reduces
Eq.~\eqref{eq:sup1} to a one-dimensional problem
with two cases:

\medskip\noindent\textbf{Case 1: $\ell=0$},
which holds whenever $\partial_\theta \vec h-V\vec h=0$ and in particular for $h=0$. The non-constant term in the objective is $ 2 \, \vert \mathcal{M}_{21} \vert \big(u+\sqrt{(E-u)(E-u+1)}\big)$, whose derivative $2 \vert \mathcal{M}_{21}\vert \big[1-(2(E-u)+1)/(2\sqrt{(E-u)(E-u+1)})\big]$ is negative in the interval~$[0,E]$ so that the optimum sits at $u=0$, allocating all the energy into squeezing, requiring a pure squeezed vacuum input state with squeezing axis fixed by $\arg\mathcal{M}_{21}$. The corresponding DQFI for this case is given by
\begin{equation}\label{eq:IDnoh}
\mathcal I_D=\Tr[\sigma L_\theta^2]+C+2\mathcal{M}_{11}E
+2 \vert \mathcal{M}_{21}\vert \sqrt{E(E+1)}\;
\qquad(\ell=0;\ C=\mathcal{M}_{11}+c_{0}),
\end{equation}
matching Eq.~\eqref{eq:TrQMaxWithNoH} above.

\medskip\noindent\textbf{Case 2: $\ell\neq0$},
which represents displacement drift. The first-order optimality condition becomes \[\partial_u \left ( 2\vert \mathcal{M}_{21} \vert u+2\vert\ell\vert\sqrt u+2\vert\mathcal{M}_{21}\vert\sqrt{(E-u)(E-u+1)} \right ) = 0 \, , \] which is a quartic polynomial in~$\sqrt{u}$. The physical root~$u^\star(E)\in[0,E]$ is unique, can be solved numerically and only depends on the ratio~$\vert \ell\vert / \vert \mathcal{M}_{21}\vert$. Moreover, the two limits are clear: (i) all the energy is allocated to squeezing ($u^\star\to 0$) if the displacement drift is small~($\vert \ell \vert /\vert\mathcal{M}_{21}\vert \to 0$), and (ii) all the energy is allocated to displacement~($u^\star\to E$) if the drift is large~($\vert \ell \vert /\vert\mathcal{M}_{21}\vert\gg\sqrt E$). At~$\mathcal{M}_{21}=0$, the optimum is $u^\star=E$ and the non-constant term in the objective equals~$2|\ell|\sqrt E$, representing a coherent probe state. For general non-zero displacement drift, the expression in Eq.~\eqref{eq:sup1} is maximized by a displaced squeezed vacuum state with~$\vert \langle a \rangle \vert^{2}=u^\star(E)$
\begin{prop}[Maximum of DQFI Functional]
For every choice of $(\mathcal{M},\mathbf b,\mathcal{I}_1^\Sigma,c_{0})$ arising from a Gaussian POVM in Theorem~\ref{thm:main}, the maximum of~$\Tr[Q_\theta \rho_\mathrm{in}]$ over energy-constrained CV states ($\Tr[ \hat{N} \rho_\mathrm{in} ] \leq E$) is attained by a pure Gaussian displaced-squeezed-vacuum state~$|\alpha,\xi\rangle$ with~$|\alpha|^{2}=u^\star(E)$ and~$\sinh^{2}(\vert \xi \vert) =E-u^\star(E)$ and phases chosen so as to align~$\alpha$ and~$\ell$. Non-Gaussian probes cannot produce a larger value of this bound.
\end{prop}

\begin{remark}
    The optimal probe states found above maximize the DQFI functional~$\Tr[Q_\theta \rho_\mathrm{in}]$ over energy-constrained CV input states, but do not necessarily maximize the CFI~$\mathcal{F}_{\theta,E}$. In other words, these states maximize the upper bound but need not saturate the inequalities in Eq.~\eqref{eq: dqfi bound constricution}; non-Gaussian states may still be required to reach the maximum CFI. As a result, non-Gaussian probe states may still be required to achieve the maximum CFI under energy constraints.
\end{remark}

\section{Examples}\label{supp: examples}
\subsection{Fixed total energy comparison}
In the main text, we provided a numerical calculation of how much Fisher information a probe state can provide. In this section, we compare different probes using the same total energy.

\begin{figure*}
\centering
\includegraphics[width=0.95\linewidth]{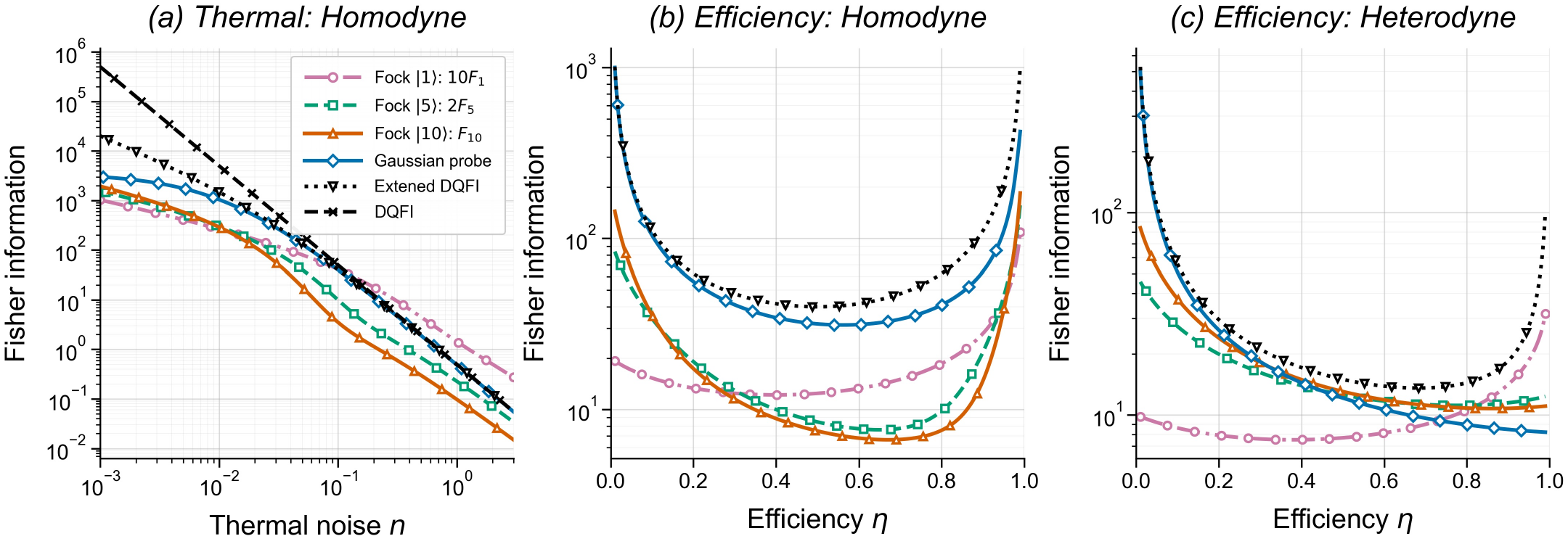}
\caption{Comparison between CFI of Gaussian probe, non-Gaussian probe, and DQFI with the same total energy. We take the total energy $E = 10$ for the three plots. For Fock probes, we multiply the Fisher information with integer to make the total energy the same.}
\label{fig: main plot total energy}
\end{figure*}

In the main text, although we used maximum energy for the Gaussian probe, Fock probes may have lower energy. To match the total of each settings, we multiply attained Fisher information with appropriate integer. Fig \ref{fig: main plot total energy} shows the numerical calculation of the same settings in the main text only total energy condition differences.

As we see in the plots, total Fisher information provided by the non-Gaussian probe may surpass the DQFI. Although this seems contradictory, DQFI is a bound for fixed energy with one repetition; therefore, the validity of the bound still holds.

Although non-Gaussian has some advantages in some settings when total energy is considered, it is still negligible, supporting the conclusion of the main text.

\subsection{Thermal noise $\bar n$} \label{supp: thermal noise}
We consider thermal noise, which changes the covariance matrix of the seed state $\Sigma$ to $\Sigma + 2\bar{n}I$. In this case, because none of $f, g, h$ depends on the thermal noise parameter, the DQFI of the setting can be simply written as the state QFI of the seed state.

\begin{prop}
For thermal noise $\bar{n}$ estimation, DQFI can be calculated as
\bal
\label{eq:thermalDQFI}
\mI_D &= \mI_Q[\sigma_{\bar{n}}]=\begin{cases}
    \displaystyle\frac{1}{2\bar{n}^2}& \text{(Homodyne)} \\[7pt]
    \displaystyle\frac{1}{\bar{n}(\bar{n}+1)}            & \text{(Heterodyne)} \\
  \end{cases}
\eal
Considering nSLD operators, extended DQFI can be written as 
\bal
\tilde{\mI}_D
  &=\begin{cases}
  \displaystyle \min_{\braket{\hat{x}^2}}\frac{1}{2\bar{n}(\bar{n}+2\braket{\hat{x}^2})}\quad \text{(Homodyne)} 
\\[9pt]
\displaystyle \frac{\bar{n} + (2\bar{n} + 1)E}{\bar{n}(\bar{n}+1)(\bar{n} + 1 + (2\bar{n} + 1)E)}\quad \text{(Heterodyne)} 
  \end{cases}
\label{sup: dqfi efficency}
\eal
where $\braket{\hat{x}^2} =\frac{1}{2} + E -\sqrt{E(E + 1)} $.
Also, the CFI of thermal noise estimation with a Gaussian probe can be written as 
\begin{equation}
\label{eq:CFIthermal}
  \mF_{\mathrm{Gauss}}^\mathrm{max}=
  \begin{cases}
    \displaystyle \frac{1}{2\bar{n}(\bar{n}+2\braket{\hat{x}^2}) +  2\braket{\hat{x}^2}^2} \quad \text{(Homodyne)} \\[10pt]
    \displaystyle \max\bigg\{\frac{1}{(\bar{n}+1)^2}, \frac{(\bar{n} + 1)^2 + (2\bar{n} + 3)E + 2E^2}{[(\bar{n} + 1)^2 + (2 \bar{n} + 1)E]^2}\bigg\} \quad\text{(Heterodyne)} \\
  \end{cases}
\end{equation}
\end{prop}
\begin{proof}
For Eq. \eqref{eq:thermalDQFI}, see Ref.\cite{Monras_2011}, and for Eq.\eqref{eq:CFIthermal}, it is easy to check from Eq.\eqref{eq: classical fisher information}, and see Ref. \cite{Cenni2022thermometryof}.

We now consider the derivation of Eq.\eqref{sup: dqfi efficency}. For homodyne detection, we can write the thermal parameter-dependent POVM elements as 
\bal
\Pi_{\bar{n}, x} &= \frac{1}{\sqrt{2\pi \bar{n}}} \exp[-\frac{(\hat{x} - x)^2}{2\bar{n}}].
\eal
Note that because the seed state is an infinitely squeezed state, the measurement observable of the POVM element has only one dimension in the phase space. By taking the derivative of this operator with respect to $\bar{n}$, with real $\lambda$, we get
\bal
2\partial_{\bar{n}} \Pi_{\bar{n}, x} &= \frac{2}{\sqrt{2\pi \bar{n}}} \exp[-\frac{(\hat{x} - x)^2}{2\bar{n}}] (-\frac{1}{2\bar{n}} +\frac{(\hat{x} - x)^2}{2\bar{n}^2} )\\
&= \frac{2}{\sqrt{2\pi \bar{n}}} \exp[-\frac{(\hat{x} - x)^2}{2\bar{n}}] \big(\frac{(\hat{x} - x)^2-\bar{n}}{2\bar{n}^2}(1-\lambda)\big)  + \frac{-\lambda}{2\bar{n}} \frac{2}{\sqrt{2\pi \bar{n}}} \frac{\partial}{\partial \hat{x}}\bigg((\hat{x} - x)\exp[-\frac{(\hat{x} - x)^2}{2\bar{n}}]\bigg) \\
&= \frac{2}{\sqrt{2\pi \bar{n}}} \exp[-\frac{(\hat{x} - x)^2}{2\bar{n}}] \big(\frac{(\hat{x} - x)^2-\bar{n}}{2\bar{n}^2}(1-\lambda)\big)  + \frac{i\lambda}{\bar{n}} \frac{1}{\sqrt{2\pi \bar{n}}}[\hat{p}, (\hat{x} - x)\exp[-\frac{(\hat{x} - x)^2}{2\bar{n}}]]\\
&= \bigg( (1-\lambda)\frac{(\hat{x} - x)^2 - \bar{n}}{2\bar{n}^2} -\frac{i\lambda (\hat{x}-x)\hat{p} }{\bar{n}}\bigg)^\dagger \Pi_{\bar{n}, x} + \Pi_{\bar{n}, x}\bigg( (1-\lambda)\frac{(\hat{x} - x)^2 - \bar{n}}{2\bar{n}^2} -\frac{i\lambda (\hat{x}-x)\hat{p}}{\bar{n}}\bigg),
\eal
where we used $[\hat{p}, f(\hat{x})] = -i\frac{\partial}{\partial \hat{x}}f(\hat{x})$.

Therefore, $\big( (1-\lambda)\frac{(\hat{x} - x)^2 - \bar{n}}{2\bar{n}^2} -\frac{i\lambda (\hat{x}-x)\hat{p}}{\bar{n}}\big)$ for all real $\lambda$ is a valid nSLD operator of a POVM element. This leads to the explicit form of the extended DQFI operator as
\bal
\tilde{Q}_{\bar{n}} &= \int_x dx \bigg( (1-\lambda)\frac{(\hat{x} - x)^2 - \bar{n}}{2\bar{n}^2} -\frac{i\lambda (\hat{x}-x)\hat{p} }{\bar{n}}\bigg)^\dagger \Pi_{\bar{n}, x}\bigg( (1-\lambda)\frac{(\hat{x} - x)^2 - \bar{n}}{2\bar{n}^2} -\frac{i\lambda (\hat{x}-x)\hat{p}}{\bar{n}}\bigg)\\
&= \int_x dx \bigg((1-\lambda)\frac{(\hat{x} - x)^2 - \bar{n}}{2\bar{n}^2}\bigg)^2\Pi_{\bar{n}, x} +i \int_x dx \hat{p}\bigg(\frac{\lambda (\hat{x} - x)}{\bar{n}}\bigg((1-\lambda)\frac{(\hat{x} - x)^2 - \bar{n}}{2\bar{n}^2}\bigg)\Pi_{\bar{n}, x}\bigg)\\
&\quad -i \int_x dx \bigg(\frac{\lambda (\hat{x} - x)}{\bar{n}}\bigg((1-\lambda)\frac{(\hat{x} - x)^2 - \bar{n}}{2\bar{n}^2}\bigg)\Pi_{\bar{n}, x}\bigg) \hat{p}+ \int_x dx \hat{p}\big(\frac{\lambda(\hat{x}-x)}{\bar{n}} \big)^2 \Pi_{\bar{n}, x}\hat{p}\\
\eal
Because we know $\int_x dx x^{2n + 1}\exp[-ax^2] = 0$, and using Gaussian integrals, we get
\bal
\tilde{Q}_{\bar{n}} &= \frac{(1-\lambda)^2}{2\bar{n}} I + \frac{\lambda}{\bar{n}}\hat{p}.
\eal
Therefore, taking expectation value of $\tilde{Q}_\theta$, by using $\sup_{\braket{\hat{N}}_{\rho_\text{in}} \le E}  \braket{\hat{p}^2} = E + \frac{1}{2} + \sqrt{E(E + 1)}$ and minimizing with parameter $\lambda = 1/(1 + 2\bar{n}(E + \frac{1}{2} + \sqrt{E(E + 1)}))$, we get the statement.

For heterodyne measurement, because the thermal state can be written as 
\bal
\sigma_{\bar{n}} &= \sum_{n = 0}^\infty \frac{1}{1 + \bar{n}}\big(\frac{\bar{n}}{1 + \bar{n}}\big)^n\ketbra{n}{n},\\
\eal
Here, the original SLD operator of $\hat{D}(\alpha)\sigma_{\bar{n}}\hat{D}(\alpha)^\dagger$ can be written as $L_{\alpha, \bar{n}} = \frac{(\hat{a}^\dagger - \alpha^*)(\hat{a} - a) - \bar{n}}{\bar{n}(\bar{n} + 1)}$. Also, with the operator $X =\frac{1}{\bar{n}(\bar{n} + 1)}\big( \alpha (\hat{a}^\dagger - \alpha^*) - \frac{\bar{n}}{\bar{n} + 1}\alpha^* (\hat{a}-\alpha)\big)$, we see
\bal
\bar{n}(\bar{n} + 1)\big(X^\dagger \hat{D}(\alpha)\sigma_{\bar{n}}\hat{D}(\alpha)^\dagger + \hat{D}(\alpha)\sigma_{\bar{n}}\hat{D}(\alpha)^\dagger (\bar{n}(\bar{n} + 1))X \big)&= \hat{D}(\alpha)\bigg((\alpha^* \hat{a} -  \frac{\bar{n}}{\bar{n} + 1}\alpha \hat{a}^\dagger) \sigma_{\bar{n}} + \sigma_{\bar{n}}(\alpha \hat{a} -  \frac{\bar{n}}{\bar{n} + 1}\alpha^* \hat{a}  )   \bigg)\hat{D}(\alpha)^\dagger = 0.
\eal
where last equality, we use $\hat{a}\sigma_{\bar{n}} = \frac{\bar{n}}{\bar{n} + 1}\sigma_{\bar{n}}\hat{a}$, and conjugate of this. Therefore, $L_{\alpha, \bar{n}} + \lambda X$ is a valid nSLD operator. Then, we know
\bal
\tilde{Q}_{\bar{n}} &= \int_\alpha d^2 \alpha (L_{\alpha, \bar{n}}  +\lambda X^\dagger) \Pi_{\bar{n}, \alpha}(L_{\alpha, \bar{n}}  + \lambda X)\\
&= \mI_Q[\sigma_{\bar{n}}] + \lambda^2\bigg(\frac{\bar{n}}{\bar{n} + 1}\bigg)^2\int_\alpha d^2 \alpha \big( \alpha^* (\hat{a} - \alpha) - \frac{\bar{n}}{\bar{n} + 1}\alpha (\hat{a}^\dagger-\alpha^*)\big)\Pi_{\bar{n}, \alpha}\big( \alpha (\hat{a}^\dagger - \alpha^*) - \frac{\bar{n}}{\bar{n} + 1}\alpha^* (\hat{a}-\alpha)\big)\\
&\quad + \lambda\frac{\bar{n}}{\bar{n} + 1}\int_\alpha d^2 \alpha \big( \alpha^* (\hat{a} - \alpha) - \frac{\bar{n}}{\bar{n} + 1}\alpha (\hat{a}^\dagger-\alpha^*)\big)\Pi_{\bar{n}, \alpha}\frac{(\hat{a}^\dagger - \alpha^*)(\hat{a} - a) - \bar{n}}{\bar{n}(\bar{n} + 1)}\\
&\quad + \lambda\frac{\bar{n}}{\bar{n} + 1}\int_\alpha d^2 \alpha \frac{(\hat{a}^\dagger - \alpha^*)(\hat{a} - a) - \bar{n}}{\bar{n}(\bar{n} + 1)}\Pi_{\bar{n}, \alpha}\big( \alpha (\hat{a}^\dagger - \alpha^*) - \frac{\bar{n}}{\bar{n} + 1}\alpha^* (\hat{a}-\alpha)\big)\\
\eal
Using the fact in the later Section \ref{sup: integral formula}, we can directly calculate these integrals. The calculation provides
\bal
\tilde{Q}_{\bar{n}}= \bigg(\frac{1}{(1 + \bar{n})^2} + \frac{(1-\lambda)^2}{\bar{n}(\bar{n} + 1)^2}\bigg) + \frac{\lambda^2 (2\bar{n} + 1)}{\bar{n}(1 + \bar{n})^3}\hat{N}.
\eal
Finally, by minimizing the expectation value of the operator $\tilde{Q}_{\bar{n}}$ by taking $\lambda =\frac{1 + \bar{n}}{\bar{n} + 1 + (2 \bar{n} + 1)E}$, we get the statement.
\end{proof}

\subsection{Efficiency estimation $\eta$}

\begin{prop}
For efficiency $\eta$ estimation, DQFI can be calculated as
\bal
\mI_D
  &=\begin{cases}
\displaystyle \frac{\braket{\hat{x}^2}}{2\eta(1-\eta)} + \frac{1}{2(1-\eta)^2} \quad\text{(Homodyne)} \\[12pt]
     \displaystyle\frac{E}{\eta(2-\eta)} + \frac{1}{\eta(1-\eta)(2-\eta)^2}\quad \text{(Heterodyne)} \\
  \end{cases}
\label{supp: dqfi efficency}
\eal
where $\braket{\hat{x}^2} =\frac{1}{2} + E +\sqrt{E(E + 1)} $.
Considering nSLD operators, extended DQFI can be written as 
\bal
\tilde{\mI}_D
  &=\begin{cases}
\displaystyle \frac{E}{\eta(1-\eta)}\quad\text{(Homodyne)} \\[12pt]
 \displaystyle \frac{E(1 + (1-\eta)E)}{\eta(1-\eta)(1 +(2-\eta)E)}\quad\text{(Heterodyne)} \\
  \end{cases}
\label{supp: extended dqfi efficency}
\eal
Also, the CFI of efficiency estimation with a Gaussian probe can be written as 
\bal
\mF_{\eta,E}^\mathrm{max} = \begin{cases}\displaystyle\sup_{ \langle\hat{N}\rangle_{\rho_G}\le E}\bigg(\frac{|\alpha|^2}{\eta(\eta e^{-2 r} +1-\eta)}+\frac{(e^{-2r}-1)^2}{2(\eta e^{-2r} + 1-\eta)^2}\bigg) \quad\text{(Homodyne)}\\[9pt]
\displaystyle \sup_{ \langle\hat{N}\rangle_{\rho_G}\le E}\bigg(\frac{1}{2}\sum_{R = \pm r}\bigg(\frac{e^{2R}-1}{\eta e^{2R} + 2-\eta}\bigg)^2   + \frac{|\alpha|^2}{\eta(\eta e^{-2r} + 2-\eta)}\bigg)\quad\text{(Heterodyne)}
\end{cases}
\label{supp: cfi efficiency}
\eal
\end{prop}
\begin{proof}
For Eq.\eqref{supp: cfi efficiency}, it is easy to check from Eq.\eqref{eq: classical fisher information}.

For homodyne detection, since POVM can be written as
\bal
\Pi_{\eta, x} &= \frac{1}{\sqrt{\pi(1-\eta)}}\exp[-\frac{(x-\sqrt{\eta}\hat{x})^2}{1-\eta}].
\eal
The derivative of this POVM element can be written as 
\bal
\partial_\eta \Pi_{\eta, x} &= \Pi_{\eta, x} \big(\frac{1}{2(1-\eta)} + \frac{(x-\sqrt{\eta}\hat{x})\hat{x}}{\sqrt{\eta}(1-\eta)} - \frac{(x-\sqrt{\eta}\hat{x})^2}{(1-\eta)^2}\big)
\eal

On the other hand, we see the operator $L_{\eta, x} = \frac{\sqrt{2}}{\sqrt{\eta}(1-\eta)} (x-\sqrt{\eta}\hat{x})\hat{a}$ provides
\bal
\frac{\sqrt{2}}{\sqrt{\eta}(1-\eta)}\hat{a}^\dagger (x-\sqrt{\eta}\hat{x})\Pi_{\eta, x}  + \Pi_{\eta, x} \frac{\sqrt{2}}{\sqrt{\eta}(1-\eta)} (x-\sqrt{\eta}\hat{x})\hat{a}&= \frac{1}{\sqrt{\eta} (1-\eta)} [2\hat{x}(x-\sqrt{\eta}\hat{x})\Pi_{\eta, x} + i[(x-\sqrt{\eta}\hat{x})\Pi_{\eta, x}, \hat{p}] ]\\
&= \frac{1}{\sqrt{\eta} (1-\eta)} [2\hat{x}(x-\sqrt{\eta}\hat{x})\Pi_{\eta, x} + \sqrt{\eta}\Pi_{\eta, x} - \frac{2\sqrt{\eta}(x-\sqrt{\eta}\hat{x})^2}{(1-\eta)}\Pi_{\eta, x} ]\\
&= 2\partial_\eta \Pi_{\eta, x}.
\eal
Therefore, the operator  $\frac{\sqrt{2}}{\sqrt{\eta}(1-\eta)} (x-\sqrt{\eta}\hat{x})\hat{a}$ is a valid nSLD operator of this POVM element. Therefore,
\bal
\tilde{Q}_\eta &= \int_x dx L_{\eta, x}^\dagger\Pi_{\eta, x}  L_{\eta, x}\\
&= \frac{2}{\eta(1-\eta)^2}\hat{a}^\dagger \int_x dx (x-\sqrt{\eta}\hat{x})^2\frac{1}{\sqrt{\pi(1-\eta)}}\exp[-\frac{(x-\sqrt{\eta}\hat{x})^2}{1-\eta}]\hat{a}\\
&= \frac{2}{\eta(1-\eta)^2}\hat{a}^\dagger \frac{1-\eta}{2}\hat{a}\\
&= \frac{\hat{N}}{\eta(1-\eta)}.
\eal
Therefore, we get the statement.

For heterodyne measurement, since the POVM element can be written as 
\bal
\Pi_{\eta, \alpha} =\frac{1}{\pi}\hat{D}(\frac{\alpha}{\sqrt{\eta}})(1-\eta)^{\hat{N}}\hat{D}(\frac{\alpha}{\sqrt{\eta}})^\dagger.
\eal
The operator $L_{\eta, \alpha} = \frac{1}{1-\eta}\bigg(-\hat{N} + \frac{\lambda \alpha}{\sqrt{\eta}}\hat{a}^\dagger + \frac{(1-\lambda (1-\eta))\alpha^*}{\sqrt{\eta}}\hat{a}-\lambda |\alpha|^2\bigg)$ with any real $\lambda$ is a valid nSLD operator by considering $2\partial_\eta\Pi_{\eta, \alpha} = \frac{1}{2\pi}\hat{D}(\alpha)(-\frac{2\hat{N}}{1-\eta}(1-\eta)^{\hat{N}}- \frac{\alpha}{\sqrt{\eta}}\hat{a}^\dagger(1-\eta)^{\hat{N}} - \frac{\alpha^*}{\sqrt{\eta}}(1-\eta)^{\hat{N}}\hat{a} )\hat{D}(\alpha)^\dagger$ from the direct calculations. Therefore, using the facts from later section \ref{sup: integral formula}, we know 
\bal
\int_\alpha d^2 \alpha L_{\eta, \alpha}^\dagger\Pi_{\eta, \alpha}  L_{\eta, \alpha} = \frac{\big((1-\lambda)^2 + (1-\eta)\lambda^2\big)\hat{N} + \lambda^2 I}{\eta(1-\eta)}.
\eal
The optimization of the expectation value of this operator can be done by taking $\lambda = \frac{E}{1 + (2-\eta)E}$, and it yields the statement. 
\end{proof}
It is easy to see that from Eq.\eqref{supp: cfi efficiency}, the state $\rho = (1-p)\ketbra{0}{0} + p \rho_G^\text{opt}$, where $\rho_G^\text{opt}$ is the optimal Gaussian probe for homodyne efficiency estimation, offers the CFI that is asymptotically approaches to $\frac{E}{\eta(1-\eta)}$ by taking the energy of $\rho_G^\text{opt}$ arbitrary large and simultanousely taking $p$ small so that $\Tr[\rho \hat{N}] = E$. Therefore, this bound is asymptotically attainable.

\subsection{Phase shift}\label{supp: phase shift}

\begin{prop}
For phase shift unitary estimation, DQFI can be calculated as
\bal
\mI_D
  &= 4E + 8 \quad\text{(Heterodyne)} \\
\label{dqfi efficency}
\eal
Considering nSLD operators, extended DQFI can be written as 
\bal
\tilde{\mI}_D &= \inf_{0 < b < 1} \bigg(4E + 4 - \frac{4b^{E + 1}(2-b)(1-b)^2}{1-b^{E + 1}(2-b)}\bigg)\\
&\le 4E + 4,  \quad\text{(Heterodyne)} \\
\label{dqfi efficency}
\eal
Also, the CFI of the phase shift estimation with a Gaussian probe can be written as 
\bal
\mF_{\eta,E}^\mathrm{max} = 4E
\label{supp: cfi phase shift}
\eal
For homodyne detection, we have unbounded DQFI.
\end{prop}

\begin{proof}
For Eq.\eqref{supp: cfi phase shift}, it is easy to check from Eq.\eqref{eq: classical fisher information}, and see Ref.\cite{Oh2019Optimal}. For Eq.\eqref{dqfi efficency}, the interest POVM is written as 
\bal
\Pi_{\alpha, \theta} = \frac{1}{\pi} e^{i\theta \hat{N}} \hat{D}(\alpha) \sigma \hat{D}(\alpha)^\dagger e^{-i\theta \hat{N}}.
\eal
Taking the derivative with respect to $\theta$ gives 
\bal
2\partial_\theta \Pi_{\alpha, \theta} = 2i[\hat{N}, \Pi_{\alpha, \theta}] = 2i[\hat{N} -\lambda_\alpha I, \Pi_{\alpha, \theta}] .
\eal
where $\lambda_\alpha$ is any real value. We can consider $-2i(\hat{N} + \lambda_\alpha)$ as nSLD operators. As one choice, by taking $\lambda_\alpha = |\alpha|^2 +k$, we get
\bal
\tilde{Q}_\theta &= \int_\alpha d^2 \alpha \bigg(2i(\hat{N} -|\alpha|^2 -k) \Pi_{\alpha, \theta} \big(-2i(\hat{N} - |\alpha|^2 -k)\big)\bigg)\\
&= 4\hat{N}^2 -8k\hat{N}+ 4k^2 + 4\int_\alpha d^2 \alpha  \big(|\alpha|^4 \Pi_{\alpha, \theta} - |\alpha|^2 \Pi_{\alpha, \theta}(\hat{N} - k)  - (\hat{N} - k) |\alpha|^2 \Pi_{\alpha, \theta}\big).\\
\eal
From later section \ref{sup: integral formula}, we get
\bal
\tilde{Q}_\theta&= 4\hat{N} + 4(k+1)^2 + 4.
\eal
Therefore, setting $k = -1$ gives the extended DQFI $4E + 4$, which provides an upper bound on the optimal extended DQFI.

To get the tight bound, consider the Fock expansion of the POVM element. By taking $t = |\alpha|^2$, we get
\bal
\Pi_{\alpha, \theta} &= \frac{e^{-t}}{\pi}\sum_{m, n} \frac{t^{\frac{m + n}{2}}}{\sqrt{m! n!}}e^{i(m - n)\theta}\ketbra{m}{n}
\eal
This leads 
\bal
4(\hat{N}-\lambda_{\alpha})\Pi_{\alpha, \theta}(\hat{N}-\lambda_{\alpha}) &= \frac{4e^{-t}}{\pi}\sum_{m, n} \frac{t^{\frac{m + n}{2}}}{\sqrt{m! n!}}e^{i(m - n)\theta}(m - \lambda_{\alpha})(n - \lambda_{\alpha})\ketbra{m}{n}\\
\eal
Consider the polar coordinate where $r^2 = t$, we know $d^2 \alpha = r dr d\theta = \frac{1}{2} dt d\theta$. Also using $\int_0^{2\pi} e^{i(m - n)\theta} d\theta = 2\pi \delta_{m, n}$, off diagonal element vanishes. Therefore,
\bal
\tilde{Q}_\theta &= 4\sum_{n = 0}^\infty \bigg(\int_{0}^\infty e^{-t} \frac{t^n}{n!} (n - \lambda_\alpha)^2 dt\bigg)\ketbra{n}{n}.
\eal
Here, by taking $\lambda_\alpha = t - c + a\exp[-\frac{1-b}{b}t], (0 < b< 1)$, and integrating over $\alpha$, we get
\bal
\tilde{Q}_\theta &= 4\sum_n (n + 1 + (c-1)^2 - 2ab^{n + 1} [(1-b)n + c - b] + a^2\big(\frac{b}{2-b}\big)^{n + 1})\ketbra{n}{n}\\
&\le 4\hat{N} + 4(1 + (c-1)^2)I -4b(2-b)(c-b)^2 b^{\hat{N}}.
\eal
where in the last inequality, we used $a = (c-b)(2-b)$ and $\big(\frac{b}{2-b}\big)^n \le b^n$. This provides
\bal
\Tr[\tilde{Q}_\theta \rho] \le 4E + 4(1 + (c-1)^2) -4b(2-b)(c-b)^2 b^E.
\eal
Minimization of the right-hand side is achieved by taking $c = \frac{1-b^{E + 2}(2-b)}{1-b^{E + 1}(2-b)}$, and it provides the statement.

\end{proof}

\begin{figure*}
\centering
\includegraphics[width=0.8\linewidth]{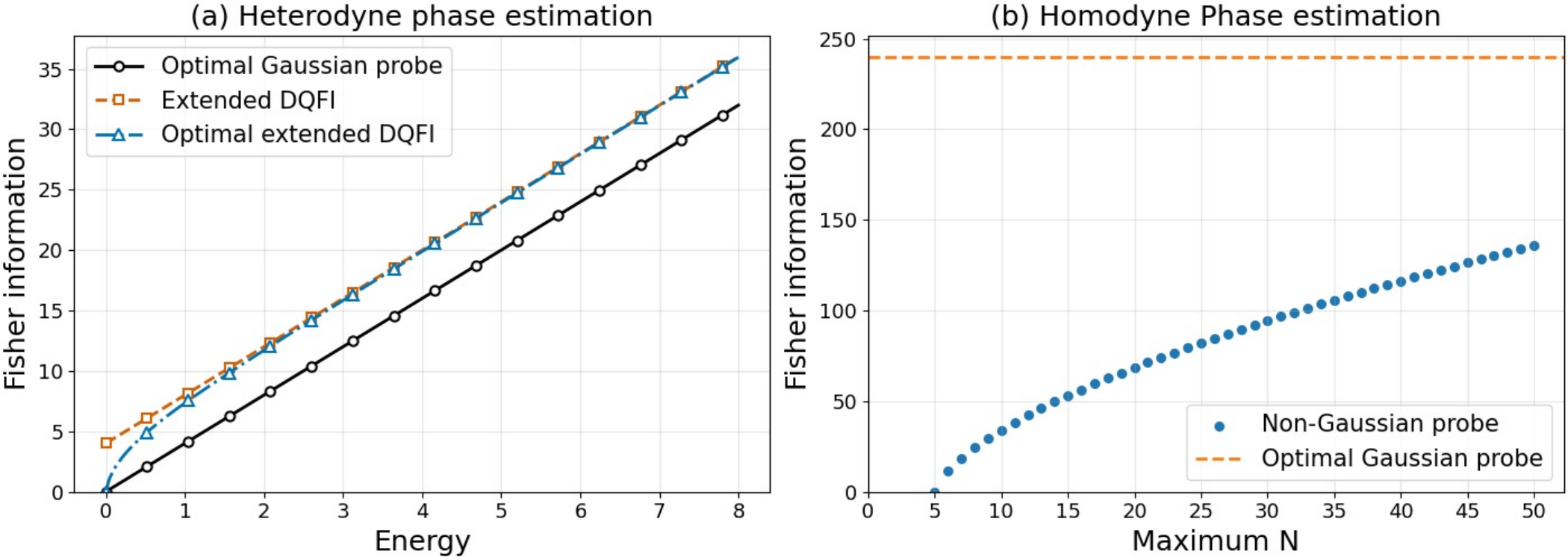}
\caption{Comparison between different bounds and CFI. (a) Phase shift estimation with heterodyne detection. The line named extended DQFI represents the $4E + 4$ bound, which is the upper bound of optimal extended DQFI. The line named Optimal extended DQFI represents the bound numerically minimized with respect to $b$. The line named optimal Gaussian probe represents the maximum CFI over all Gaussian probes, which is $4E$. Here, we take the energy as $E = 8$. (b) Phase shift estimation for homodyne detection. The dots named Non-Gaussian probe represent the CFI with the probe state $\sqrt{1-\epsilon_N} \ket{0} + \epsilon_N \ket{N}$ with energy constraint $E = 5$. Maximum N represents the $N$ used in the probe state. The line named Optimal Gaussian probe represents optimal CFI over the Gaussian probe, which is $8E(E+1)$, whose probe state is a squeezed vacuum. }
\label{fig: phase estimation}
\end{figure*}

For homodyne detection, we have DQFI as an infinite value, and it can be easily checked from the main theorem \ref{thm:main}. Notably, for homodyne detection, the sensitivity to phase noise can diverge in spite of finite energy constraints when non-Gaussian probe states are allowed. To see this, consider the pure state probe~$\ket{\psi}_\mathrm{in} = \sqrt{1-\varepsilon_N} \ket{0} + \sqrt{\varepsilon_N} \ket{N}$, where~$\varepsilon_N>0$ is chosen to satisfy the energy constraint~$\langle \hat{N} \rangle = \varepsilon_N N = E$ and~$N$ is a large integer. This probe therefore contains a small amount of a highly non-Gaussian state, which makes the homodyne output distribution a small deviation from the vacuum-input distribution,
\begin{align*}
    P_N(x) = \vert\bra{x} U_\theta \ket{\psi}\vert^2
    &= (1-\varepsilon_N) \vert \langle x \vert 0 \rangle \vert^2 
    + \varepsilon_N \vert \langle x \vert N \rangle \vert^2 \\
    &\quad\quad + 2 \sqrt{\varepsilon_N (1-\varepsilon_N)} \cos(N\theta)
    \, \, \langle 0 \vert x \rangle \langle x \vert N \rangle \, ,
\end{align*}
where~$\ket{x}$ represent $\hat{x}$-quadrature eigenstates. The CFI is given by
\begin{equation}
    \mF_\theta = 4 N^2 \varepsilon_N (1-\varepsilon_N) \sin^2(N \theta) \int_{-\infty}^{\infty} \frac{\left (\langle 0 \vert x \rangle \langle x \vert N \rangle \right)^2}{P_N(x)} dx.
\end{equation}
Here we take $\theta$ which satisfies $\sin (N\theta) = 1$ and $\cos (N \theta) = 0$. It can be checked that the function inside the integral is scaled as $O(N^{-\frac{1}{2}})$. Therefore, for sufficiently large~$N$, consequently small~$\varepsilon_N$, we see that~$\mF_\theta \approx 4 N^\frac{3}{2} \varepsilon_N = 4 E \sqrt{N}$, which can be made arbitrarily large for finite energy~$E$ by increasing~$N$. Therefore, the DQFI operator~$Q_\theta$ diverging for phase-shifted homodyne detection is physically justified. For the analysis of the maximum energy constraint condition, where we impose the constraint for $N$, see \cite{Rivas_2012}.

Finally, Fig.\ref{fig: phase estimation} shows numerical calculations for phase shift estimation for both homodyne detection and heterodyne detection. This clearly shows that a Gaussian probe can achieve good precision in both cases. The crossover between this non-Gaussian probe and a Gaussian probe is about $n > 100$ for mean energy $E = 5$.

\subsection{Broadening $\beta = (1 + \theta)\alpha$}\label{supp: broadening}
\begin{prop}
For broadening estimation $\beta = (1 + \theta)\alpha$, DQFI can be calculated as
\bal
\mI_D&=\displaystyle\frac{4}{(1+\theta)^2}(E + 1)\quad\quad\quad\text{(heterodyne)} \\
\label{supp: borading}
\eal
Also, the CFI of broadening estimation with a Gaussian probe can be written as 
\begin{equation}
    \mF^{\mathrm{max}}_{{\mathrm{Gauss}}} 
     =\frac{4\big(E+2-\sqrt{E+1}\big)}{(1+\theta)^2} , \quad (\text{Heterodyne}),
     \label{supp: borading CFI}
\end{equation}
Note that for homodyne detection, we have unbounded DQFI.
\end{prop}

\begin{proof}
For Eq.\eqref{supp: borading}, it can be directly obtained from Eq.\eqref{thm:main}. For Eq.\eqref{supp: borading CFI}, it is easy to check from Eq.\eqref{eq: classical fisher information}. 
\end{proof}

Moreover, Eq.\eqref{supp: borading} is attainable with a Fock probe. With this parameter dependent POVM and Fock probe $\rho_{\text{in}} = \ketbra{n}{n}$ has Husimi-$Q$ function \cite{K&ocirc;di}, $Q_\theta(\alpha)=\tfrac{(1+\theta)^{2}}{\pi}e^{-(1+\theta)^{2}|\alpha|^{2}}\tfrac{(1+\theta)^{2n}|\alpha|^{2n}}{n!}$.
In the radial variable $t=|\alpha|^{2}$ this is a Gamma distribution with shape $n+1$ and rate $\lambda=(1+\theta)^{2}$. Therefore, we can analytically calculate CFI with a Fock probe, and it provides
\bal
\mF[\ket{n}] = \frac{4(n + 1)}{(1+\theta)^2},
\eal
which coincides with DQFI. Therefore, DQFI is attainable. However, as stated in the main text, non-Gaussian advantage is only a negligible improvement.

Finally, in the main text, the example of quadrature broadening $\{\frac{(1+\theta)^2}{\pi}\hat{D}((1+\theta)\alpha)\sigma\hat{D}^\dagger((1+\theta)\alpha)\}$ for homodyne detection has infinite CFI with a finite energy non-Gaussian probe. In this section, we provide a proof of the statement.

Let $P(x)$ be the probability distribution with a probe state $\ket{\psi} = \sqrt{1-\epsilon_k}\ket{0}+ \sqrt{\epsilon_k}\ket{k} $ and ideal homodyne detection that projects the state onto position space. The parameter dependence of this distribution in this scenario can be written as 
\bal
\tilde{P}_\theta[x] = (1+\theta)P[(1+\theta)x]
\eal
The classical fisher information of $\tilde{P}_\theta$ can be calculated as
\bal
F_\theta &= \int_x dx \tilde{P}_\theta[x]\big(\partial_\theta\log \tilde{P}_\theta [x]\big)^2\\
&= \int_x dx  (1+\theta)P[(1+\theta)x]\bigg(\frac{1}{1+\theta}+\partial_\theta \log P[(1+\theta)x] \bigg)^2\quad((1+\theta)x = y)\\
&=\frac{1}{(1+\theta)^2}\int_x dy |\psi(y)|^2\bigg(1+y\partial_y \log|\psi(y)|^2 \bigg)^2\\
&=\frac{1}{(1+\theta)^2}\int_x dy |(1+ 2y \partial_y) \psi(y)|^2\\
\label{cfi for broaden}
\eal
where  $\psi(x) = \braket{x|\psi}$ is a wave function of the probe state so that $P(x) = |\psi(x)|^2$. The \eqref{cfi for broaden} implies the expectation value of the operator $G^\dagger G$, where $G = 1 + 2x \partial_x = \hat{a}^2 - \hat{a}^{\dagger 2} $, for the wave function $\psi(x)$ provides the CFI. For $k>5$ , this value can be calculated as
\bal
F_\theta  &= \frac{1}{(1+\theta)^2}||\sqrt{2}\sqrt{1-\epsilon_k}\ket{2} + \sqrt{\epsilon_k}(\sqrt{k(k-1)}\ket{k-2} -\sqrt{(k+1)(k+2)})\ket{k+2}||^2\\
&= \frac{1}{(1+\theta)^2}\bigg(2(1-\epsilon_k) + 2\epsilon_k (k^2+k+ 1)\bigg)
\eal
Because $\epsilon k = E$, by taking an arbitrarily large $k$, one can obtain an arbitrarily large CFI with this probe.

\section{Super Additivity}\label{supp: super additivity}
Similar to the DV scenario, we can obtain superadditivity with respect to the number of input states\cite{PrecisionBounds}. For two detectors scheme, POVM elements are written as $\Pi_\theta \equiv\{\Pi_{\alpha_1}^\theta \otimes \Pi^\theta_{\alpha_2}\}_{{\alpha_1}, {\alpha_2}}$. The derivative of POVM elements can be calculated as
\bal
\partial_\theta \Pi_{{\alpha_1}, {\alpha_2} \theta} &= (\mL_{{\alpha_1} \theta} \otimes I + I\otimes \mL_{{\alpha_2} \theta})\Pi_{{\alpha_1}, {\alpha_2} \theta} + \Pi_{{\alpha_1}, {\alpha_2} \theta} (\mL_{{\alpha_1} \theta} \otimes I + I\otimes \mL_{{\alpha_2} \theta})
\eal
Then the operator can be calculated as
\bal
Q_\theta^{A,B} &= \int_\mbC \int_\mbC d^2  {\alpha_1} d^2 {\alpha_2}(\mL_{{\alpha_1} \theta} \otimes I + I\otimes \mL_{{\alpha_2} \theta})\Pi_{{\alpha_1}, {\alpha_2} \theta} (\mL_{{\alpha_1} \theta} \otimes I + I\otimes \mL_{{\alpha_2} \theta})\\
&= Q_\theta^A\otimes I + I \otimes Q_\theta^A + \int_\mbC \int_\mbC d^2 {\alpha_1} d^2 {\alpha_2}\left(\mL_{{\alpha_1}\theta} \Pi_{{\alpha_1}\theta} \otimes \Pi_{{\alpha_2}\theta} \mL_{{\alpha_2}\theta} +  \Pi_{{\alpha_1}\theta} \mL_{{\alpha_1}\theta}\otimes \mL_{{\alpha_2}\theta} \Pi_{{\alpha_2}\theta}  \right)
\eal
Here, the integration of the subsystem can be calculated as 
\bal
\int_\mbC d^2 {\alpha_1} \mL_{{\alpha_1}\theta} \Pi_{{\alpha_1}\theta} &= \int_\mbC d^2 {\alpha_1} \left(\hat{D}(\beta_1)\left(\Delta \hat{A}^\dagger \mA \Delta \hat{A} -\frac{1}{2}\Tr[\Sigma \mA]\right)\hat{D}^\dagger (\beta_1) + 2\Delta \hat{B}^\dagger \Sigma^{-1}\partial_\theta d  + \frac{\partial_\theta \det[J]}{\det[J]}\right)\Pi_{{\alpha_1}\theta}\\
&= \int_\mbC \frac{d^2 {\beta_1} }{\pi}\left(\hat{D}(\beta_1)\left(\Delta \hat{A}^\dagger \mA \Delta \hat{A} -\frac{1}{2}\Tr[\Sigma \mA]\right)\hat{D}^\dagger (\beta_1) + 2\Delta \hat{B}^\dagger \Sigma^{-1}\partial_\theta d  + \frac{\partial_\theta \det[J]}{\det[J]}\right)\hat{D}(\beta_1)\sigma\hat{D}^\dagger(\beta_1)\\
&= -\frac{1}{\det[\Sigma]\det[J]}( \mu^* A+ \mu A^*+(\nu + \nu^*)N + \nu -\nu^*) + \frac{\partial_\theta \det[J]}{\det[J]}\\
&= -\frac{\nu-\nu^*}{\det[\Sigma]\det[J]}
\eal
Therefore, we get 
\bal
Q_\theta^{A,B} = Q_\theta^A\otimes I + I \otimes Q_\theta^B + \left|\frac{\nu-\nu^* }{\det[\Sigma]\det[J]}\right|^2 I \otimes I + \left|\frac{\nu-\nu^*}{\det[\Sigma]\det[J]}\right|^2 I \otimes I
\eal
This yields 
\bal
\mI_D^{A,B} &= \Tr[Q_\theta^{A,B} \rho_{\text{in}}]\\
&=\Tr[Q_\theta^A\otimes I \rho_{\text{in}}] + \Tr[ I \otimes Q_\theta^B\rho_{\text{in}}] + 2\left|\frac{\nu-\nu^* }{\det[\Sigma]\det[J]}\right|^2\\
&= 2\mI_D^A +8\bigg|\frac{\Im[\nu]}{\det[\Sigma]\det[J]}\bigg|^2
\eal
For simultaneous $ n$-copy detector estimation, with the same analysis, we get
\bal
n\mI_D^{(n)}\le\mI_D^{(n)}= n\mI_D + 4n(n-1)\bigg|\frac{\Im[\nu]}{\det[\Sigma]\det[J]}\bigg|^2.
\eal

Therefore, if $\nu$ is an imaginary part, our DQFI has Heisenberg scaling, which is the scaling with $O(n^2)$. In fact, CFI with a Gaussian detector suggests the superadditivity~\cite{navarro2025superadditivityfisherinformation, liu2026gaussianfisherinformationsuperadditive}.

Practically, preparing $n$ copies of identical detectors is difficult. A practical way to achieve superadditivity for detector estimation is to entangle probe states in the time domain and then measure those~\cite{Jin2013SequentialPE, yoo2026timemultiplexeddistributedquantumsensing}.

However, when $\Im[\nu] = 0$, we cannot obtain this superadditivity. These are all the examples we studied except for the phase estimation. Even for phase estimation, by considering the same nSLD to get $\tilde{I}_D = 4E + 4$, this $n^2$ scaling vanishes. Therefore, whether this Heisenberg scaling shows up or not is an open question.

\section{Integral formulas}\label{sup: integral formula}
We note an integral formula. All calculations are based on $\int_\alpha d^2 \alpha \frac{1}{\pi} \hat{D}(\alpha) \hat{O}\hat{D}(\alpha)^\dagger = \Tr[\hat{O}]I$ from Ref \cite{ferraro2005gaussianstatescontinuousvariable} and Wick theorem in Lemma \ref{wick theorem}. We can also get our main statement with these calculations. Here, we take $\sigma$ as a density matrix of a Gaussian state whose mean is zero, i.e.,$\Tr[\sigma \hat{a}] = 0$. In this case, it is easy to see that the odd moment of the state is zero.

\paragraph{\textbf{First moment}}
\bal
\int_\alpha \frac{d^2 \alpha}{\pi} \alpha \hat{D}(\alpha) \sigma \hat{D}(\alpha)^\dagger &= \int_\alpha \frac{d^2 \alpha}{\pi} (\alpha-\hat{a} + \hat{a}) \hat{D}(\alpha) \sigma \hat{D}(\alpha)^\dagger\\
&= \int_\alpha \frac{d^2 \alpha}{\pi}  \bigg(\hat{a} \hat{D}(\alpha) \sigma \hat{D}(\alpha)^\dagger - \hat{D}(\alpha) \hat{a}\sigma \hat{D}(\alpha)^\dagger\bigg)\\
&= \hat{a} - \Tr[\hat{a}\sigma]\\
&= \hat{a}
\eal
\bal
\int_\alpha \frac{d^2 \alpha}{\pi} \alpha^* \hat{D}(\alpha) \sigma \hat{D}(\alpha)^\dagger 
&=\hat{a}^\dagger
\eal
\paragraph{\textbf{Second moment}}
\bal
\int_\alpha \frac{d^2 \alpha}{\pi} \alpha^2 \hat{D}(\alpha) \sigma \hat{D}(\alpha)^\dagger &= \int_\alpha \frac{d^2 \alpha}{\pi} (\alpha-\hat{a} + \hat{a})^2 \hat{D}(\alpha) \sigma \hat{D}(\alpha)^\dagger\\
&= \int_\alpha \frac{d^2 \alpha}{\pi}  \bigg(\hat{a}^2 \hat{D}(\alpha) \sigma \hat{D}(\alpha)^\dagger -2\hat{a} \hat{D}(\alpha) \hat{a}\sigma \hat{D}(\alpha)^\dagger +  \hat{D}(\alpha) \hat{a}^2\sigma \hat{D}(\alpha)^\dagger \bigg)\\
&= \hat{a}^2 + \Tr[\hat{a}^2 \sigma]
\eal
\bal
\int_\alpha \frac{d^2 \alpha}{\pi} (\alpha^*)^2 \hat{D}(\alpha) \sigma \hat{D}(\alpha)^\dagger &= \bigg(\hat{a}^2 + \Tr[\hat{a}^2 \sigma]\bigg)^\dagger\\
&= \hat{a}^{\dagger 2} + \Tr[\hat{a}^{\dagger 2} \sigma]\\
\eal
\bal
\int_\alpha \frac{d^2 \alpha}{\pi} |\alpha|^2 \hat{D}(\alpha) \sigma \hat{D}(\alpha)^\dagger &= \int_\alpha \frac{d^2 \alpha}{\pi}  (\alpha-\hat{a} + \hat{a})\hat{D}(\alpha) \sigma \hat{D}(\alpha)^\dagger(\alpha^*-\hat{a}^\dagger + \hat{a}^\dagger)\\
&= \int_\alpha \frac{d^2 \alpha}{\pi}  \bigg(\hat{a}\hat{D}(\alpha) \sigma \hat{D}(\alpha)^\dagger(\alpha^*-\hat{a}^\dagger + \hat{a}^\dagger) - \hat{D}(\alpha) \hat{a}\sigma \hat{D}(\alpha)^\dagger(\alpha^*-\hat{a}^\dagger + \hat{a}^\dagger)  \bigg)\\
&= \int_\alpha \frac{d^2 \alpha}{\pi}  \bigg(\hat{a}\hat{D}(\alpha) \sigma \hat{D}(\alpha)^\dagger \hat{a}^\dagger - \hat{a}\hat{D}(\alpha) \sigma \hat{a}^\dagger \hat{D}(\alpha)^\dagger - \hat{D}(\alpha) \hat{a}\sigma  \hat{D}(\alpha)^\dagger \hat{a}^\dagger + \hat{D}(\alpha) \hat{a}\sigma \hat{a}^\dagger \hat{D}(\alpha)^\dagger  \bigg)\\
&= \hat{N} + I + \Tr[\hat{N}\sigma]
\eal

\paragraph{\textbf{Third moment}}
\bal
\int_\alpha \frac{d^2\alpha}{\pi}\alpha^3\hat D(\alpha)\sigma\hat D(\alpha)^\dagger 
&=\int_\alpha \frac{d^2\alpha}{\pi}(\alpha-\hat a+\hat a)^3\hat D(\alpha)\sigma\hat D(\alpha)^\dagger \\
&=\int_\alpha \frac{d^2\alpha}{\pi}\bigg(\hat a^3\hat D(\alpha)\sigma\hat D(\alpha)^\dagger-3\hat a^2\hat D(\alpha)\hat a\sigma\hat D(\alpha)^\dagger +3\hat a\hat D(\alpha)\hat a^2\sigma\hat D(\alpha)^\dagger-\hat D(\alpha)\hat a^3\sigma\hat D(\alpha)^\dagger\bigg) \\
&=\hat a^3-3\hat a^2\Tr[\hat a\sigma]+3\hat a\Tr[\hat a^2\sigma]-\Tr[\hat a^3\sigma] \\
&=\hat a^3+3\hat a\Tr[\hat a^2\sigma].
\eal

\bal
\int_\alpha \frac{d^2\alpha}{\pi}\alpha^2\alpha^* \hat D(\alpha)\sigma\hat D(\alpha)^\dagger  
&= \int_\alpha \frac{d^2\alpha}{\pi} (\alpha-\hat a+\hat a)^2 \hat D(\alpha)\sigma\hat D(\alpha)^\dagger (\alpha^*-\hat a^\dagger+\hat a^\dagger)  \\
&= \int_\alpha \frac{d^2\alpha}{\pi} \bigg( \hat a^2\hat D(\alpha)\sigma \hat D(\alpha)^\dagger\hat a^\dagger -\hat a^2\hat D(\alpha)\sigma \hat a^\dagger\hat D(\alpha)^\dagger -2\hat a\hat D(\alpha)\hat a\sigma \hat D(\alpha)^\dagger\hat a^\dagger +2\hat a\hat D(\alpha)\hat a\sigma \hat a^\dagger\hat D(\alpha)^\dagger  \\
&\qquad +\hat D(\alpha)\hat a^2\sigma \hat D(\alpha)^\dagger\hat a^\dagger -\hat D(\alpha)\hat a^2\sigma \hat a^\dagger\hat D(\alpha)^\dagger \bigg)
 \\
&= \hat a^2\hat a^\dagger -\hat a^2\Tr[\hat a^\dagger\sigma] -2\hat a\hat a^\dagger\Tr[\hat a\sigma] +2\hat a\Tr[\hat N\sigma]   +\hat a^\dagger\Tr[\hat a^2\sigma] -\Tr[\hat a^\dagger\hat a^2\sigma]  \\
&= \hat a^2\hat a^\dagger +2\hat a\Tr[\hat N\sigma] +\hat a^\dagger\Tr[\hat a^2\sigma]  \\ 
&= (\hat N+2I)\hat a +2\hat a\Tr[\hat N\sigma] +\hat a^\dagger\Tr[\hat a^2\sigma].
\eal

\bal
\int_\alpha \frac{d^2\alpha}{\pi} \alpha(\alpha^*)^2 \hat D(\alpha)\sigma\hat D(\alpha)^\dagger  &= \bigg( \int_\alpha \frac{d^2\alpha}{\pi} \alpha^2\alpha^* \hat D(\alpha)\sigma\hat D(\alpha)^\dagger \bigg)^\dagger  \\
&= \bigg( \hat a^2\hat a^\dagger +2\hat a\Tr[\hat N\sigma] +\hat a^\dagger\Tr[\hat a^2\sigma] \bigg)^\dagger  \\
&= \hat a\hat a^{\dagger 2} +2\hat a^\dagger\Tr[\hat N\sigma] +\hat a\Tr[\hat a^{\dagger 2}\sigma]  \\
&= \hat a^\dagger(\hat N+2I) +2\hat a^\dagger\Tr[\hat N\sigma] +\hat a\Tr[\hat a^{\dagger 2}\sigma].
\eal

\bal
\int_\alpha \frac{d^2\alpha}{\pi} (\alpha^*)^3 \hat D(\alpha)\sigma\hat D(\alpha)^\dagger  
&= \bigg( \int_\alpha \frac{d^2\alpha}{\pi} \alpha^3 \hat D(\alpha)\sigma\hat D(\alpha)^\dagger \bigg)^\dagger  \\
&= \bigg( \hat a^3+3\hat a\Tr[\hat a^2\sigma] \bigg)^\dagger  \\
&= \hat a^{\dagger 3} +3\hat a^\dagger\Tr[\hat a^{\dagger 2}\sigma].
\eal

\paragraph{\textbf{Forth moment}}
\bal
\int_\alpha \frac{d^2 \alpha}{\pi} |\alpha|^4 \hat{D}(\alpha) \sigma \hat{D}(\alpha)^\dagger &= \int_\alpha \frac{d^2 \alpha}{\pi}  (\alpha-\hat{a} + \hat{a})^2\hat{D}(\alpha) \sigma \hat{D}(\alpha)^\dagger(\alpha^*-\hat{a}^\dagger + \hat{a}^\dagger)^2\\
&= \int_\alpha \frac{d^2 \alpha}{\pi}  \bigg(\hat{a}^2 \hat{D}(\alpha) \sigma \hat{D}(\alpha)^\dagger -2\hat{a} \hat{D}(\alpha) \hat{a}\sigma \hat{D}(\alpha)^\dagger +  \hat{D}(\alpha) \hat{a}^2\sigma \hat{D}(\alpha)^\dagger \bigg)(\alpha^*-\hat{a}^\dagger + \hat{a}^\dagger)^2\\
&= \int_\alpha \frac{d^2 \alpha}{\pi}  \bigg(\hat{a}^2 \hat{D}(\alpha) \sigma \hat{D}(\alpha)^\dagger \hat{a}^{\dagger 2} -2\hat{a} \hat{D}(\alpha) \hat{a}\sigma \hat{D}(\alpha)^\dagger \hat{a}^{\dagger 2} +  \hat{D}(\alpha) \hat{a}^2\sigma \hat{D}(\alpha)^\dagger \hat{a}^{\dagger 2} \\
&\quad-2\hat{a}^2 \hat{D}(\alpha) \sigma \hat{a}^\dagger \hat{D}(\alpha)^\dagger \hat{a}^{\dagger } + 4\hat{a} \hat{D}(\alpha) \hat{a}\sigma \hat{a}^\dagger \hat{D}(\alpha)^\dagger \hat{a}^{\dagger } - 2\hat{D}(\alpha) \hat{a}^2\sigma \hat{a}^\dagger \hat{D}(\alpha)^\dagger \hat{a}^{\dagger } \\
&\quad+ \hat{a}^2 \hat{D}(\alpha) \sigma \hat{a}^{\dagger 2}\hat{D}(\alpha)^\dagger -2\hat{a} \hat{D}(\alpha) \hat{a}\sigma \hat{a}^{\dagger 2}\hat{D}(\alpha)^\dagger  +  \hat{D}(\alpha) \hat{a}^2\sigma \hat{a}^{\dagger 2}\hat{D}(\alpha)^\dagger \bigg)\\
&= \hat{a}^2 \hat{a}^{\dagger 2} + \hat{a}^{\dagger 2}\Tr[\hat{a}^2 \sigma] + 4\hat{a}\hat{a}^\dagger \Tr[\hat{N}\sigma]+\hat{a}^2\Tr[\hat{a}^{\dagger 2} \sigma]  + \Tr[\hat{a}^{\dagger 2} \hat{a}^2 \sigma]\\
&= \hat{N}^2 + 3\hat{N} + 2+ \hat{a}^{\dagger 2}\Tr[\hat{a}^2 \sigma] + 4(\hat{N} + 1)\Tr[\hat{N}\sigma]+\hat{a}^2\Tr[\hat{a}^{\dagger 2} \sigma]  + 2\Tr[\hat{N}\sigma]^2 + \Tr[\hat{a}^{\dagger 2}  \sigma]\Tr[\hat{a}^2 \sigma]\\
\eal

\bal
\int_\alpha \frac{d^2\alpha}{\pi} \alpha^4\hat D(\alpha)\sigma\hat D(\alpha)^\dagger   &= \int_\alpha \frac{d^2\alpha}{\pi} (\alpha-\hat a+\hat a)^4 \hat D(\alpha)\sigma\hat D(\alpha)^\dagger  \\
&= \int_\alpha \frac{d^2\alpha}{\pi} \bigg( \hat a^4\hat D(\alpha)\sigma\hat D(\alpha)^\dagger -4\hat a^3\hat D(\alpha)\hat a\sigma\hat D(\alpha)^\dagger  
\\&\quad+6\hat a^2\hat D(\alpha)\hat a^2\sigma\hat D(\alpha)^\dagger -4\hat a\hat D(\alpha)\hat a^3\sigma\hat D(\alpha)^\dagger   +\hat D(\alpha)\hat a^4\sigma\hat D(\alpha)^\dagger \bigg)  \\
&= \hat a^4 -4\hat a^3\Tr[\hat a\sigma] +6\hat a^2\Tr[\hat a^2\sigma] -4\hat a\Tr[\hat a^3\sigma] +\Tr[\hat a^4\sigma]  \\
&= \hat a^4 +6\hat a^2\Tr[\hat a^2\sigma] +\Tr[\hat a^4\sigma]  \\
&= \hat a^4 +6\hat a^2\Tr[\hat a^2\sigma] +3\Tr[\hat a^2\sigma]^2.
\eal
\bal
\int_\alpha \frac{d^2\alpha}{\pi} \alpha^3\alpha^* \hat D(\alpha)\sigma\hat D(\alpha)^\dagger   &= \int_\alpha \frac{d^2\alpha}{\pi} (\alpha-\hat a+\hat a)^3 \hat D(\alpha)\sigma\hat D(\alpha)^\dagger (\alpha^*-\hat a^\dagger+\hat a^\dagger)  \\
&= \int_\alpha \frac{d^2\alpha}{\pi} \bigg( \hat a^3\hat D(\alpha)\sigma \hat D(\alpha)^\dagger\hat a^\dagger -\hat a^3\hat D(\alpha)\sigma \hat a^\dagger\hat D(\alpha)^\dagger   -3\hat a^2\hat D(\alpha)\hat a\sigma \hat D(\alpha)^\dagger\hat a^\dagger +3\hat a^2\hat D(\alpha)\hat a\sigma \hat a^\dagger\hat D(\alpha)^\dagger  \\
&\qquad +3\hat a\hat D(\alpha)\hat a^2\sigma \hat D(\alpha)^\dagger\hat a^\dagger -3\hat a\hat D(\alpha)\hat a^2\sigma \hat a^\dagger\hat D(\alpha)^\dagger   -\hat D(\alpha)\hat a^3\sigma \hat D(\alpha)^\dagger\hat a^\dagger +\hat D(\alpha)\hat a^3\sigma \hat a^\dagger\hat D(\alpha)^\dagger \bigg)  \\
&= \hat a^3\hat a^\dagger -\hat a^3\Tr[\hat a^\dagger\sigma] -3\hat a^2\hat a^\dagger\Tr[\hat a\sigma] +3\hat a^2\Tr[\hat N\sigma]  +3\hat a\hat a^\dagger\Tr[\hat a^2\sigma] \\
&\quad -3\hat a\Tr[\hat a^\dagger\hat a^2\sigma] -\hat a^\dagger\Tr[\hat a^3\sigma] +\Tr[\hat a^\dagger\hat a^3\sigma]  \\
&=\hat a^3\hat a^\dagger +3\hat a^2\Tr[\hat N\sigma] +3\hat a\hat a^\dagger\Tr[\hat a^2\sigma] +\Tr[\hat a^\dagger\hat a^3\sigma]  \\
&= \hat a^3\hat a^\dagger +3\hat a^2\Tr[\hat N\sigma] +3\hat a\hat a^\dagger\Tr[\hat a^2\sigma] +3\Tr[\hat N\sigma]\Tr[\hat a^2\sigma]
 \\
&= (\hat N+3I)\hat a^2 +3\hat a^2\Tr[\hat N\sigma] +3(\hat N+I)\Tr[\hat a^2\sigma] +3\Tr[\hat N\sigma]\Tr[\hat a^2\sigma].
\eal

\bal
\int_\alpha \frac{d^2\alpha}{\pi} \alpha(\alpha^*)^3 \hat D(\alpha)\sigma\hat D(\alpha)^\dagger  &= \bigg( \int_\alpha \frac{d^2\alpha}{\pi} \alpha^3\alpha^* \hat D(\alpha)\sigma\hat D(\alpha)^\dagger \bigg)^\dagger  \\
&= \bigg( \hat a^3\hat a^\dagger +3\hat a^2\Tr[\hat N\sigma] +3\hat a\hat a^\dagger\Tr[\hat a^2\sigma] +3\Tr[\hat N\sigma]\Tr[\hat a^2\sigma] \bigg)^\dagger  \\
&= \hat a\hat a^{\dagger 3} +3\hat a^{\dagger 2}\Tr[\hat N\sigma] +3\hat a\hat a^\dagger\Tr[\hat a^{\dagger 2}\sigma] +3\Tr[\hat N\sigma]\Tr[\hat a^{\dagger 2}\sigma]  \\
&= \hat a^{\dagger 2}(\hat N+3I) +3\hat a^{\dagger 2}\Tr[\hat N\sigma] +3(\hat N+I)\Tr[\hat a^{\dagger 2}\sigma]   +3\Tr[\hat N\sigma]\Tr[\hat a^{\dagger 2}\sigma].
\eal

\bal
\int_\alpha \frac{d^2\alpha}{\pi} (\alpha^*)^4 \hat D(\alpha)\sigma\hat D(\alpha)^\dagger  &= \bigg( \int_\alpha \frac{d^2\alpha}{\pi} \alpha^4 \hat D(\alpha)\sigma\hat D(\alpha)^\dagger \bigg)^\dagger  \\
&= \bigg( \hat a^4 +6\hat a^2\Tr[\hat a^2\sigma] +3\Tr[\hat a^2\sigma]^2 \bigg)^\dagger  \\
&= \hat a^{\dagger 4} +6\hat a^{\dagger 2}\Tr[\hat a^{\dagger 2}\sigma] +3\Tr[\hat a^{\dagger 2}\sigma]^2.
\eal

\end{document}